\documentclass[aps,prx,reprint,twocolumn,superscriptaddress,nofootinbib]{revtex4-2}

\usepackage{amsmath,amssymb,amsthm}
\usepackage{mathtools}
\usepackage{graphicx}
\usepackage{booktabs}
\usepackage{microtype}
\usepackage{xcolor}%
\usepackage[hidelinks]{hyperref}
\usepackage[capitalize,noabbrev]{cleveref}
\usepackage{parskip}
\newcommand{\ket}[1]{\lvert #1 \rangle}

\makeatletter
\newtheoremstyle{paperplain}
  {\parskip}%
  {\parskip}%
  {\itshape}%
  {}%
  {\bfseries}%
  {.}%
  {.5em}%
  {}%
\makeatother
\theoremstyle{paperplain}
\newtheorem{theorem}{Theorem}
\newtheorem{lemma}{Lemma}
\newtheorem{proposition}{Proposition}
\newtheorem{corollary}{Corollary}
\newtheoremstyle{paperdef}
  {\parskip}{\parskip}{\normalfont}{}{\bfseries}{.}{.5em}{}
\theoremstyle{paperdef}
\newtheorem{definition}{Definition}
\newtheorem{remark}{Remark}
\theoremstyle{paperplain}
\newtheorem{restatedthm}{Theorem}
\newtheorem{restatedlem}{Lemma}
\newtheorem{restatedprop}{Proposition}
\crefname{theorem}{Theorem}{Theorems}
\crefname{lemma}{Lemma}{Lemmas}
\crefname{proposition}{Proposition}{Propositions}
\crefname{corollary}{Corollary}{Corollaries}
\crefname{remark}{Remark}{Remarks}
\crefname{definition}{Definition}{Definitions}
\crefname{figure}{Fig.}{Figs.}
\Crefname{figure}{Fig.}{Figs.}
\crefname{appendix}{Appendix}{Appendices}
\crefformat{figure}{#2Fig.~#1#3}\Crefformat{figure}{#2Fig.~#1#3}%
\crefformat{table}{#2Table~#1#3}\Crefformat{table}{#2Table~#1#3}%
\crefformat{equation}{#2Equation~(#1)#3}\Crefformat{equation}{#2Equation~(#1)#3}%
\crefformat{theorem}{#2Theorem~#1#3}\Crefformat{theorem}{#2Theorem~#1#3}%
\crefformat{lemma}{#2Lemma~#1#3}\Crefformat{lemma}{#2Lemma~#1#3}%
\crefformat{section}{#2Section~#1#3}\Crefformat{section}{#2Section~#1#3}%
\crefformat{subsection}{#2Section~#1#3}\Crefformat{subsection}{#2Section~#1#3}%
\crefformat{appendix}{#2Appendix~#1#3}\Crefformat{appendix}{#2Appendix~#1#3}%
\makeatletter
\def\toc@@leftline#1#2#3{%
 \addpenalty{\@secpenalty}%
 \begingroup
  \set@tocdim@pagenum\@tempboxa{#3}%
  \parindent\z@\leftskip#1\relax
  \rightskip\tocleft@pagenum plus 1fil\relax
  \skip@\parfillskip\parfillskip\z@
  \def\numberline##1{\leavevmode\@if@empty{##1}{}{\in@{Appendix}{##1}\ifin@##1:\else##1.\fi\kern\ltxu@dotsep}\ignorespaces}%
  \ignorespaces#2\unskip\nobreak\hskip\skip@
  \hb@xt@\rightskip{\hfil\unhbox\@tempboxa}\hskip-\rightskip\hskip\z@skip
  \par
 \endgroup
}
\renewcommand*\l@section{\addvspace{1.0em plus\p@}\toc@@leftline\z@}
\renewcommand*\l@subsection{\toc@@leftline{1.8em}}
\renewcommand*\l@subsubsection[2]{}
\makeatother
\begin{document}

\title{Efficient and Addressable Magic State Cultivation on High-Rate Codes}

\author{Cheng-Cheng Yu}
\author{Zi-Han Chen}
\author{Ming-Cheng Chen}
\email{cmc@ustc.edu.cn}
\affiliation{Hefei National Research Center for Physical Sciences at the Microscale and School of Physical Sciences,
University of Science and Technology of China, Hefei 230026, China}
\affiliation{Shanghai Research Center for Quantum Science and CAS Center for Excellence in Quantum Information and Quantum Physics,
University of Science and Technology of China, Shanghai 201315, China}
\affiliation{Hefei National Laboratory, University of Science and Technology of China, Hefei 230088, China}
\author{Chen Zhao}
\email{chenzhao@eitech.edu.cn}
\affiliation{School of Mathematical Sciences, Eastern Institute of Technology, Ningbo, Zhejiang 315200, China}

\date{\today}

\begin{abstract}
\setlength{\parindent}{0pt}%
High-rate quantum error-correcting codes offer a promising path to low-overhead fault-tolerant
quantum computation. Logical memories and Clifford operations on such codes are now well
developed, yet preparing magic states on them remains costly. In this work, we achieve
resource-efficient magic state cultivation on bicycle chain codes, a family of high-rate self-dual quantum
low-density parity-check codes with transversal global Clifford gates. We cultivate $\ket{T}$ states on Steane codes and load them into a bicycle chain code via direct,
measurement-based code switching. A global double check, followed by a
second code switch into a higher-distance code, further boosts the
fidelity. Under circuit-level depolarizing noise at $p = 0.1\%$, a single switch with soft-output
postselection on the $[[42,6,6]]$ code achieves a per-$T$-state error rate of
$4.3\times10^{-7}$, supporting megaquop-scale computation. A two-switch route through the
$[[70,10,6]]$ code into the $[[130,10,10]]$ code reaches
$5.9\times10^{-10}$, supporting gigaquop-scale computation. Our protocol
reduces the space-time volume per magic state by factors of $3.0$ to $31$ (megaquop) and $1.7$ to
$42$ (gigaquop) relative to previous cultivation protocols.
Moreover, through selective
loading or a batched code switch without extra data qubits, our protocol prepares
resource states for addressable logical $T$ and $S$ gates on arbitrary subsets of logical qubits.
Together, these results establish a new paradigm for low-overhead, addressable magic-state
preparation on high-rate codes.
\end{abstract}

\maketitle

\section{Introduction}
\begin{figure*}[t]
\includegraphics[width=\textwidth]{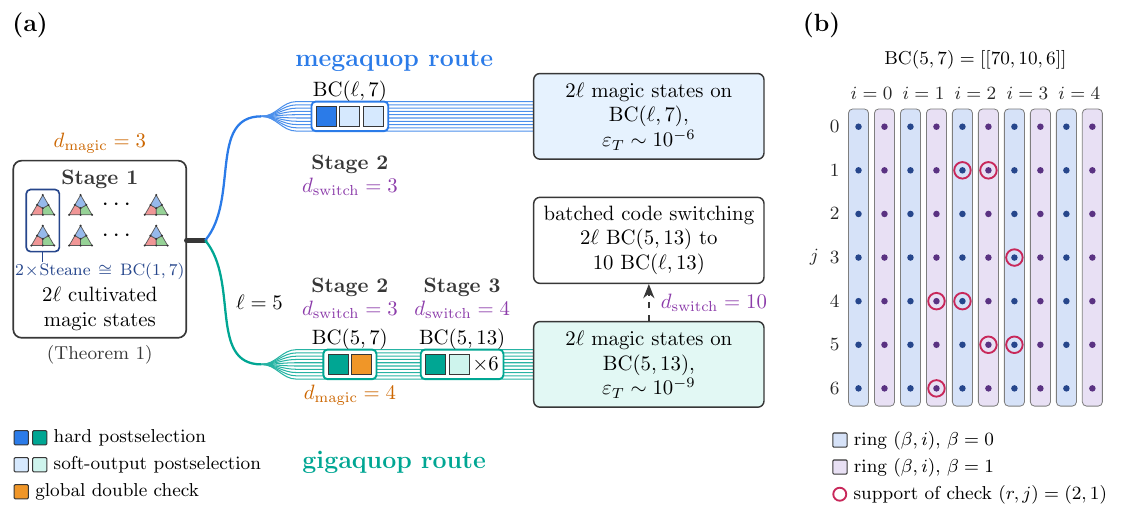}
\caption{(a) Overall protocol. Each square is one round, and $\times 6$ marks six such rounds. The orange square (the global double check)
measures the global transversal observable $H_{X,-Y}^{\otimes n}$ on all $70$ qubits of $\mathrm{BC}(5,7)$, which acts
as the logical $\bar H_{X,+Y}$ on each of its $10$ logical qubits (\cref{lem:bc-check-product}); every other square
measures the stabilizers of its code. Megaquop route: three rounds on $\mathrm{BC}(\ell,7)$, the switching round
hard-postselected and two postselected on the soft output. Gigaquop route, fixed at $\ell = 5$: the switching round on $\mathrm{BC}(5,7)$, a global double-check round, and seven rounds on
$\mathrm{BC}(5,13)$; the switching rounds and the global double check are hard-postselected, six rounds are
postselected on the soft output (\cref{app:soft-screening}), and the optional batched switch (dashed), to $\mathrm{BC}(\ell,13)$ at any other $\ell \ge 3$, is not postselected.
The magic distances shown are code-level fault counts (\cref{subsec:bc-check}).
(b) The code $\mathrm{BC}(5,7)$: its $10$ rings $(\beta,i)$ drawn as columns, the two halves interleaved, with the qubits
$(\beta,i,j)$ at rows $j$. Circles mark the support of the check $(r,j) = (2,1)$, which has weight $8$ and meets four consecutive
columns.}
\label{fig:pipeline}
\end{figure*}

Large-scale quantum computation~\cite{Lloyd_1996_simulators,Shor_1997_factoring,Grover_1997_search}
requires quantum error correction~\cite{Nielsen_Chuang_2010} to suppress logical error rates to acceptable levels, making
overhead reduction a central problem in fault-tolerant architecture design~\cite{Zhou_2024_aft,Ismail_2025_transversal}, especially for
megaquop- and gigaquop-scale algorithms under limited hardware
resources~\cite{Preskill_2025_megaquop}. High-rate quantum low-density parity-check (qLDPC) codes
have sharply reduced the space overhead of quantum
memory~\cite{Bravyi_2024_memory,Kasai_2026_orthogonality,Zhao_2026_ultrahigh,Okada_2026_pair,Bhardwaj_2026_mitten,Lu_2026_cornucopia,Lee_2026_principles},
and recent work has brought logical operations to these codes through transversal gates and
automorphisms~\cite{Liang_2025_selfdual_bb,Xu_2025_batched,Ismail_2026_star} as well as qLDPC code
surgery~\cite{Cohen_2022_surgery,Cross_2024_surgery,Zheng_2025_highrate_surgery,Berent_2026_lifted_surgery,Zhou_2026_algebraic_surgery,Maskara_2026_convolution}.
Universal computation, however, also requires non-Clifford resources, and preparing magic states on
high-rate codes at low overhead remains a key bottleneck.

On topological codes, magic state
cultivation~\cite{Gidney_2024_magic,Vaknin_2025_cultivation,Chen_2025_rp2,Claes_2025_surface,Sahay_2025_fold}
has lowered the cost of preparing $\ket{T}$ states far below traditional
distillation~\cite{Bravyi_2005_15to1,Bravyi_2012_3to1,Litinski_2019_magic}, down to the CNOT scale,
by postselecting on a small host and then escaping to a code with larger distance. Because each topological block
encodes only a single logical qubit, however, the post-cultivation escape and stabilizer rounds
still carry an $O(d^{2})$ space overhead per magic state. Using these states for computation on high-rate codes further requires an
interface between the topological blocks and the high-rate blocks, which adds its own overhead.
Several recent schemes instead target magic-state preparation directly on high-rate codes,
but each carries trade-offs: direct injection yields noisy states that still require
distillation~\cite{Zhang_2025_constant_injection,Liu_2026_insitu_injection}; adapter-based
cultivation merges the host with large auxiliary surface-code structures and remains in the
megaquop regime~\cite{Xu_2025_batched}; and CCZ factories based on three-dimensional codes deliver
states in fixed entanglement patterns governed by the cup product on host codes with restricted
Clifford gate sets~\cite{Menon_2026_singleshot,Hirasaki_2026_ccz}. Efficiently preparing
high-fidelity, addressable~\cite{He_2025_addressable} magic states on high-rate codes well suited
to logical computation therefore remains an open problem.

In this work, we address this problem by developing resource-efficient magic state cultivation on
bicycle chain codes $\mathrm{BC}(\ell,m)$~\cite{Ismail_2026_star,Xu_2025_batched}, a tunable
family of self-dual bivariate bicycle codes encoding $2\ell$ logical qubits in $2\ell m$ physical
qubits. These codes carry the full transversal global Clifford group, a dihedral group of code
automorphisms,\footnote{In the notation of \cref{subsec:bc-code}, the group is generated by the translations along the chain
and the reflection $(\beta, i, j) \mapsto (1-\beta, -i, -j)$, which exchanges the two halves and maps each check row
$(ua, ub)$ to $(u^{*}a, u^{*}b)$, as $b = a^{*}$.} and a disjoint logical basis that allows the prepared magic states to be used in
parallel. Two structural properties of bicycle chain codes underpin our protocol. First, the base
instance $\mathrm{BC}(1,7)$ is equivalent to two copies of the $[[7,1,3]]$ Steane
code~\cite{Steane_1996}, allowing us to cultivate $\ket{T}$ states on Steane codes and switch them
directly into higher-distance bicycle chain codes for further processing without auxiliary adapter
codes. Second, the transversal Clifford gates of $\mathrm{BC}(\ell,7)$ allow a global magic check
to be measured directly on the high-rate code, further suppressing the error rate into the
gigaquop regime.

Building on these properties, \cref{fig:pipeline}(a) gives an overview of the protocol. Stage~1 cultivates $2\ell$ magic states
in parallel on Steane codes. Stage~2, the first measurement-based code switch, loads them---one
per logical qubit (each supported on a ring, \cref{fig:pipeline}(b))---into $\mathrm{BC}(\ell,7)$,
where the megaquop route ends. The gigaquop route adds a global double-check round on
$\mathrm{BC}(5,7)$ followed by a second code switch (Stage~3) that carries $\mathrm{BC}(5,7)$
together with Bell pairs into $\mathrm{BC}(5,13)$, ending with every logical qubit in $\ket{T}$.
Combining hard and soft-output postselection~\cite{Wills_2026_forced_gap} preserves the magic
distance while keeping the retry cost low.

We define the per-$T$-state error rate as $\varepsilon_T = 1-F_T$, where $F_T$ is the fidelity
to $\ket{T}$ averaged over the logical rings of accepted blocks.
At circuit-level depolarizing noise $p = 10^{-3}$, our megaquop route on
$\mathrm{BC}(3,7) = [[42,6,6]]$ achieves $\varepsilon_T = 4.31\times 10^{-7}$ with an
average of $2.92$ cultivation attempts and a space-time volume of $215$ qubit$\cdot$rounds
per magic state. This volume is a factor of $3.0$ to $31$ below that of cultivation on topological codes.
It is also a factor of about five below that of Ref.~\cite{Xu_2025_batched}, which shares our goal of cultivating
magic states on the same bicycle chain codes, and our error rate is over two orders of magnitude lower.
Our gigaquop route, passing through $\mathrm{BC}(5,7) = [[70,10,6]]$ to
$\mathrm{BC}(5,13) = [[130,10,10]]$, reaches $\varepsilon_T = 5.91\times 10^{-10}$ at
$2.45\times 10^{3}$ qubit$\cdot$rounds per magic state, a factor of $1.7$ to $42$ below
the volumes of topological-code cultivation at comparable error rates.

Beyond low space-time overhead, practical compilation on high-rate codes requires addressable
non-Clifford gates targeting chosen logical qubits rather than only global operations across an
entire block. Our protocol prepares addressable $T$ and $S$ resource states on arbitrary subsets
of logical qubits. On the megaquop route, this is achieved directly by selectively loading Steane
blocks onto the desired logical qubits. On the gigaquop route, where the second switch fixes
$\ell = 5$ and the global double check requires injecting every logical qubit, a batched code
switch~\cite{Xu_2025_batched} on the same data qubits simultaneously selects arbitrary subsets of
logical qubits for the resource states and transfers the output to any $\ell \ge 3$, converting
$2\ell$ blocks of $\mathrm{BC}(5,13)$ into ten blocks of $\mathrm{BC}(\ell,13)$.

In the remainder of this paper, \cref{sec:protocol} presents the components of our protocol: the bicycle chain codes, magic state cultivation,
the two code switches with their switching distances, and the global double check. On $\mathrm{BC}(5,7)$ this check
raises the code-level magic distance to $4$. These distances are code-level, counting faults as errors on the data,
and each is followed by a circuit-level analysis. The section then assembles the full protocol (\cref{subsec:protocol})
and describes the resource states for addressable logical gates (\cref{subsec:addressable}).
\Cref{sec:simulations} reports circuit-level simulations of the two routes at $p = 10^{-3}$.
\Cref{sec:batched-switching} constructs a batched code switch between bicycle chain codes of different chain
lengths $\ell$ without extra data qubits and proves that it preserves the code distance. The switch carries the gigaquop output to other $\ell$ and selects the resource rings.
\Cref{sec:comparison} compares our protocol with cultivation on topological codes and with magic state
preparation on other high-rate codes. The appendices give the proofs, circuits, and decoding details.

\section{Protocol and theory}
\label{sec:protocol}

\subsection{Bicycle chain codes}
\label{subsec:bc-code}

Bivariate bicycle (BB) codes \cite{Bravyi_2024_memory} are CSS quantum low-density parity-check codes
specified by two polynomials $a,b$ in the group algebra $\mathbb{F}_2[x,y]/(x^{\ell}-1,\, y^{m}-1)$.
The $n=2\ell m$ data qubits occupy two $\ell\times m$ periodic lattices.
We label each qubit $(\beta,i,j)$, where $\beta\in\{0,1\}$ labels the lattice.
The monomials of $a$ and $b$ specify the offsets of the qubits in each $X$ check on the first and second lattices, respectively.
We use the following family of self-dual BB codes with tunable parameters $\ell$ and $m$, called
\emph{bicycle chain codes} in Ref.~\cite{Ismail_2026_star}.
The ring size $m$ limits the distance $d$. For the ring sizes considered here, the chain length $\ell$
(the number of rings per half) sets the number of logical qubits at $2\ell$.
The weight-eight checks link the $2\ell$ rings into a chain. \Cref{fig:pipeline}(b) shows the rings as columns,
with red circles marking the eight qubits of one check.

The code $\mathrm{BC}(\ell,m)$ uses the weight-four polynomial
\begin{equation}
a(x,y) = 1 + y^{3} + x\,y^{2} + x\,y^{4},
\label{eq:bc-poly}
\end{equation}
together with its mirror image $b(x,y) = a(x^{-1},y^{-1})$ (denoted $a^{*}$). With $M_a$ the matrix of multiplication by $a$, that of $b$ is $M_a^{T}$, and the stabilizer generators are the rows of
\begin{equation}
H_X = H_Z = \left(M_a \mid M_a^{T}\right).
\label{eq:bc-check}
\end{equation}
The check $(r,j)$ has weight $8$: for each monomial $x^{s} y^{t}$ of $a$ it is supported on
$(r+s,j+t)$ in half 0 and on the reflected position $(r-s,j-t)$ in half 1.
The construction of $\mathrm{BC}(\ell,m)$ above, including the polynomial $a$ and the self-dual choice
$b = a^{*}$, follows Refs.~\cite{Ismail_2026_star,Xu_2025_batched}. The checks obey
$\ell$ product relations: for each $r \in \mathbb{Z}_\ell$, the $m$ checks $(r,j)$, $j \in \mathbb{Z}_m$, multiply to the identity.
\Cref{lem:rank} (\cref{app:rank-footprint}) proves
$\operatorname{rank}\,H = \ell(m-1)$ for $H = H_X = H_Z$, hence the $2\ell$ logical qubits, for every $\ell$ and every
odd $m$ with $5 \nmid m$, which covers all instances of \cref{tab:bc-instances}.

The logical qubits sit on the $2\ell$ \emph{rings}: the ring $(\beta,i)$,
$\beta \in \{0,1\}$, $i \in \mathbb{Z}_\ell$, consists of the $m$ qubits $(\beta,i,j)$, $j \in \mathbb{Z}_m$. The ring operators $\bar{X}_{\beta i}$ and $\bar{Z}_{\beta i}$, the
products of $X$ and of $Z$ over the ring, commute with every check---each check intersects a
ring in an even number of qubits, zero or two for $\ell \ge 2$ (\cref{lem:nl-footprint,cor:nl-ring-parity} of
\cref{app:rank-footprint};
\cref{fig:switch-loading}(a) draws the case $m = 7$)---and are independent of the stabilizers;
for odd $m$, $\bar{X}_{\beta i}$ anticommutes only with $\bar{Z}_{\beta i}$. The $2\ell$
\emph{ring-operator pairs} $(\bar{X}_{\beta i}, \bar{Z}_{\beta i})$ therefore realize the logical qubits on pairwise disjoint qubit
supports, as also noted in Ref.~\cite{Xu_2025_batched}.

Self-duality makes the $X$ and $Z$ distances equal. The ring operators are weight-$m$ logical
operators, so $d \le m$; in every instance of \cref{tab:bc-instances} the distance
lies strictly below this bound, and at fixed $m$ it still depends on $\ell$ (for $m = 7$ it
rises from $3$ at $\ell = 1$ to $6$ for every tabulated $3 \le \ell \le 7$).

\begin{table}[t]
\caption{Bicycle chain code instances $\mathrm{BC}(\ell,m)$ with generating polynomial
\eqref{eq:bc-poly}. Distances $d$ are exact, obtained by integer programming as in Ref.~\cite{Liang_2025_selfdual_bb},
with one mixed-integer program per logical coset. The instances simulated in this work are shown in bold. The megaquop route applies to $\mathrm{BC}(\ell,7)$ for any
$\ell \ge 3$; we simulate $\mathrm{BC}(3,7) = [[42,6,6]]$. The gigaquop route uses $\mathrm{BC}(5,7) = [[70,10,6]]$ and
$\mathrm{BC}(5,13) = [[130,10,10]]$.}
\label{tab:bc-instances}
\setlength{\tabcolsep}{4pt}
\begin{tabular}{lcccc@{\hspace{1.6em}}lcccc}
\toprule
$(\ell,m)$ & $n$ & $2\ell$ & $d$ & $2\ell/n$ & $(\ell,m)$ & $n$ & $2\ell$ & $d$ & $2\ell/n$ \\
\midrule
$(1,7)$ & 14 & 2 & 3 & $1/7$ & $(1,9)$ & 18 & 2 & 5 & $1/9$ \\
$(2,7)$ & 28 & 4 & 5 & $1/7$ & $(2,9)$ & 36 & 4 & 6 & $1/9$ \\
{\boldmath$(3,7)$} & {\boldmath$42$} & {\boldmath$6$} & {\boldmath$6$} & {\boldmath$1/7$} & $(3,9)$ & 54 & 6 & 6 & $1/9$ \\
\cmidrule(lr){6-10}
$(4,7)$ & 56 & 8 & 6 & $1/7$ & $(1,11)$ & 22 & 2 & 6 & $1/11$ \\
{\boldmath$(5,7)$} & {\boldmath$70$} & {\boldmath$10$} & {\boldmath$6$} & {\boldmath$1/7$} & $(2,11)$ & 44 & 4 & 6 & $1/11$ \\
$(6,7)$ & 84 & 12 & 6 & $1/7$ & $(3,11)$ & 66 & 6 & 8 & $1/11$ \\
\cmidrule(lr){6-10}
$(7,7)$ & 98 & 14 & 6 & $1/7$ & $(1,13)$ & 26 & 2 & 5 & $1/13$ \\
 & & & & & $(2,13)$ & 52 & 4 & 8 & $1/13$ \\
 & & & & & $(3,13)$ & 78 & 6 & 10 & $1/13$ \\
 & & & & & $(4,13)$ & 104 & 8 & 10 & $1/13$ \\
 & & & & & {\boldmath$(5,13)$} & {\boldmath$130$} & {\boldmath$10$} & {\boldmath$10$} & {\boldmath$1/13$} \\
\bottomrule
\end{tabular}
\end{table}

\begin{theorem}[$\mathrm{BC}(1,7)$ is two Steane codes]
\label{thm:bc17-steane}
Setting $\ell = 1$ gives $g = a(1,y) = 1 + y^2 + y^3 + y^4$ (Notation), with mirror image
$g^{*} = 1 + y^3 + y^4 + y^5$. For each Pauli type, the stabilizer group of $\mathrm{BC}(1,7)$ is generated by the
rows $(y^{j}g \mid 0)$ and $(0 \mid y^{j}g^{*})$, $j \in \mathbb{Z}_7$. Each half thus carries a $[[7,1,3]]$ Steane
code \cite{Steane_1996}, half~1 in the mirror orientation $j \mapsto -j$, and $\mathrm{BC}(1,7) = [[14,2,3]]$ is
their direct sum, the first entry of \cref{tab:bc-instances}.
\end{theorem}

The proof is in \cref{app:bc17-steane}.
\Cref{thm:bc17-steane} places the Steane code in the bicycle chain family as its $\ell = 1$ member, with the same
cyclic structure along a ring of seven qubits. This structural kinship makes the Steane code a natural entry for magic states: the first switch loads one Steane block per ring, instead of the costly
route of injecting magic states into the high-rate code directly \cite{Zhang_2025_constant_injection,Liu_2026_insitu_injection}, and its fault tolerance is analyzed in \cref{subsec:switching}.

From here on, apart from this base case, the number of rings per half is $\ell \ge 3$ and the ring
size is $m \in \{7, 13\}$: the first switch targets $\mathrm{BC}(\ell,7)$ and the second
$\mathrm{BC}(\ell,13)$.

\subsection{Magic state cultivation}
\label{subsec:cultivation}
Our protocol takes as input magic states cultivated on the Steane $[[7,1,3]]$ code \cite{Steane_1996}.
Magic state cultivation \cite{Gidney_2024_magic} prepares a logical $\ket{\bar T}$ inside a small host code by
postselection: a noisy $\ket{\bar T}$ is injected by a non-fault-tolerant circuit, after which the host stabilizers
and a Clifford observable $\mathcal{A}$ whose $+1$ eigenstate is the target state are measured repeatedly,
and we discard the attempt if any detection event occurs.
On the Steane code, the distance-$3$ color code, $\mathcal{A} = H_{X,-Y}^{\otimes 7}$ with
$H_{X,-Y} = (X-Y)/\sqrt{2} = T^{\dagger}XT$.
With $\bar X = X^{\otimes 7}$ and $\bar Z = Z^{\otimes 7}$, transversal $S$ acts as
$\bar S^{\dagger}$, and $H_{X,-Y} = e^{-\mathrm{i}\pi/4}XS$, so $\mathcal{A}$ acts exactly as $\bar H_{X,+Y} = \bar T\bar X\bar T^{\dagger}$,
whose $+1$ eigenstate is $\ket{\bar T} = \bar T\ket{\bar +}$.

Rounds that measure only the host-code stabilizers are called \emph{stabilizer rounds}. They detect errors
that take the state out of the code space, but not a logical error that turns $\ket{\bar T}$ into the
orthogonal eigenstate of $\mathcal{A}$. Detecting such errors is the task of the magic check.

\begin{definition}[Magic check]
\label{def:magic-check}
A magic check~\cite{Gidney_2024_magic,Vaknin_2025_cultivation} is a postselected measurement of the transversal observable
$\mathcal{A} = H_{X,-Y}^{\otimes n}$.
The state is \emph{correct} if its encoded logical state is the target magic state, and \emph{wrong} otherwise.
For a wrong state that the ideal check would reject, the probability of passing the noisy check while
remaining wrong is $p_{\mathrm{w}\to\mathrm{w}} \propto p^{\nu}$, where $\nu$ is the minimum number of faults with
which such a state passes the check. A check with $\nu = 2$ is a \emph{double check}.
A round that consists of a magic check is a magic-check round.
\end{definition}

A magic check can also spoil a correct state---only through a fault pattern invisible to the host
stabilizers, which needs at least $d$ errors on a distance-$d$ host:
the probability of this scales as $p^{d}$ \cite{Vaknin_2025_cultivation}. Cultivation thus filters out wrong
states check by check, down to the floor set by the host code. These two channels set the magic distance
defined below; together with the distance of the stabilizer rounds (\cref{subsec:protocol}), it determines
the logical error rate of the final state.
All magic checks in our protocol are double checks: one on the Steane code, with two $Z$ flags following
Ref.~\cite{Chan_2026_degraded} (circuit in \cref{app:stage1-sim}), and a global double check on $\mathrm{BC}(5,7)$
(\cref{subsec:bc-check}; circuit in \cref{app:double-check}).

\begin{definition}[Magic distance]
\label{def:magic-distance}
The magic distance $d_{\mathrm{magic}}$ of a kept magic state is the leading-order exponent in the
physical error rate $p$ of the probability that the state is wrong: $O(p^{d_{\mathrm{magic}}})$.
\end{definition}

When every wrong component is rejected by an ideal check, as on a single-logical-qubit host,
the magic checks (\cref{def:magic-check}) build up the magic distance as a cascade.
The injected state is wrong with probability $O(p)$, so
$d_{\mathrm{magic}} = 1$. The state is wrong and passes the first check with probability
$O(p \cdot p^{\nu}) = O(p^{1+\nu})$. After $t$ magic checks
\begin{equation}
d_{\mathrm{magic}} = \min(1 + t\,\nu,\ d),
\label{eq:magic-cascade}
\end{equation}
the cap coming from the host floor. This relies on the conditional suppression
$p_{\mathrm{w}\to\mathrm{w}} \propto p^{\nu}$, whose exception on multi-qubit hosts is treated in \cref{subsec:bc-check}.
Double checks ($\nu = 2$) give the cascade $1 \to 3 \to 5$ used in
Refs.~\cite{Gidney_2024_magic,Vaknin_2025_cultivation,Chen_2025_rp2,Claes_2025_surface}. Cultivation \cite{Gidney_2024_magic}
double-checks once at host distance $3$ and again after growing to distance $5$; our Stage~1 follows
Ref.~\cite{Gidney_2024_magic} up to its first double check and stops at $d_{\mathrm{magic}} = 3 = d$.
The gigaquop route adds a global double check on $\mathrm{BC}(5,7)$ after the first switch
(\cref{fig:pipeline}(a)), but the cascade then stops at $4$, not $5$: the check sees only the eigenvalue
of the logical $H$ product of the $2\ell$ logical qubits, so errors flipping an even number of rings
pass even an ideal check (\cref{prop:bc-check-distance}).

Ref.~\cite{Gidney_2024_magic} follows cultivation with an escape stage that moves the state to a code of larger
distance, since the cultivated state is too good for its small host. We use only the pre-escape part, injection and
cultivation on the Steane code; the move to larger distance is made by the code switches of
\cref{subsec:switching}. The kept-state error rate $p_{\mathrm{init}}$ of this stage is the
input error of the first switch (\cref{subsec:sim-stage1,app:noise}).%

\subsection{Fault tolerance of code switching}
\label{subsec:switching}

The cultivated Steane states of Stage~1 are carried to codes with larger distance by two code switches
(\cref{fig:pipeline}(a)). The first switch takes
the $2\ell$ states to $\mathrm{BC}(\ell,7)$ (Stage~2), where the megaquop route stops.
The gigaquop route, at $\ell = 5$ (see below), adds a second switch that takes $\mathrm{BC}(\ell,7)$ together
with Bell pairs to $\mathrm{BC}(\ell,13)$ (Stage~3). Without faults a switch preserves the encoded
information exactly (\cref{thm:switch-noiseless,thm:switch-noiseless2}). Fault tolerance is
quantified by the switching distance
$d_{\mathrm{switch}}$ defined below: it is $3$ for the first switch and, for the second, $3$ when $5 \nmid \ell$ and
$4$ when $5 \mid \ell$ (\cref{thm:switch-step1,thm:switch-step2}).

\textbf{Switching principle.} Both switches follow one scheme: the loaded state is placed on the
new code ring by ring, and the new checks are then measured directly. Each stabilizer round prepares
$X$- and $Z$-type ancilla qubits, applies the interleaved depth-eight CX schedule of
Ref.~\cite{Ismail_2026_star}, and reads out the ancillas. The $X$- and $Z$-type checks of a CSS code
commute, so measuring them in one round is equivalent to measuring one Pauli type after the other,
the form used in the theorems below.

In the first stabilizer round after loading, the \emph{switching round}, the known outcomes are those of the
\emph{common stabilizer} $I$: the products of new checks that are also products of \emph{input stabilizers}
(the stabilizers of the loaded state, namely the checks of the old code together with those of any
freshly prepared qubits). Comparing these outcomes with their known values
gives the first layer of detectors; per Pauli type it consists of $3\ell$ products of check rows in $I$ and the
$\ell$ product relations among the checks, with four further elements for the second switch with $5 \mid \ell$
(below). Later layers take differences of consecutive rounds.

Let
$\mathcal{G}$ be the switching window, the group generated by the input
stabilizers and the checks of the new code. An error $e$ is \emph{undetectable} if it commutes with every element of
$I$ (written $e \perp I$), that is, triggers no first-layer detector, and \emph{harmful} if it is not generated by $\mathcal{G}$, membership in $\mathcal{G}$ being read up to a phase. The switching
distance is
\begin{equation}
d_{\mathrm{switch}} \;=\; \min\{\, \operatorname{wt}(e) : e \perp I,\ e \notin \mathcal{G} \,\}.
\label{eq:switch-distance}
\end{equation}

\begin{figure}[t]
\includegraphics[width=\columnwidth]{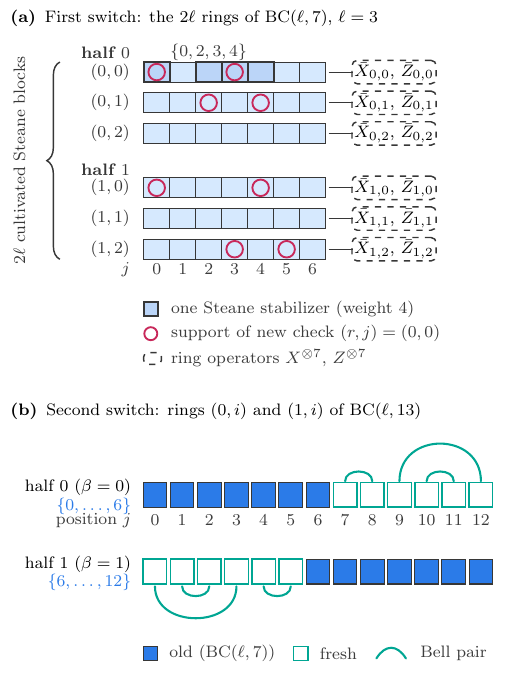}
\caption{Loading for the two switches. (a) First switch: $\mathrm{BC}(\ell,7)$
loaded with the $2\ell$ cultivated Steane blocks, drawn at $\ell = 3$. Each strip is one ring $(\beta, i)$ of $7$
qubits; shading marks the Steane stabilizers (the weight-$4$ pattern $\{0,2,3,4\}$ and its cyclic shifts), one of them
shown darker on ring $(0,0)$. %
Circles mark the support of one new check, $(r,j) = (0,0)$, shared by its $X$- and $Z$-type versions;
it meets four rings in two qubits each, so has even weight on every ring. (b) Second switch: loading of the two rings $(0,i)$ and $(1,i)$ of $\mathrm{BC}(\ell,13)$.
The old $\mathrm{BC}(\ell,7)$ positions (filled) are $\{0,\ldots,6\}$ on half~0 and
$\{6,\ldots,12\}$ on half~1, offset by the embedding shift $C = (0,6)$; each of the three
fresh position pairs (hollow) carries one Bell pair. All rings alike.}
\label{fig:switch-loading}
\end{figure}

\Cref{app:window} places $d_{\mathrm{switch}}$ in the gauge-fixing picture of
Ref.~\cite{Vuillot_2019_gauge}, through the center and the dressed logical operators of
$\mathcal{G}$.
The notion also generalizes the code growth of the original cultivation protocol
\cite{Gidney_2024_magic}.
There every old stabilizer, extended where needed by stabilizers of the fresh qubits, remains a stabilizer
of the larger code and so lies in $I$; an undetectable harmful error must then be a logical operator of the
old code, and $d_{\mathrm{switch}}$ is at least the old distance. The bicycle chain codes lack this relation:
the old checks are in general not products of new checks, so $d_{\mathrm{switch}}$ can lie below the old
distance, as in the second switch below (cf.\ temporal-boundary distance reductions in
Refs.~\cite{Higgott_2023_fragile,Tsai_2024_xy}).

\textbf{First switch (Stage~2): $2\ell$ Steane codes to $\mathrm{BC}(\ell,7)$.}
The $2\ell$ cultivated Steane blocks are placed one per ring of $\mathrm{BC}(\ell,7)$
(\cref{fig:switch-loading}(a)), all with the same stabilizer pattern and in the loading orientation of
\cref{app:switch-step1}, and the checks of \cref{eq:bc-check} are measured.

\begin{theorem}
\label{thm:switch-noiseless}
Load $\mathrm{BC}(\ell,7)$ with $2\ell$ Steane blocks, one per ring in any orientation, and let the
switching measurement be the check rows of $\mathrm{BC}(\ell,7)$. Then the $2\ell$ ring-operator pairs
$(\bar X_{\beta i}, \bar Z_{\beta i})$ (\cref{subsec:bc-code}) form a symplectic basis of the logical space of both
the loaded Steane blocks and $\mathrm{BC}(\ell,7)$, so the noiseless switch implements the identity on the
encoded information.
\end{theorem}

The proof is in \cref{app:switch-noiseless}.

For the first switch the input stabilizers are those of the loaded
Steane blocks, and the $3\ell$ first-layer products form a basis of $I$ for every $\ell$, so
$\dim I = 3\ell$ per Pauli type (\cref{lem:step1-generators}).%

\begin{theorem}
\label{thm:switch-step1}
\leavevmode
\begin{itemize}
\item[(i)] Load the $2\ell$ rings of $\mathrm{BC}(\ell,7)$ with Steane $[[7,1,3]]$ blocks in the
same orientation: both halves carry the stabilizer pattern of $a(1,y)$,
not its mirror.
\item[(ii)] The input stabilizers are those of the loaded Steane blocks.
\end{itemize}
Then $d_{\mathrm{switch}}(\ell) = 3$ for every $\ell \ge 3$.
\end{theorem}

\Cref{thm:switch-step1} is proved in \cref{app:switch-step1}.

The value $3$ is saturated by the weight-$3$ logical representatives of the Steane code, which
persist through the switch as undetectable harmful errors.

\textbf{Second switch (Stage~3): $\mathrm{BC}(\ell,7)$ plus Bell pairs to $\mathrm{BC}(\ell,13)$.}
The $\mathrm{BC}(\ell,7)$ block is embedded ring-wise into $\mathrm{BC}(\ell,13)$, and the \emph{fresh}
positions, those left unoccupied, hold Bell pairs $\ket{\Phi^+}$, each prepared at the start of the switch by a
CX from a qubit reset in the $X$ basis onto one reset in the $Z$ basis.

\begin{theorem}
\label{thm:switch-noiseless2}
Load $\mathrm{BC}(\ell,13)$ as in \cref{fig:switch-loading}(b): $\mathrm{BC}(\ell,7)$ embedded ring-wise by
$(\beta, i, j') \mapsto (\beta, i, j' + C_\beta)$ with $C = (0, 6)$, plus one Bell pair
$\ket{\Phi^+}$ on each of the three fresh position pairs of every ring, and measure the check
rows of $\mathrm{BC}(\ell,13)$. Then the $2\ell$ ring-operator pairs of $\mathrm{BC}(\ell,13)$ form a symplectic
basis of the logical space of both $\mathrm{BC}(\ell,13)$ and the loaded state, the embedded $\mathrm{BC}(\ell,7)$
state tensored with the $6\ell$ Bell pairs.
On each ring the ring operator of each Pauli type equals the old seven-qubit one times the
ring's three Bell-pair rows of that type, so the noiseless switch implements the identity on the
encoded information.
\end{theorem}

The proof is in \cref{app:switch-noiseless}. The noiseless statement does not depend on which
fresh positions of a ring are paired; the pairing of \cref{fig:switch-loading}(b) matters only for
$d_{\mathrm{switch}}$ (\cref{app:switch-step2}).

For the second switch, the $3\ell$ first-layer products span $I$ per Pauli type when $5 \nmid \ell$;
when $5 \mid \ell$, four additional products are needed to span $I$ and supply the four extra detectors
(\cref{lem:step2-common}).

\begin{theorem}
\label{thm:switch-step2}
Load $\mathrm{BC}(\ell,13)$ as in \cref{thm:switch-noiseless2}, so that the input
stabilizers are the embedded $\mathrm{BC}(\ell,7)$ checks together with
one $ZZ$ row (for the $Z$ type) and one $XX$ row (for the $X$ type) per Bell pair. Then, for the switching distance
defined in \cref{eq:switch-distance},
\begin{itemize}
\item[(i)] $d_{\mathrm{switch}}(\ell) = 3$ for every $\ell \ge 3$ with $5 \nmid \ell$;
\item[(ii)] $d_{\mathrm{switch}}(\ell) = 4$ for every $\ell$ with $5 \mid \ell$, in particular $d_{\mathrm{switch}}(5) = 4$.
\end{itemize}
\end{theorem}

\Cref{thm:switch-step2} is proved in \cref{app:switch-step2} for every $\ell$, from the
module structure of $I$ under ring translation.

For $5 \nmid \ell$ the value $3$ is saturated by weight-$3$ errors confined to a single $13$-qubit
ring. %
These errors commute with the $3\ell$ products for every $\ell$. When $5 \mid \ell$ the four added elements
detect every harmful weight-$3$ error, and the distance rises to $4$, which is why the gigaquop route
uses $\ell = 5$ (\cref{fig:pipeline}(a)).

\textbf{Circuit-level analysis.} \Cref{thm:switch-step1,thm:switch-step2} are code-level statements. Since only the common stabilizer $I$ of the
switching window supplies the first-layer detectors, the switching distance lies below the distance $d$ of the new code for every $\ell$.
At the circuit level, three kinds
of fault enter beyond data errors on the loaded state:
\begin{itemize}
\item[(i)] \emph{Bell-pair preparation faults.} A fault in the preparation of a Bell pair acts as an
error of weight at most one on that pair (\cref{app:applicability}) and is therefore covered by the code-level
count.
\item[(ii)] \emph{Measurement errors.} A single measurement error in the switching round flips a first-layer
detector against its known value and is rejected by the hard postselection of that round
(\cref{subsec:protocol}); a reset error of an ancilla acts in the same way.
\item[(iii)] \emph{Faults inside the round.} The checks of a round are measured by eight CX layers
(\cref{app:switch-circuits}), so a CX fault acts on the data partway through the round: a fault on a data
qubit as a single-qubit error seen by only some checks of the round, and a fault on an ancilla, spread by the
later CX gates, as a data error of higher weight (a hook error). Whether these faults lower the distance
depends on the schedule.
\end{itemize}
To settle (iii), together with every combination of the kinds above, we enumerate the low-weight fault
combinations of the detector error models exactly, over every fault location of the noise model. The models use the noise of \cref{app:noise} and input blocks free
of logical error ($p_{\mathrm{init}} = 0$); the minimum number of faults does not depend on $p$. For the first switch, at $\ell = 3$ and $5$, the smallest
combination that evades every detector while flipping an observable has three faults, matching
\cref{thm:switch-step1}. For the second switch at $\ell = 5$, the
smallest such combination has four faults, and these are the weight-$4$ errors of
\cref{app:switch-step2}: faults inside the round do not lower the distance. With the hard postselection of the
switching rounds, the first switch at $\ell = 3$ and $5$ thus opens no failure channel of order below $p^{3}$, and the second
switch at $\ell = 5$ none below $p^{4}$. The input error $p_{\mathrm{init}}$ of Stage~1 enters
separately (\cref{subsec:sim-stage1,app:noise}).
Although hook errors do not lower $d_{\mathrm{switch}}$, in the first switch three faults can still place
weight-$3$ logical errors on two rings; these can pass the global double check and set the circuit-level
magic distance (\cref{subsec:bc-check}).

\subsection{Global double check on bicycle chain codes}
\label{subsec:bc-check}
Only the gigaquop route checks the magic states again on $\mathrm{BC}(5,7)$, with a \emph{global double check}:
a double check of the product of several logical operators at once, here the product of $\bar H_{X,+Y}$ over all
$2\ell$ logical qubits, measured as the single transversal observable $\mathcal A$ (\cref{lem:bc-check-product}),
rather than a separate double check of each logical operator.
This works because bicycle chain codes are self-dual with every stabilizer weight divisible by four, so that
$\mathcal A$ preserves the code space, and because each logical qubit has its $X$ and $Z$ operators on its own ring,
so that $\mathcal A$ splits into one logical gate per ring; on rings of $m=7$ qubits this gate is $\bar H_{X,+Y}$
(\cref{lem:bc-check-product}).
For a code with several logical qubits, \cref{eq:magic-cascade} does not follow:
such a product check measures only the product of the $2\ell$ eigenvalues, so it rejects a wrong state with an odd
number of flipped logical qubits but passes one with an even number, even when the check is ideal. The statements below hold on the code space with all stabilizer signs $+1$; the random
signs left by the first switch are handled in \cref{app:double-check}.

\begin{lemma}[The check as a product of ring gates]
\label{lem:bc-check-product}
On the code space of $\mathrm{BC}(\ell,7)$, exactly and with no residual phase,
\begin{equation}
\mathcal A = H_{X,-Y}^{\otimes n} = \prod_{\beta,i}\bar H_{X,+Y};
\label{eq:bc-ring-factor}
\end{equation}
in particular, $\ket T^{\otimes2\ell}$ is its $+1$ eigenstate.
\end{lemma}
The proof is in \cref{app:bc-check-op}.

\begin{lemma}[Acceptance by an ideal check]
\label{lem:bc-ideal-check}
Let a logical Pauli $\bigotimes_s P_s$, with $s=(\beta,i)$ running over the $2\ell$ rings, act on $\ket T^{\otimes2\ell}$ in
$\mathrm{BC}(\ell,7)$; let $J=\{s:P_s\ne \mathbf{1}\}$ be the affected rings, and $\ket{T^\perp}$ the $-1$ eigenstate of
$\bar H_{X,+Y}$ on a ring. Then $P_s\ket{T}$ is $\ket{T^\perp}$ for $P_s=\bar Z$ and an equal-weight superposition of
$\ket{T}$ and $\ket{T^\perp}$ for $\bar X$, $\bar Y$, and an ideal measurement of $\mathcal A$, kept on $+1$, keeps
exactly the components with an even number of rings in $\ket{T^\perp}$. Hence:
\begin{itemize}
\item[(i)] For $|J|\le1$, it either rejects the state or returns the target state.
\item[(ii)] For $|J|\ge2$, if every affected ring carries $\bar Z$, the state is rejected for odd $|J|$ and accepted,
wrong, for even $|J|$; otherwise a wrong component is accepted with nonzero probability.
\end{itemize}
\end{lemma}
The proof is in \cref{app:bc-check-accept}.

\begin{proposition}[Code-level magic distance after the global double check]
\label{prop:bc-check-distance}
Count one fault per single-qubit data error and three per wrong Stage-1 input block, three being the magic distance
$d_{\mathrm{magic}} = 3$ of Stage~1 (\cref{subsec:cultivation}).
In the first switch to $\mathrm{BC}(5,7)$, every wrong component of cost $3$ acts on a single ring, so an ideal check
removes it (\cref{lem:bc-ideal-check}(i)): a first-window error that passes the first-layer detectors needs at least
three faults, and with three it lies on one ring, while a wrong Stage-1 input is a single-ring $\bar Z$.
The lightest first-window error that survives the check has weight $4$: one fault on each of
the four rings met by one BC check (\cref{app:bc-check-sources}).
Hence the global double check raises the code-level magic distance from $3$ to $4$.
\end{proposition}
\Cref{prop:bc-check-distance} is proved in \cref{app:bc-check-sources}.

Denote the weight of this lightest first-window surviving error by $w_{\mathrm{blind}}$. Counting all channels,
\begin{equation*}
d_{\mathrm{magic}}=\min(3+\nu,\ 2\cdot3,\ d,\ w_{\mathrm{blind}})=\min(5,6,6,4)=4:
\end{equation*}
\begin{itemize}
\item[(i)] $3+\nu$: one wrong input leaks through the noisy check with $\nu$ further faults, the value $1+t\,\nu$ of
\cref{eq:magic-cascade} at $t=2$;
\item[(ii)] $2\cdot3$: two wrong inputs flip two rings, an even number, and pass even an ideal check; as each block
is verified by Stage~1 before the switch, this channel is second order in the input error (\cref{rem:bc-check-compare});
\item[(iii)] $d$: the host-code floor of \cref{subsec:cultivation}---a fault pattern on $\mathrm{BC}(5,7)$ that spoils a
correct state without triggering its stabilizers needs at least $d$ faults, regardless of parity;
\item[(iv)] $w_{\mathrm{blind}}$: the weight-four errors of \cref{prop:bc-check-distance} cost $w_{\mathrm{blind}}$ faults;
they arise in the first switching window, after the per-block verification, which therefore does not suppress them.
\end{itemize}

The check thus plays its traditional role: it filters out the wrong states inherited from the
preceding stages, the $p_{\mathrm{init}}$ channel, whose single-ring components now leak only
through two further circuit faults, at order $p^{5}$ instead of $p^{3}$. What the multi-qubit host
adds is the blind spot of order $p^{4}$; the compact design of the check circuit
(\cref{app:double-check}) keeps this contribution within the $10^{-9}$ regime at $p = 10^{-3}$,
the scale of the gigaquop route.
\Cref{lem:bc-ideal-check}(i) and \cref{prop:bc-check-distance} hold equally for a block with $\ket{Y}$ on every ring,
whose check measures $Y^{\otimes n}=\prod_{\beta,i}\bar Y_{\beta i}$ in place of $\mathcal{A}$ (\cref{cor:bc-check-y}).

\begin{remark}[Comparison with small multi-qubit codes]
\label{rem:bc-check-compare}
The weight-four blind spot of \cref{prop:bc-check-distance} arises in the first switching window.
Within the $\mathrm{BC}(5,7)$ code space, an undetectable Pauli acting nontrivially on two logical rings
has weight at least six. A smaller example of the same even-parity effect occurs within the code space of the
$[[6,2,2]]$ code of Ref.~\cite{Dasu_2025_magic}, where $Y_1Y_2$ acts as $\bar Y_0\bar Y_1$ and passes the ideal
$\bar H_0\bar H_1$ check.
Ref.~\cite{Kanomata_2026_two_layer} notes that two wrong inputs pass a product check on the $[[21,3,5]]$ code
for the same even-parity reason, and suppresses this two-input channel by verifying each Steane subblock before
embedding, as Stage~1 does here.
\end{remark}

\textbf{Circuit-level analysis.} The magic distances above, including those in \cref{fig:pipeline}(a), are
code-level fault counts. A single circuit fault can produce any code-level data fault, and a wrong Stage-1 input
arises at the same order $p^{3}$, so these counts bound the circuit-level distances from above; the circuit can
only lower them. We enumerated all combinations of at most three faults in the gigaquop circuit
(\cref{app:switch-circuits,app:double-check}) at $\ell=5$ and $p=10^{-3}$, with exact $T$ gates
\cite{Wang_2026_magna} and hard postselection. Its global double check measures $\mathcal{A}$ with three cat
states, as in the cat-state measurements of $H_{X,\pm Y}$ in
Refs.~\cite{Vaknin_2025_cultivation,Sahay_2025_fold}.

No one or two faults leave an accepted wrong state, and faults inside the check circuit alone need at least four
to leave one.
We find $70$ three-fault combinations, all in the first switching round. In each combination, three hook
errors each affect one qubit on each of two rings $s \neq s'$, producing a weight-$3$ logical error on each
ring and acting jointly as $\bar X_s\bar Z_{s'}$. The global check accepts the resulting state with probability
$1/2$, and the accepted state is always wrong (\cref{lem:bc-ideal-check}). This is channel (ii) of
\cref{prop:bc-check-distance}, reached with three faults instead of six because each hook error touches two rings.
The circuit-level magic distance is therefore $3$, but these combinations add only $9.8\times10^{-12}$ to the
infidelity of an accepted block.
At $p=10^{-3}$ the check thus comes close to an ordinary double check: the largest term of the leading-order
infidelity, $4.7\times10^{-10}$ of $7.1\times10^{-10}$, is the leakage of a wrong input through two further faults
that any check with $\nu=2$ leaves, while the terms specific to the multi-ring host, the blind spot and the
three-fault combinations above, add at most $1.8\times10^{-10}$ (\cref{app:bc-check-circuit}).
Flags on the first switch would remove these combinations and raise the circuit-level distance to $4$; we judge
that circuit not to be an economical choice and do not adopt it (\cref{app:bc-check-circuit}).

\subsection{Whole protocol overview and postselection method}
\label{subsec:protocol}
The protocol is organized by comparing two exponents of $p$. One is the magic distance
$d_{\mathrm{magic}}$ of the state
(\cref{def:magic-distance}). The magic checks build it up as in
\cref{eq:magic-cascade}, capped on $\mathrm{BC}(5,7)$ by $w_{\mathrm{blind}}$ (\cref{subsec:bc-check}). The
other is the error distance of the stabilizer rounds, which can only lower $d_{\mathrm{magic}}$. We describe the
hard and soft-output postselection used in the simulations, then follow both exponents through the two routes.

\phantomsection\label{subsec:decoding}%
\textbf{Hard postselection.} In the simulations of \cref{sec:simulations}, the stabilizer rounds that are
hard-postselected are the switching rounds; the magic checks are
postselected by definition (\cref{def:magic-check}).

\textbf{Soft-output postselection.} Shots that survive the hard postselection are then postselected on the soft output,
in the manner of the final-stage postselection of cultivation \cite{Gidney_2024_magic, Chen_2025_rp2}, which keeps a
shot according to a decoder-confidence statistic (the complementary gap in Ref.~\cite{Gidney_2024_magic}, a soft output in
Ref.~\cite{Chen_2025_rp2}). A surviving shot is decoded on its full
syndrome and retained only if its decoding confidence reaches a soft-output cutoff
$\tau$.
As the confidence we use the forced-gap confidence of Ref.~\cite{Wills_2026_forced_gap}, with its forced decodes
solved by belief propagation with ordered-statistics decoding (BP-OSD)~\cite{Panteleev_2021_bposd,Roffe_2020_bposd}, as suggested there, so that it is finite for the great majority of shots. Combined with a penalty
on the decoder's iteration count, this confidence lets the retained fraction be tuned continuously through
$\tau$ (\cref{app:soft-screening}).
The baseline decode, on the full syndrome without appended checks, uses Relay-BP
\cite{Muller_2025_relay_bp}, with parameters in \cref{app:relay-params}.

\textbf{Error distance of a stabilizer round.} The second
exponent, $D_{\mathrm{eff}}$ of \cref{thm:error-distance}, is set by the distance $D$ of the stabilizer round being run:
$D = d_{\mathrm{switch}}$ in a switching round, and $D = d$ in any other stabilizer round. All distances here are code-level; circuit-level effects such as
hook errors are treated in the circuit-level analyses of \cref{subsec:switching,subsec:bc-check}.

\begin{theorem}[Error distance of a stabilizer round]
\label{thm:error-distance}
Let a stabilizer round have distance $D$ and act on a state of magic distance $d_{\mathrm{magic}}$. Afterwards the kept state has
magic distance $\min\{d_{\mathrm{magic}},\, D_{\mathrm{eff}}\}$, where
\begin{enumerate}
\item[(i)] $D_{\mathrm{eff}} = D$ if the round is hard-postselected, i.e.\ every nontrivial syndrome is rejected;
\item[(ii)] $D_{\mathrm{eff}} = \lceil D/2\rceil$ if it is not, so that errors are corrected by minimum-weight decoding.
\end{enumerate}
\end{theorem}
\begin{proof}
At code level a fault is an error on the data. A kept state fails either because it entered the round wrong, with
probability $O(p^{d_{\mathrm{magic}}})$, or through a set of faults, earlier or in the round, that forms a harmful pattern on its
own; at leading order the two probabilities add, and the smaller exponent dominates. In (i) such a set must be a harmful
undetectable error, so it has at least $D$ faults, and one of weight $D$ exists by definition of $D$. A minimum-weight decoder corrects every error of weight below
$\lceil D/2\rceil$ and can be defeated by one of weight $\lceil D/2\rceil$ (for even $D$ this is a tie between two corrections), so in (ii) such a set has at least $\lceil D/2\rceil$ faults.
\end{proof}

For practical decoders such as Relay-BP \cite{Muller_2025_relay_bp}, part~(ii) holds approximately.
A round postselected on the soft output falls under (ii): soft-output postselection only lowers the
coefficient of the leading term. The theorem thus shows which stabilizer rounds must be hard-postselected:
exactly those with $\lceil D/2\rceil < d_{\mathrm{magic}}$.

\textbf{Megaquop route.} Stage~1 delivers a magic state with $d_{\mathrm{magic}} = 3$. In the switching round
$d_{\mathrm{switch}} = 3$, and without hard postselection the logical error rate would scale as $p^{2}$; the round is
therefore hard-postselected, and $d_{\mathrm{magic}}$ stays $3$. On $\mathrm{BC}(\ell,7)$, $3\le\ell\le7$, we have $d = 6$, so the later rounds
need no hard postselection: $\lceil 6/2\rceil = 3$.

\textbf{Gigaquop route.} The gigaquop route begins the same way, reaching $d_{\mathrm{magic}} = 3$ on $\mathrm{BC}(5,7)$.
The global double check is hard-postselected too and raises the code-level magic distance from $3$ to $4$
(\cref{prop:bc-check-distance}).
No stabilizer round of $\mathrm{BC}(5,7)$ runs between that check and the second switch, so
$d_{\mathrm{magic}} = 4$ at the start of Stage~3. Its switching round has $d_{\mathrm{switch}} = 4$
and is hard-postselected, preserving $d_{\mathrm{magic}} = 4$. On $\mathrm{BC}(5,13)$ we have $d = 10$ and
$\lceil 10/2\rceil = 5 \ge 4$, so the remaining rounds can be postselected on the soft output without lowering
this code-level distance.

\textbf{Design rule of the switches.} Both routes rest on three conditions, none specific to bicycle chain codes.
First, the loaded codes and the new code share a logical basis, here the ring operators, so that measuring the
new checks acts as the identity on the logical qubits (\cref{prop:nl-ringwise}). Second, the common stabilizer $I$
is large enough that $d_{\mathrm{switch}} \ge d_{\mathrm{magic}}$, so that the hard-postselected switching round
preserves $d_{\mathrm{magic}}$ (\cref{thm:error-distance}(i)). Third, the new code has distance $d$ with
$\lceil d/2\rceil \ge d_{\mathrm{magic}}$, so that its later rounds can use soft-output postselection alone
without lowering $d_{\mathrm{magic}}$ (\cref{thm:error-distance}(ii)).

\subsection{Addressable resource states}
\label{subsec:addressable}
\begin{figure}[t]
\includegraphics[width=\columnwidth]{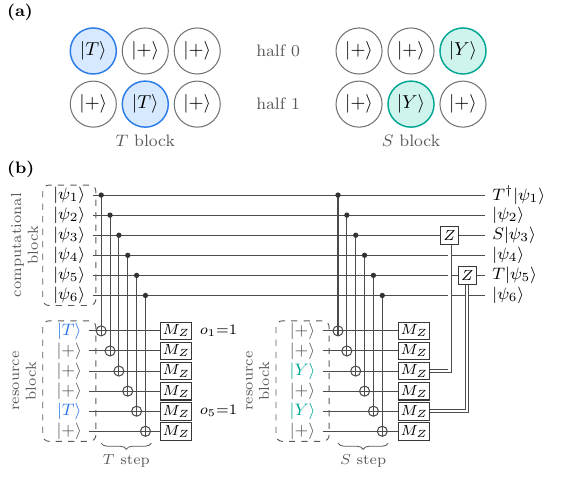}
\caption{Resource states for addressable logical gates. (a) A $T$ block and an $S$ block;
shaded rings carry $\ket{T}$ (in the $S$ block, $\ket{Y}$), the others
$\ket{+}$. (b) An example of two-step gate teleportation onto the six logical qubits $\ket{\psi_k}$ of a
computational block, each step a transversal CX onto a block of (a) and an $M_Z$ of every ring. The $T$ step gives
$o_1 = o_5 = 1$, leaving $T^{\dagger}$ on qubits $1$ and $5$. The $S$ step applies $S$ to qubits $3$ and
$5$, with outcome-conditioned Pauli corrections $Z$, so qubit $5$ ends with $ST^{\dagger} = T$ and qubit
$1$ keeps $T^{\dagger}$. In practice, the $S$ block is chosen from the desired $S$ pattern together with
the outcomes of the preceding $T$ step.}
\label{fig:addressable}
\end{figure}

On both routes our simulations inject a magic
state into every ring, i.e., into all $2\ell$ logical qubits, which eases the comparison of costs.
Teleportation through such uniformly injected blocks, however, realizes only global logical gates. The more
important requirement is addressable logical gates \cite{He_2025_addressable}: realized by gate
teleportation~\cite{Zhou_2000_teleportation}, they need resource states on designated logical qubits, as sketched in
\cref{fig:addressable}.
Each step of gate teleportation is a transversal logical CX from the computational block onto a resource block
followed by a $Z$ measurement of all its rings. A ring in $\ket{T}$ thereby applies $T$ to its logical qubit, or
$T^{\dagger}$ when the outcome is $1$; a ring in $\ket{+}$ is unchanged by the CX and needs no
correction. As $ST^{\dagger} = T$, an $S$ gate after outcome $1$ turns $T^{\dagger}$ into $T$. The correcting $S$ is itself an addressable gate, applied by a ring in
$\ket{Y}$ (prepared by the same cultivation flow as $\ket{T}$, with $\ket{Y}$ injected and the checks measuring
$\bar Y$ instead; \cref{app:s-resource}) and leaving only a Pauli $Z$. We therefore use $T$ blocks, with rings in $\ket{T}$ or $\ket{+}$, and $S$
blocks, with rings in $\ket{Y}$ or $\ket{+}$ (\cref{fig:addressable}(a)). Up to Pauli corrections, an
$S$ step applies $S$ to any chosen qubits, and one that covers the qubits left with $T^{\dagger}$ turns them
into $T$ (\cref{fig:addressable}(b)).

On the megaquop route,
the $2\ell$ logical qubits lie on pairwise disjoint rings, each loaded from its own Steane block, so any
subset of rings can be loaded with $\ket{T}$ (or $\ket{Y}$, for an $S$ block) and the others prepared in $\ket{+}$. On the
gigaquop route, the global double check after the first switch measures $\mathcal{A}$ on
$\mathrm{BC}(5,7)$ (\cref{subsec:bc-check}), so every ring must be injected; each block leaves the
route with every ring in $\ket{T}$ (or $\ket{Y}$). Which logical qubits carry which resource state is chosen afterwards,
by a batched code switch that requires no additional data qubits (\cref{sec:batched-switching}): ten $\mathrm{BC}(5,13)$ blocks,
each with every ring in $\ket{T}$ or every ring in $\ket{+}$ ($\ket{Y}$ in place of $\ket{T}$ for $S$ blocks), become ten blocks whose ring $c$ carries the state of old
block $c$, all with the same pattern.

\section{Numerical results}
\label{sec:simulations}
This section reports what the stages of \cref{fig:pipeline}(a) achieve: the cultivation of
Stage~1, the code switching of the megaquop route simulated on $\mathrm{BC}(3,7)$, and that
of the gigaquop route simulated on $\mathrm{BC}(5,7)$ and $\mathrm{BC}(5,13)$
(\cref{tab:bc-instances}), at the circuit-level depolarizing
rate $p = 10^{-3}$ (\cref{app:simulation}). We report the block error rate
$P_{\mathrm{block}}$ and the per-$T$-state error rate $\varepsilon_T$, together with the cost per magic state.
The switching rounds and the global double check of \cref{fig:pipeline}(a) are hard-postselected; the other noisy
rounds are decoded and postselected on the soft output as in \cref{subsec:decoding}.

\subsection{Stage~1: Cultivation}
\label{subsec:sim-stage1}
The simulated stage is the pre-escape protocol of \cref{subsec:cultivation}; its circuit and
the sampling method are described in \cref{app:stage1-sim}.

The data below are obtained from $10^{10}$ sampled shots. The run keeps a fraction $\eta = 0.67511$ of the injected shots, the keep rate of a single
Steane block, i.e.,\ an average of
$1/\eta = 1.4812$ cultivation attempts per kept magic state.

The run gives $2266$ logical errors in $6.751\times10^{9}$ kept shots, i.e.,\ a kept-state error
rate $p_{\mathrm{init}} = 3.356\times10^{-7}$, with Wilson $95\%$ interval
$[3.22,\,3.50]\times10^{-7}$.\footnote{This is an exact-$T$ result and needs no correction: the common
Clifford surrogate, with $T$ replaced by $S$, underestimates the rate---$3.42\times10^{-7}$ against
$9.73\times10^{-7}$ on the circuit of Ref.~\cite{Gidney_2024_magic}, whose double check has fault
distance $2$ at exact $T$ \cite{Chan_2026_degraded}.}
The corresponding data point of Ref.~\cite{Gidney_2024_magic}
(unitary injection at $p = 10^{-3}$) is $9.73\times10^{-7}$, from $338$ errors in
$3.473\times10^{8}$ kept shots;
our value is about one third of it. The difference comes from the check circuit, which
here carries $Z$ flags, and from the idling of the qubits.\footnote{Under the same noise model our
schedule is more compact than that of Ref.~\cite{Gidney_2024_magic}: every measured qubit is reset
one step before first use and measured one step after last use, whereas there resets and
measurements sit several idle, noisy steps away from first and last use. The six unmeasured
injection ancillas are reset again at the start of the stabilizer round, so their idling in between
does not matter.}

\subsection{Megaquop: Switching to \texorpdfstring{$\mathrm{BC}(3,7)$}{BC(3,7)}}
\label{subsec:sim-megaquop}
Retention, error rates, and costs of the two routes are defined in \cref{app:statistics,app:cost}.
The Stage-1 output of \cref{subsec:sim-stage1} enters the first switch of \cref{subsec:switching};
$\mathrm{BC}(3,7)$ then runs three noisy rounds, decoded and postselected on the soft output as in \cref{subsec:decoding}
with the parameters of \cref{app:relay-params}. We sample $5\times10^{8}$ shots.

\begin{figure}[!t]
\centering
\includegraphics[width=\columnwidth]{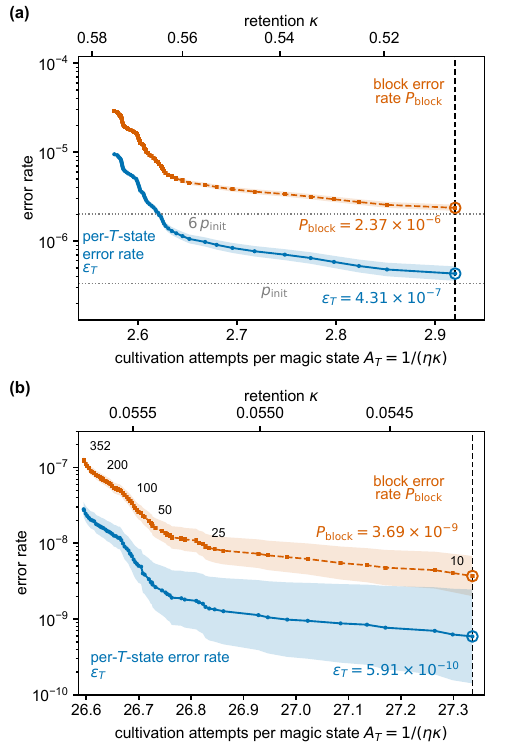}
\caption{Error rates against the cost per magic state at $p = 10^{-3}$ for (a) the megaquop route and (b) the
gigaquop route. The cost is the number of cultivation attempts per magic state,
$A_T = 1/(\eta\kappa)$ with $\eta = 0.67511$ (\cref{app:statistics}); top axes: retention $\kappa$. Block error rate
$P_{\mathrm{block}}$ (squares, dashed) and per-$T$-state error rate $\varepsilon_T$ (dots, solid) as the soft-output cutoff $\tau$
is swept, both at the same $\tau$ values. In (a) they are chosen on $P_{\mathrm{block}}$: points below the Wilson $95\%$ interval
of the previous one, along the unbroken run (gaps below $0.08$ in $A_T$) through the marked point. In (b) each is the
highest cutoff that leaves a given number of failed shots, from $352$ at the lowest cutoff down to $10$, kept at
least $0.003$ apart in $A_T$; numbers next to squares give this number at selected points.
The dashed vertical lines mark the operating points, open circles marking their
intersections with the two curves. Bands are Wilson $95\%$
intervals. Dotted lines in (a): the input floors $p_{\mathrm{init}}$ and $6\,p_{\mathrm{init}}$.}
\label{fig:route-cost}
\end{figure}

\textbf{Operating point.} \Cref{fig:route-cost}(a) sweeps the soft-output cutoff. We take the last
point of the sweep as the operating point, where the soft-output postselection keeps $\kappa = 0.507$
($A_T = 2.92$) and gives $P_{\mathrm{block}} = 2.37\times10^{-6}$ and $\varepsilon_T = 4.31\times10^{-7}$.
Without the soft-output postselection, under the hard postselection of the switching round alone, $\kappa = 0.650$ ($A_T = 2.28$),
$P_{\mathrm{block}} = 4.57\times10^{-5}$, and $\varepsilon_T = 1.54\times10^{-5}$; the soft-output postselection thus lowers
$P_{\mathrm{block}}$ by a factor of $19$ and $\varepsilon_T$ by a factor of $36$ for $28\%$ more attempts.
The same analysis for $\ket{Y}$ is shown in \cref{fig:route1-other}.

\textbf{Residual error floor.} Each of the $2\ell = 6$ input blocks carries the logical $\bar Z$
error of Stage~1 with probability $p_{\mathrm{init}}$ (\cref{app:noise}). It is a logical
operator of the block, triggers no detector of the switched code, and survives any postselection.
It sets a floor $2\ell\,p_{\mathrm{init}} = 2.01\times10^{-6}$ on $P_{\mathrm{block}}$ and
$p_{\mathrm{init}}$ on $\varepsilon_T$, since a $\bar Z$ counts with weight $1$ (\cref{app:statistics}). At
the operating point the floor accounts for $85\%$ of the failures.

\textbf{Larger $\ell$.} Although we present numerics only for $\ell = 3$, the construction applies
equally to $\mathrm{BC}(\ell,7)$ with $\ell > 3$, at the price of a lower retention and a higher
cost. Write the
retention as $\kappa = \kappa_h \kappa_s$, the fractions of shots that pass the hard
postselection and, of those, the soft-output postselection, and suppose $\kappa_s$ is independent of $\ell$. A shot consumes $2\ell$
kept Steane states and delivers $2\ell$ magic states, so the number of cultivation attempts per
magic state, $A_T(\ell) = [\eta\,\kappa_h(\ell)\,\kappa_s]^{-1}$ (\cref{app:statistics}), depends on
$\ell$ only through $\kappa_h(\ell)$. At fixed $p$ and a fixed number of postselected rounds, the
number of detectors in the postselection window grows linearly in $\ell$, so that approximately
$\kappa_h(\ell') \approx \kappa_h(\ell)^{\ell'/\ell}$ and
\begin{equation}
  \frac{A_T(\ell')}{A_T(\ell)} \approx \kappa_h(\ell)^{1-\ell'/\ell} .
\end{equation}
As $\ell$ grows, the retention may thus decrease exponentially and the cost per magic state grow
exponentially. In that case the megaquop route can prepare its magic states at $\ell = 3$ and reach a larger
$\ell$ by the batched code switch of \cref{sec:batched-switching}, which needs only one extra round of
batched syndrome extraction.

\subsection{Gigaquop: Switching to \texorpdfstring{$\mathrm{BC}(5,13)$}{BC(5,13)}}
\label{subsec:sim-gigaquop}
The Stage-1 output of \cref{subsec:sim-stage1} passes through the first switch to $\mathrm{BC}(5,7)$, the global double
check of \cref{subsec:bc-check}, and the second switch to $\mathrm{BC}(5,13)$ (\cref{subsec:switching}), which then runs
seven noisy rounds, its switching round included. The two switching rounds and the double check are hard-postselected
(\cref{subsec:protocol}) and keep a fraction $0.0557$ of the shots; these are decoded and postselected on the soft output
as in \cref{subsec:decoding}, with the parameters of \cref{app:relay-params}. We sample $5\times10^{10}$ shots.

\textbf{Operating point.} \Cref{fig:route-cost}(b) sweeps the soft-output cutoff. As in the megaquop route, we take
the last point of the sweep as the operating point: the highest cutoff that leaves $10$ failed shots. There the
soft-output postselection keeps $\kappa = 0.0542$ ($A_T = 27.3$) and gives
$P_{\mathrm{block}} = 3.69\times10^{-9}$ and $\varepsilon_T = 5.91\times10^{-10}$, with Wilson $95\%$ intervals
$[2.0,\,6.8]\times10^{-9}$ and $[0.14,\,2.5]\times10^{-9}$.

\textbf{Soft-output postselection.} Under the hard postselection alone, $\kappa = 0.0557$ ($A_T = 26.58$),
$P_{\mathrm{block}} = 8.30\times10^{-6}$, and $\varepsilon_T = 3.85\times10^{-6}$.
At the operating point, soft-output postselection discards $2.8\%$ of the shots retained by hard
postselection and removes $99.96\%$ of the block failures counted in $P_{\mathrm{block}}$.
Before soft-output postselection, most failed shots have errors on all ten rings.
Of the ten block failures observed at the operating point, eight affect two rings and two affect one.
Removing failures that damage many rings therefore reduces $\varepsilon_T$ more sharply:
$\varepsilon_T$ falls by a factor of $6500$ and $P_{\mathrm{block}}$ by a factor of $2200$.

\textbf{Effect of the global double check.} A logical $\bar Z$ error that an input block carries from Stage~1
triggers no detector of the switching rounds or of $\mathrm{BC}(5,13)$; in the megaquop route it survives any
postselection and sets a floor on both error rates (\cref{subsec:sim-megaquop}). Without the double check the
$2\ell = 10$ input blocks would thus set floors $2\ell\,p_{\mathrm{init}} = 3.36\times10^{-6}$ on $P_{\mathrm{block}}$
and $p_{\mathrm{init}} = 3.36\times10^{-7}$ on $\varepsilon_T$ at every cutoff. At the operating point $P_{\mathrm{block}}$ and $\varepsilon_T$ lie
factors of $910$ and $570$ below their respective floors. The double check therefore removes at least a fraction
$1 - P_{\mathrm{block}}/(2\ell\,p_{\mathrm{init}}) = 1 - 3.69\times10^{-9}/(3.36\times10^{-6}) = 99.89\%$ of
these input errors, with equality only if every failure left at the operating point were an input error.

\section{Batched code switching for bicycle chain codes}
\label{sec:batched-switching}
Batched code switching is possible between any two CSS quantum low-density parity-check codes
\cite{Xu_2025_batched}, but the general construction requires additional data qubits. For bicycle chain codes with the same ring
size $m$, we give a low-overhead construction between different chain lengths $\ell$ that requires no additional data qubits.

\begin{figure*}[t]
\includegraphics[width=\textwidth]{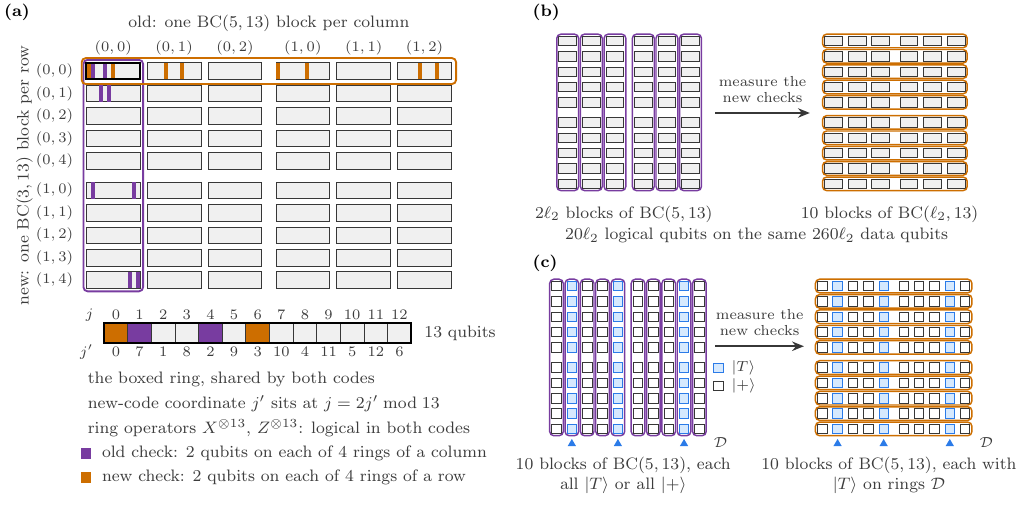}
\caption{Batched code switching between $\mathrm{BC}(5,13)$ and $\mathrm{BC}(\ell_2,13)$, drawn for $\ell_2 = 3$
in (a, b) and $\ell_2 = 5$ in (c). (a) The data qubits form a grid of $13$-qubit rings; each column is an old
$\mathrm{BC}(5,13)$ block and each row a new $\mathrm{BC}(3,13)$ block, labeled by their rings $(\beta,i)$; old
checks are purple and new checks orange.
The strip below the grid enlarges the boxed ring and shows the realignment $j = 2j'$: the new check's positions $\{0,3\}$ in $j'$ land on $\{0,6\}$
in $j$. (b) $2\ell_2$ old blocks become ten new blocks; the $20\ell_2$ logical qubits are kept. (c) Old blocks
are in $\ket{T}$ (blue) or $\ket{+}$; each new block carries $\ket{T}$ on the rings $\mathcal{D}$, marked below
the grids, and $\ket{+}$ on the others, drawn for $\mathcal{D} = \{(0,1),(0,4),(1,3)\}$. One switch
can change $\ell$, as in (b), and choose the resource rings, as in (c), at the same time.}
\label{fig:batched-switching}
\end{figure*}

\textbf{Construction.} Take $2\ell_2$ blocks of $\mathrm{BC}(\ell_1,m)$ and arrange their $4\ell_1\ell_2m$ data
qubits as a grid of $m$-qubit rings, one old block per column (\cref{fig:batched-switching}(a)): the qubit
$(r_1, r_2, j)$ sits at position $j$ of ring $r_1$ of old block $r_2$. Read along the rows, the same grid gives
$2\ell_1$ new blocks of $\mathrm{BC}(\ell_2,m)$: ring $r_2$ of new block $r_1$ is the ring where row $r_1$ meets
column $r_2$. The switch measures the checks of the new blocks on the same data qubits; the
joint intermediate code of Ref.~\cite{Xu_2025_batched} has $m$ times as many qubits, $4\ell_1\ell_2 m^{2}$.

Within each ring, the new code numbers its positions by $j'$, with $j = \sigma j' \bmod m$ for a fixed $\sigma$
coprime to $m$; this only relabels positions and moves no qubit. We take $\sigma = 2$, for the reason given
below. In the physical positions, $y^{j'}$ becomes $y^{2j'}$, so the
new checks follow $a(x, y^{2}) = 1 + y^{6} + x\,(y^{4} + y^{8})$ in place of $a$ of \cref{eq:bc-poly}; the wiring
and the CX schedule follow this form, and a later transversal CX between a new block and another block pairs
qubits by $j'$.

\begin{theorem}[Batched switch on a transposed grid]
\label{thm:bcs-existence}
Let $m$ be odd with $5 \nmid m$, $\ell_1, \ell_2 \ge 2$, and $\gcd(\sigma, m) = 1$. Then:
\begin{itemize}
\item[(i)] the $4\ell_1\ell_2$ ring-operator pairs $(\bar X_{r_1,r_2}, \bar Z_{r_1,r_2}) = (X^{\otimes m}, Z^{\otimes m})$ on ring
$(r_1,r_2)$ form a symplectic basis of the logical operators of both the old and the new code;
\item[(ii)] measuring the new checks on a code state of the old code leaves every ring's logical qubit unchanged, with
the outcomes tracked as the Pauli frame; read block by block, logical qubit
$r_1$ of old block $r_2$ becomes logical qubit $r_2$ of new block $r_1$;
\item[(iii)] every product of new checks that commutes with the old stabilizers is itself an old stabilizer; hence, with the
old blocks in arbitrary logical states, the common stabilizer $I$ of
\cref{eq:switch-distance} is, on each Pauli type, the intersection of the stabilizer spaces of the two codes; it is
spanned over $R_m = \mathbb{F}_2[y]/(y^m - 1)$ by the outer products of an old-block and a new-block check vector and has dimension
$(m-1)\ell_1\ell_2$, that is, $12\ell_1\ell_2$ for $m = 13$.
\end{itemize}
\end{theorem}
\Cref{thm:bcs-existence} is proved in \cref{app:bcs-existence}.

Part (ii) realizes the transposition of the grid of logical qubits of Theorem~2 of
Ref.~\cite{Xu_2025_batched} in a single step. There, every logical operator is grown onto a joint intermediate
code of $n_1 n_2$ qubits and then shrunk back. Here, the ring operators are logical operators of both codes and
the rings of the two codes share their $m$ positions, so measuring the new checks leaves every logical operator
in place.
In terms of data qubits, the intermediate construction of Ref.~\cite{Xu_2025_batched} takes the
tensor product over $\mathbb{F}_2$, while the ring grid takes it over $R_m$. Passing to $R_m$ merges each set
of $m$ position pairs related by a simultaneous cyclic shift of the two rings into one qubit, a factor-$m$
reduction; the same quotient by a diagonal group action turns a hypergraph product~\cite{Tillich_2014_hgp} into a balanced
product~\cite{Breuckmann_2021_balanced}.
For hypergraph product codes, Ref.~\cite{Xu_2025_batched} also reduces the qubit count, with homomorphic measurements
along the rows and then the columns; relative to its general construction, that reduction and ours are both of order
$n/k$, which for $\mathrm{BC}(\ell,m)$ is $m$.
The outer products that span the common stabilizer $I$ of (iii), from which the first layer of detectors is built as
in \cref{subsec:switching}, are the analogue of the stabilizers $s_1\otimes s_2$ of Ref.~\cite{Xu_2025_batched}.

\textbf{Switching distance.} Because the two codes share their qubits, the bound $\min\{d_1, d_2\}$ of
Ref.~\cite{Xu_2025_batched} does not apply directly; we prove that it still holds for $m = 13$. Here $d_1 = d(5,13)$ and
$d_2 = d(\ell_2,13)$ are the distances of $\mathrm{BC}(5,13)$ and $\mathrm{BC}(\ell_2,13)$.

\begin{theorem}[Switching distance of the batched switch]
\label{thm:bcs-distance}
Let $m = 13$, $\ell_1 = 5$, $\ell_2 \ge 3$, and $\sigma = 2$, with the old blocks in arbitrary logical states.
For Pauli errors on the data qubits and ideal measurements in the switching round, the switching distance
\cref{eq:switch-distance} of the switch of \cref{thm:bcs-existence} is
\begin{equation}
d_{\mathrm{switch}} = \min\{d_1, d_2\}.
\label{eq:bcs-distance}
\end{equation}
\end{theorem}

The switch thus preserves the code distance: with $d_1 = 10$ from \cref{tab:bc-instances},
$d_{\mathrm{switch}} = \min\{10, d_2\}$, the full distance $10$
for the tabulated $\ell_2 = 3, 4, 5$.\footnote{We expect $d_2 = 10$ also for larger $\ell_2$, by the pattern of the
distances computed in \cref{tab:bc-instances}: at fixed $m$ the distance stops changing once $\ell \ge 3$, at $6$
for $m = 7$ up to $\ell = 7$ and at $10$ for $m = 13$ up to $\ell = 5$. We have not computed it beyond
$\ell_2 = 5$.} The proof is in \cref{app:bcs-distance}; it requires the
realignment $\sigma = 2$, since for $\sigma = 1$ undetectable harmful errors of weight $8$ appear.
Unlike the switching rounds of \cref{subsec:switching}, the round of the batched switch is not
postselected.

The batched switch has two applications to the magic states prepared by our protocol.

\textbf{Changing $\ell$.} The gigaquop route outputs its magic states in $\mathrm{BC}(5,13)$: its second switch
reaches switching distance $4$ only for $5 \mid \ell$ (\cref{thm:switch-step2}(ii)), so $\ell = 5$ is fixed, and in our
protocol these states reach another $\ell$ only through a batched switch. It turns $2\ell_2$ such blocks into ten
blocks of $\mathrm{BC}(\ell_2,13)$, a batch size fixed by the construction, for any $\ell_2 \ge 3$
(\cref{fig:batched-switching}(b)); the $20\ell_2$ logical qubits are kept.

On the megaquop route, changing $\ell$ is a saving rather than a necessity. Preparing the magic states directly
at a larger $\ell$ costs retention: the hard-postselection retention falls exponentially with $\ell$,
$\kappa_h(\ell') \approx \kappa_h(\ell)^{\ell'/\ell}$ (\cref{subsec:sim-megaquop}). The same construction works
for $m = 7$: $2\ell_2$ blocks of $\mathrm{BC}(3,7)$ become six blocks of $\mathrm{BC}(\ell_2,7)$, $\ell_2 \ge 3$,
with $d_{\mathrm{switch}} = \min\{d(3,7), d(\ell_2,7)\}$ for every $\sigma$ coprime to $7$, that is, $6$ for the
tabulated $\ell_2 = 3, \ldots, 7$ (\cref{app:bcs-m7}). The route can therefore prepare its magic states at
$\ell = 3$ and switch them to $\mathrm{BC}(\ell_2,7)$ at the cost of a single extra round of batched syndrome
extraction \cite{Xu_2025_batched}.

\textbf{Choosing the resource rings.} The same switch also decides which logical qubits carry magic states.
By \cref{thm:bcs-existence}(ii), ring $r_2$ of every new block comes from old block $r_2$
(\cref{fig:batched-switching}(c), drawn for $\ell_2 = 5$). The gigaquop route outputs blocks with every ring in
$\ket{T}$, or in $\ket{Y}$ when $\ket{Y}$ is injected, and a block in $\ket{+}$ is a stabilizer state with a
standard fault-tolerant preparation. If old block $r_2$ is in $\ket{T}$ for $r_2 \in \mathcal{D}$
and in $\ket{+}$ otherwise, each of the ten new blocks carries $\ket{T}$ on its rings $r_2 \in \mathcal{D}$ and
$\ket{+}$ on the others, a $T$ block of \cref{subsec:addressable}; with $\ket{Y}$ the switch gives $S$ blocks.
No magic state is lost, and all ten blocks of one switch share the pattern $\mathcal{D}$. This application is
not needed on the megaquop route, where the resource rings are set directly by preparing the Steane codes on
different rings in different states.

\section{Comparison with existing schemes}
\label{sec:comparison}
\begin{figure*}[!t]
\includegraphics[width=\textwidth]{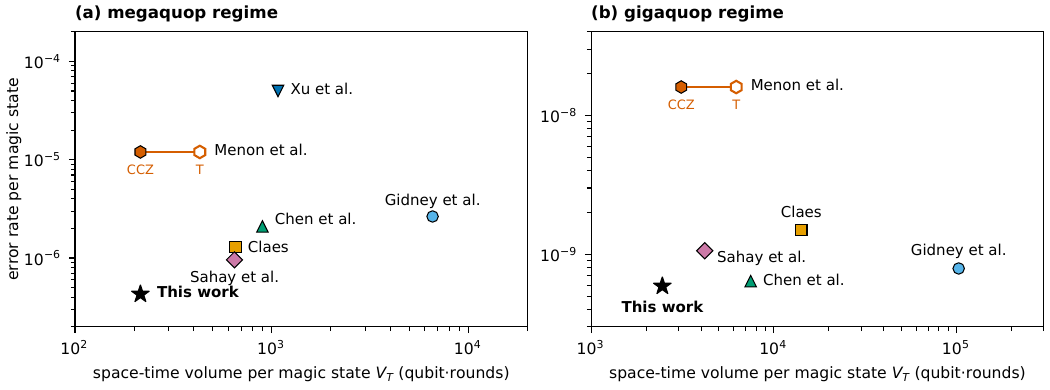}
\caption{Error rate per delivered magic state against space-time volume per magic state $V_T$, in
qubit$\cdot$rounds, at uniform depolarizing noise $p = 10^{-3}$. Refs.~\cite{Sahay_2025_fold,Menon_2026_singleshot}
report volumes in qubit$\cdot$gate layers; we recount them in qubit$\cdot$rounds from their circuits and factory
layout (\cref{app:cost}).
(a) Megaquop regime, one operating point per scheme, as listed in \cref{tab:comparison-volumes}. For the
CCZ factory of Ref.~\cite{Menon_2026_singleshot} the filled and open hexagons give the volume per
$\ket{T}$-equivalent state under CCZ and T usage; the caveats of its entry and of that of
Ref.~\cite{Xu_2025_batched} are given with the table. (b) Gigaquop regime, as listed in the same table;
Ref.~\cite{Xu_2025_batched} has no scheme in this regime, and the volumes of
Ref.~\cite{Menon_2026_singleshot} are counted from the code sizes and acceptance it reports (\cref{app:cost}).}
\label{fig:comparison}
\end{figure*}

We compare our protocol with earlier cultivation schemes and with related CCZ-type factories.
\Cref{fig:comparison} places them at $p = 10^{-3}$, plotting the error rate per delivered magic state against
its space-time volume; \cref{app:cost} gives how these numbers are obtained and the common convention under
which they are compared. We begin with their space-time overhead and then turn to three groups of schemes,
taking the most recent work in each: cultivation on topological codes, adapter-based cultivation on
bicycle chain codes, and CCZ-type factories.

\textbf{Space-time overhead.} The schemes differ in their host codes, final code distances, numbers of
stabilizer rounds, and output states, $\ket{T}$ or CCZ, so their volumes serve as a rough guide rather than a
precise ranking.

In the megaquop regime (\cref{fig:comparison}(a)), our route delivers
$\ket{T}$ states at $\varepsilon_T = 4.31\times10^{-7}$, below that of every other entry, at
$V_T = 215$ qubit$\cdot$rounds. Cultivation needs $3.0$ to $4.2$ times this volume on the
$\mathbb{RP}^2$ and surface codes \cite{Chen_2025_rp2,Claes_2025_surface,Sahay_2025_fold} and $31$ times on
the color code \cite{Gidney_2024_magic}. The scheme of Ref.~\cite{Xu_2025_batched} needs about five
times our volume, at an error rate more than $100$ times ours. Loading cultivated Steane blocks is also cheaper
than injecting magic states into the high-rate code directly: the hard postselection after our first switching
round keeps $65\%$ of the shots, whereas in-situ injection of four $\ket{Y}$ states into the $[[144,12,12]]$ BB
code keeps $7\%$ under postselection on its first two syndrome rounds, at an injection error rate of
$1.7\times10^{-3}$ per logical qubit \cite{Liu_2026_insitu_injection}; the larger code accounts for part of this
gap.

In the gigaquop regime (\cref{fig:comparison}(b)), our route reaches
$\varepsilon_T = 5.91\times10^{-10}$ at $V_T = 2.45\times10^{3}$ qubit$\cdot$rounds. Cultivation on topological codes
\cite{Gidney_2024_magic,Chen_2025_rp2,Claes_2025_surface,Sahay_2025_fold} reaches comparable error rates, from
$6.4\times10^{-10}$ to $1.5\times10^{-9}$, at volumes $1.7$ to $42$ times ours.
Ref.~\cite{Xu_2025_batched} has no scheme in this regime.

How a CCZ factory compares with ours depends on the non-Clifford gates that the algorithm needs, so we count
its volume per $\ket{T}$-equivalent state, under T usage or CCZ usage.\footnote{If the algorithm needs $T$ gates,
each CCZ state yields two $\ket{T}$ states through a catalyzed transformation \cite{Gidney_2019_ccz}, and the
volume per CCZ state is divided by two (T usage); if it needs CCZ gates, each CCZ state saves the four $\ket{T}$
states with which a single CCZ gate is synthesized, the fewest possible for a single gate
\cite{Beverland_2020_lower}, and the volume is divided by four (CCZ usage).} The CCZ factory of
Ref.~\cite{Menon_2026_singleshot} needs about our volume per $\ket{T}$-equivalent state under CCZ usage and twice
it under T usage in the megaquop regime, at an error rate $28$ times ours. In the gigaquop regime its lowest error
rate is $1.6\times10^{-8}$, $27$ times ours, and it needs $1.27$ and $2.54$ times our volume under CCZ and T usage.

\textbf{Cultivation on topological codes.} The cultivation paradigm of
Ref.~\cite{Gidney_2024_magic} has been realized on $\mathbb{RP}^2$ codes \cite{Chen_2025_rp2},
with two-qubit gates only, on the surface code \cite{Claes_2025_surface}, and, with
fold-transversal three-qubit gates, on the unrotated surface code \cite{Sahay_2025_fold}. These hosts deliver
into a code with one logical qubit per block, so every magic state requires its own factory
block, whereas our host encodes all $2\ell$ logical qubits of the route, at rate $1/7$ in
$\mathrm{BC}(3,7)$ and $1/13$ in $\mathrm{BC}(5,13)$, and prepares them in a single cultivation and switching pass.
A structural part of the difference in volume lies in the stabilizer rounds that follow cultivation. On a code
with $k$ logical qubits and $n_{\mathrm{tot}}$ qubits in all, data and ancilla, $r$ such rounds cost
$r\,n_{\mathrm{tot}}/k$ qubit$\cdot$rounds per magic state, before the survival fractions are applied. On a
rotated surface code of distance $d$, $n_{\mathrm{tot}}/k = 2d^{2}-1$ grows with the square of the distance; on
$\mathrm{BC}(\ell,m)$, with one ancilla per check, it is $2m$, independent of $\ell$: $14$ for
$\mathrm{BC}(3,7)$ and $26$ for $\mathrm{BC}(5,13)$, against $71$ and $199$ for surface codes of the same
distances, $6$ and $10$.\footnote{Of the schemes on topological codes, the one closest to
ours in the gigaquop regime, Ref.~\cite{Sahay_2025_fold}, runs only three stabilizer rounds on its final
distance-$13$ surface code, as does Ref.~\cite{Claes_2025_surface} on its distance-$11$ code. The cost of these
rounds is thereby partly masked in the comparison.}
Moreover, the volumes in \cref{fig:comparison} stop at the escape stage and do not include the cost of using the
delivered states in computation. Keeping the computation on topological codes carries their $O(d^{2})$ space
overhead per logical qubit throughout, whereas transferring the states into a high-rate code requires an
additional interface (such as code surgery) with its own space-time overhead; our protocol delivers the states
directly inside a high-rate host.

\textbf{Adapter-based cultivation on bicycle chain codes.} The scheme of
Ref.~\cite{Xu_2025_batched} also cultivates magic states on the BC codes; its cultivation runs in
a large auxiliary system into which the input blocks are merged (six thin surface codes joined to
the input blocks by repetition-code adapters, and one gauging adapter per logical qubit joining
the result to the host block, forming a $[[216,6,5]]$ or $[[324,6,7]]$ block). Its magic states
stay in this merged block, and a homomorphic CNOT between the merged block and a data BC block uses
them to teleport $T$ gates onto the data block. Our protocol
replaces the auxiliary system with direct measurement-based code switching, requiring no additional
ancilla qubits beyond those used for syndrome extraction. We also measure the magic check directly on the BC
codes, a technique inherited from cultivation on topological codes, which extends the route to
the gigaquop regime.

\textbf{CCZ-type factories.} Two recent works transplant the classic
switching route between two- and three-dimensional color codes \cite{Bombin_2015_gauge,Kubica_2015_universal,Beverland_2021_cost} to
high-rate product codes: Ref.~\cite{Menon_2026_singleshot} prepares CCZ states through the
transversal gates of three-dimensional tricycle codes and escapes them into single-shot
four-dimensional quadcycle memories, with CCZ logical error rates down to $10^{-9}$ at
$p = 10^{-3}$, and Ref.~\cite{Hirasaki_2026_ccz} cultivates CCZ states on bivariate tricycle
codes and transfers them to lifted BB memories.
These factories deliver CCZ states; ours delivers $T$ states---resources with different syntheses \cite{Gidney_2019_ccz}.
Beyond the overhead compared above, two differences in scope remain that do not depend on which resource is delivered.

The first is addressability. Our protocol prepares resource states on arbitrary
logical qubits of the host---by selective loading on the megaquop route and by batched code switching
on the gigaquop route (\cref{subsec:addressable,sec:batched-switching}). The factories above deliver their states
where the factory code puts them. The magic states they produce are governed by the cup
product of three-dimensional codes with constant-depth CCZ gates
\cite{Menon_2026_singleshot,Hirasaki_2026_ccz}, and extracting disjoint
$\ket{\mathrm{CCZ}}$ states from them may require additional overhead
\cite{Menon_2026_singleshot}. The output of either factory takes the form
$\ket{\mathrm{CCZ}}_{135}\otimes\ket{\mathrm{CCZ}}_{246}$, with the logical pairs $12$, $34$
and $56$ living in three separate code blocks. Using this fixed pattern in a fault-tolerant
circuit then adds further compilation overhead.

The second is the host code. Our BC codes, being self-dual, carry the full transversal global
Clifford set---$H$, $S$, and CNOT (\cref{app:bc-check-op})---on top of a dihedral group of code
automorphisms.
This rich set of logical gates supports low-overhead compilation; the global Clifford gates and the translations are
already used in the architectures of Refs.~\cite{Ismail_2026_star, Xu_2025_batched}.
The quadcycle memories of Ref.~\cite{Menon_2026_singleshot} have transversal $H$ and CZ but no
$S$ gate, whose recovery, as the authors note, would require additional self-dualities. The
protocol of Ref.~\cite{Hirasaki_2026_ccz} stores its CCZ states on lifted BB host codes that
encode two logical qubits, support the homomorphic CNOT alone, and have encoding rates of at
most a few percent. Logical computation on such a code is inflexible and space-costly, and
moving the states to a different host code incurs further overhead.

\section{Conclusion and outlook}
\label{sec:conclusion}
We have presented a resource-efficient, addressable magic state cultivation protocol on high-rate
bicycle chain codes. By cultivating $\ket{T}$ states on Steane codes and transferring them into
higher-distance bicycle chain codes through direct measurement-based code switching and a global
double check, combined with hard and soft-output postselection, our protocol
reaches per-$T$-state error rates of $4.31\times 10^{-7}$ on $\mathrm{BC}(3,7) = [[42,6,6]]$
(megaquop) and $5.91\times 10^{-10}$ on $\mathrm{BC}(5,13) = [[130,10,10]]$ (gigaquop) at
circuit-level depolarizing noise $p = 10^{-3}$. Across both regimes, it reduces the space-time
volume per magic state by factors of $3.0$ to $31$ and $1.7$ to $42$ relative to previous
cultivation protocols, while supporting addressable $T$ and $S$ resource states on arbitrary
subsets of logical qubits via selective loading and a zero-extra-data-qubit batched code switch.

A central conceptual shift---shared in part with Ref.~\cite{Xu_2025_batched}---is replacing direct
magic-state injection into a large high-rate code~\cite{Zhang_2025_constant_injection,Liu_2026_insitu_injection}
with small-code cultivation coupled into a high-rate host. Doing so decouples the noisy preparation and
postselection stage from the high-distance storage stage: cultivation runs on small blocks with high
acceptance and compact fault-tolerant checks, whereas the high-rate host amortizes the space-time cost
of the subsequent stabilizer rounds across many logical qubits without the $O(d^{2})$ per-state escape
overhead of topological codes. Compared with the adapter-based approach of Ref.~\cite{Xu_2025_batched},
our direct measurement-based code switching eliminates the auxiliary adapter system, substantially
reducing both space-time overhead and circuit complexity while achieving much better logical performance.

Our construction also targets host codes directly suited to logical computation. Bicycle chain
codes combine a high encoding rate with the full transversal global Clifford group, a dihedral
group of code automorphisms, and a disjoint logical basis, supporting lattice Hamiltonian
simulation~\cite{Xu_2025_batched,Ismail_2026_star}. Even in architectures that perform
logical computation on another high-rate qLDPC code family, bicycle chain blocks can still serve
as compact factories supporting parallel magic-state teleportation through qLDPC code
surgery~\cite{Cohen_2022_surgery,Cross_2024_surgery}. More broadly,
the design rule of \cref{subsec:protocol} carries over to other high-rate codes. For a target code of sufficient
distance, one can search for, or construct from scratch, small codes that support cultivation, share a logical basis
with it, and have enough common stabilizers with it. A direct switch with a hard-postselected switching round then
transfers cultivated states into the target code without intermediate adapter codes.

Finally, improving the magic distance and output fidelity of high-rate cultivation protocols
may be possible without individually addressable magic checks. In our gigaquop route, a single
global magic check already detects the vast majority of single-ring errors. We expect that several similar checks
on different, possibly overlapping groups of logical qubits could detect low-weight errors that
satisfy a single parity constraint, potentially bringing teraquop performance within reach.
Natural next steps include extending our batched code switch from the code level to circuit-level
fault-tolerant schedules, tailoring the protocol to hardware-native features such as parallel atom
shuttling~\cite{Bluvstein_2024_reconfigurable} and erasure-biased noise~\cite{Vaknin_2025_cultivation,Sahay_2025_fold}, and developing
improved soft-output decoders, including open-boundary postselection schemes that rely only on
mid-circuit syndrome data rather than a noiseless final readout~\cite{Mehta_2026_practical}.

\textit{Note added.}---While finalizing this manuscript, we became aware of related work by Kanomata and
Goto~\cite{Kanomata_2026_two_layer}, which suppresses the two-wrong-input channel of a product check's
even-parity blind spot by verifying
Steane-code magic states before embedding them into the $[[21,3,5]]$ code. Their work focuses on this step, the
counterpart of our global double check, whereas we give a complete protocol for magic-state preparation on high-rate
codes.

\textit{Code availability and AI usage statement.}---The code and the data underlying this article are available in the public repository
{\urlstyle{same}\Urlmuskip=0mu plus 2mu\def\UrlBreaks{\do\/\do-\do\.}\url{https://github.com/yuchengcheng720/Bicycle-chain-cultivation-public}}.
Several AI models were used in this work. The authors conceived and directed every stage of the
research, while AI models helped complete the implementation details.
The authors reviewed and verified all AI-assisted code, derivations, and text, and take full
responsibility for the content of this article.

\begin{acknowledgments}
We thank Jian-Wei Pan, Chao-Yang Lu, and Yifei Wang for helpful discussions.
We thank Hengyun Zhou and Anqi Gong for their thoughtful comments on an early version of this manuscript.
C.Z. acknowledges support from a startup fund from Eastern Institute of Technology, Ningbo. We gratefully acknowledge the support of the Pioneer Program at the Shanghai Artificial Intelligence Laboratory (Grant No.~2026PJPDZ26D002) and thank program managers Xinru Li and Ting Wang for their support and assistance. Part of the computational work for this research was supported by the High Performance Computing Center at Eastern Institute of Technology, Ningbo.
\end{acknowledgments}

\clearpage
\appendix
\makeatletter
\renewcommand{\thesection}{Appendix~\Alph{section}}%
\renewcommand{\@sectioncntformat}[1]{\thesection}%
\renewcommand{\theequation@prefix}{\Alph{section}}%
\renewcommand{\theHequation}{\Alph{section}.\arabic{equation}}%
\renewcommand{\p@subsection}{\Alph{section}\,}%
\renewcommand{\p@subsubsection}{\Alph{section}\,\arabic{subsection}\,}%
\newcommand\applabel[1]{%
  \begingroup
  \renewcommand{\thesection}{\Alph{section}}%
  \protected@edef\@currentlabel{\p@section\thesection}%
  \cref@constructprefix{section}{\cref@result}%
  \protected@edef\cref@currentlabel
    {[section][\arabic{section}][\cref@result]\p@section\thesection}%
  \label[appendix]{#1}%
  \endgroup
}
\makeatother

\begin{center}\textbf{APPENDIX CONTENTS}\end{center}
\noindent The appendices give the proofs and the simulation details behind the main text.
Appendices~\ref*{app:code-structure}--\ref*{app:bc-check} prove the code-level statements of \cref{sec:protocol}: the
structure of bicycle chain codes (\cref{app:code-structure}), the correctness and the distance of the two switches
(\cref{app:switch-noiseless,app:distance-proofs}), and the properties of the global double check (\cref{app:bc-check}).
\Cref{app:simulation,app:decoding} describe the circuit-level simulations of \cref{sec:simulations,sec:comparison}: the
error model, circuits, statistics and space-time volumes, and the decoding with soft-output postselection.
\Cref{app:batched-switching} proves the batched code switching of \cref{sec:batched-switching}.
\par\medskip
\begingroup
\setlength{\parskip}{0pt}\setlength{\parindent}{0pt}
\newcommand{\tocleaders}{\leaders\hbox to 0.6em{\hss.\hss}\hfill}
\newcommand{\tocpage}[1]{\nobreak\tocleaders\nobreak\hbox to 1.6em{\hss\pageref*{#1}}}
\newcommand{\appentry}[3]{\vspace{3pt}{\leftskip=1.5em\rightskip=1.6em plus 1fil\parfillskip=-\rightskip\noindent\hspace*{-1.5em}\hyperref[#1]{\textbf{\makebox[1.5em][l]{#2}#3}}\tocpage{#1}\par}}
\newcommand{\appsubentry}[3]{{\leftskip=2.9em\rightskip=1.6em plus 1fil\parfillskip=-\rightskip\noindent\hspace*{-1.4em}\hyperref[#1]{\makebox[1.4em][l]{#2}#3}\tocpage{#1}\par}}
\noindent\rule{\columnwidth}{0.4pt}\par
\appentry{app:notation}{}{Notation}
\appentry{app:code-structure}{\ref*{app:code-structure}}{Code structure}
\appsubentry{app:rank-footprint}{1}{Rank and ring footprints}
\appsubentry{app:bc17-steane}{2}{$\mathrm{BC}(1,7)$ as two Steane codes}
\appsubentry{app:ring-lemmas}{3}{Stabilizer centers}
\appentry{app:switch-noiseless}{\ref*{app:switch-noiseless}}{Noiseless code switching}
\appentry{app:distance-proofs}{\ref*{app:distance-proofs}}{Switching distance}
\appsubentry{app:window}{1}{Window framework}
\appsubentry{app:switch-step1}{2}{First switch (Stage~2): Steane codes to $\mathrm{BC}(\ell,7)$}
\appsubentry{app:switch-step2}{3}{Second switch (Stage~3): $\mathrm{BC}(\ell,7)$ plus Bell pairs to $\mathrm{BC}(\ell,13)$}
\appsubentry{app:applicability}{4}{Bell-pair faults and choice of embedding}
\appentry{app:bc-check}{\ref*{app:bc-check}}{Magic checks on BC codes}
\appsubentry{app:bc-check-op}{1}{Transversal check operator}
\appsubentry{app:bc-check-accept}{2}{Acceptance criterion}
\appsubentry{app:bc-check-sources}{3}{Error sources before the check}
\appsubentry{app:bc-check-circuit}{4}{Circuit-level enumeration}
\appentry{app:simulation}{\ref*{app:simulation}}{Error models, circuits and statistics}
\appsubentry{app:noise}{1}{Error model}
\appsubentry{app:statistics}{2}{Statistics}
\appsubentry{app:cost}{3}{Space-time volume and comparison with other schemes}
\appsubentry{app:stage1-sim}{4}{Stage-1 circuit}
\appsubentry{app:syndrome-circuit}{5}{Syndrome-extraction circuit}
\appsubentry{app:double-check}{6}{Global double-check circuit on $\mathrm{BC}(5,7)$}
\appsubentry{app:s-resource}{7}{Circuit for S-type resource states}
\appentry{app:decoding}{\ref*{app:decoding}}{Decoding the switching circuits}
\appsubentry{app:sampling}{1}{Sampling and decoding}
\appsubentry{app:soft-screening}{2}{Soft-output postselection}
\appsubentry{app:relay}{3}{Relay-BP decoder}
\appentry{app:batched-switching}{\ref*{app:batched-switching}}{Proofs for batched code switching}
\appsubentry{app:bcs-setup}{1}{Construction and algebraic tools}
\appsubentry{app:bcs-existence}{2}{Existence}
\appsubentry{app:bcs-distance}{3}{Switching distance for $m = 13$}
\appsubentry{app:bcs-m7}{4}{The case $m = 7$}
\vspace{3pt}\noindent\rule{\columnwidth}{0.4pt}\par
\endgroup\medskip
\begingroup
\makeatletter
\let\@hangfroms@section\@hangfroms@appendix
\section*{Notation}\label{app:notation}
\makeatother
\endgroup
\textbf{Coordinates and code.}
\begin{itemize}
\item[(i)] qubit $(\beta, i, j)$: half $\beta \in \{0, 1\}$, ring $(\beta, i)$ with
$i \in \mathbb{Z}_\ell$, position $j \in \mathbb{Z}_m$ within the ring; a single qubit is written $q$;
\item[(ii)] $\ell$: the chain length, the number of rings per half, so that $\mathrm{BC}(\ell,m)$ has
$n = 2\ell m$ qubits and $2\ell$ logical qubits, one per ring ($\ell = 3$ and $\ell = 5$ are the instances used in this paper);%
\item[(iii)] $m$: the ring size, the number of qubits per ring, odd with $m \ge 7$ and $5 \nmid m$ ($7$ and $13$ in this paper);
\item[(iv)] $\mathrm{BC}(\ell, m)$: the code of \cref{subsec:bc-code}, of distance $d(\ell,m)$ (\cref{tab:bc-instances});
$d$: the distance of the host code at hand;
\item[(v)] $\ell_1$, $\ell_2$: the chain lengths of the old and the new code of a batched switch, and $\sigma$ its
position multiplier, $j = \sigma j'$ (\cref{sec:batched-switching}); $d_1 = d(\ell_1,m)$ and $d_2 = d(\ell_2,m)$ their distances;
\item[(vi)] grid qubit $(r_1, r_2, j)$ of a batched switch: position $j$ of ring $r_1 = (\beta, i)$ of old block $r_2$, with $r_1$
ranging over the $2\ell_1$ rings of $\mathrm{BC}(\ell_1,m)$ and $r_2$ over the $2\ell_2$ rings of $\mathrm{BC}(\ell_2,m)$; the
same ring is ring $r_2$ of new block $r_1$, with ring operators $\bar X_{r_1,r_2}$, $\bar Z_{r_1,r_2}$; $\mathcal{D}$: the set of
rings that carry $\ket{T}$ (\cref{sec:batched-switching});
\item[(vii)] ring operators $\bar{X}_{\beta i}$, $\bar{Z}_{\beta i}$: the products of $X$ and of $Z$ over
the $m$ qubits of ring $(\beta, i)$ (\cref{subsec:bc-code});
\item[(viii)] $\bar Y_{\beta i}:=\mathrm{i}\bar X_{\beta i}\bar Z_{\beta i}$; the transversal $Y$ on this ring is
$\prod_j Y_{(\beta,i,j)}=(-1)^{(m-1)/2}\bar Y_{\beta i}$, equal to $-\bar Y_{\beta i}$ for $m=7$;
\item[(ix)] $\Pi$: the span of the $2\ell$ ring operators of one Pauli type, as supports (\cref{lem:window-center});
\item[(x)] gates $S=\mathrm{diag}(1,\mathrm{i})$, $T=\mathrm{diag}(1,e^{\mathrm{i}\pi/4})$ and $H_{X,\pm Y}=(X\pm Y)/\sqrt2$, so that
$H_{X,-Y}=T^{\dagger}XT$ and $H_{X,+Y}=TXT^{\dagger}$; $\mathbf{1}$ is the identity operator;
\item[(xi)] $\mathcal A=H_{X,-Y}^{\otimes n}$ on a host of $n$ qubits: the observable of a magic check (\cref{def:magic-check});
\item[(xii)] logical states on the rings and blocks of a BC code are written without a bar, $\ket{0}$, $\ket{+}$,
$\ket{T} = T\ket{+}$, $\ket{Y} = S\ket{+}$; the bar is kept only for the states $\ket{\bar T}$ and
$\ket{\bar +}$ of the physical seven-qubit Steane code (\cref{subsec:cultivation}).
\end{itemize}

\textbf{Stages and routes.}
\begin{itemize}
\item[(i)] Stages~1--3 and the megaquop and gigaquop routes: \cref{fig:pipeline}(a) and \cref{subsec:switching};
\item[(ii)] $\nu$: the number of faults needed for a wrong state to pass a magic check,
$p_{\mathrm{w}\to\mathrm{w}} \propto p^{\nu}$, with $\nu = 2$ for a double check (\cref{def:magic-check});
\item[(iii)] $d_{\mathrm{switch}}$: the switching distance (\cref{subsec:switching});
$d_{\mathrm{magic}}$: the magic distance (\cref{def:magic-distance});
\item[(iv)] $\mathcal{G}$: the switching window, the group generated by the input stabilizers and the checks of the new code; $W$: the span
of its supports on one Pauli type; $I$: the common stabilizer of a switching window (\cref{eq:switch-distance});
\item[(v)] $D$: the distance of the stabilizer round being run, and $D_{\mathrm{eff}}$ its effective value, $D$ or
$\lceil D/2 \rceil$ (\cref{thm:error-distance}); $w_{\mathrm{blind}}$: the weight of the lightest error that passes the BC
check unseen (\cref{prop:bc-check-distance}).
\end{itemize}

\textbf{Error rates and figures of merit.}
\begin{itemize}
\item[(i)] $p$: the physical error rate of the circuit-level depolarizing noise (\cref{app:noise}),
$p = 10^{-3}$ in all simulations;
\item[(ii)] $p_{\mathrm{init}}$: the logical error rate of a kept Stage-1 magic state, the input error of
the switches; $\eta$: the keep rate of Stage~1 (\cref{subsec:sim-stage1});
\item[(iii)] $\kappa = \kappa_h\kappa_s$: the retention of a shot of $2\ell$ magic states, with $\kappa_h$ the
fraction passing the hard postselection and $\kappa_s$ the fraction of those passing the soft-output postselection;
\item[(iv)] $\tau$: the soft-output cutoff of the soft-output postselection (\cref{subsec:decoding,app:soft-screening});
\item[(v)] $P_{\mathrm{block}}$: the block error rate (\cref{app:statistics});
\item[(vi)] $\varepsilon_T=1-F_T$ and $\varepsilon_Y=1-F_Y$: the per-$T$-state and per-$Y$-state error rates, respectively, with fidelity averaged over the logical rings of accepted blocks (\cref{app:statistics});
\item[(vii)] $A_T = 1/(\eta\kappa)$: the mean number of cultivation attempts per delivered magic state
(\cref{app:statistics});
\item[(viii)] $V_T$: the expected space-time volume per magic state, in qubit$\cdot$rounds including
retries (\cref{app:cost}).
\end{itemize}

\textbf{Polynomial dictionary.}
\begin{itemize}
\item[(i)] the monomial $x^i y^j$ of half $\beta$ names the qubit $(\beta, i, j)$, in
$\mathcal{R} = \mathbb{F}_2[x, y]/(x^{\ell} - 1, y^{m} - 1)$; multiplication is convolution of
supports, and $f^{*}(x, y) = f(x^{-1}, y^{-1})$;
\item[(ii)] $a(x,y) = 1 + y^{3} + x y^{2} + x y^{4} = a_0 + x a_1$ (\cref{eq:bc-poly}), with $a_0 = 1+y^{3}$ and
$a_1 = y^{2}+y^{4}$; $b = a^{*}$, and the check matrix
$H := H_X = H_Z = (M_a \mid M_a^{T})$ of \cref{eq:bc-check} (with $M_a$ the matrix of multiplication by $a$), whose rows
are $(ua, ub)$ for the monomials $u \in \mathcal{R}$, and $M_\ell$ the rowspace of $H$ for $\mathrm{BC}(\ell,m)$;
\item[(iii)] $g := a(1, y) = 1 + y^{2} + y^{3} + y^{4}$, of support $\{0, 2, 3, 4\}$ within a ring.
\end{itemize}

\textbf{Supports and check rows.}
\begin{itemize}
\item[(i)] a Pauli support is a pair $e = (e_0, e_1)$, $e_\beta \in \mathcal{R}$, binary vectors on
the two halves; $\oplus$ adds supports modulo $2$ (between subspaces, a direct sum),
$\operatorname{wt}$ is weight, and
$w \cap (\beta, i)$ is the set of qubits of $w$ on ring $(\beta, i)$;
\item[(ii)] footprint of a support $w$: the sets $w \cap (\beta, i)$ over all rings, i.e.,\ the
positions it occupies on each ring (check rows: \cref{lem:nl-footprint}); the set of rings it meets is also called
its footprint (the four-ring footprint of a check) in \cref{app:batched-switching};
\item[(iii)] slice $r \in \mathbb{Z}_\ell$: rows and generators of slice $r$ are those of slice $0$
translated by $x^r$, i.e.,\ by $r$ in the ring index; where a slice is indexed by a ring index it is written $i$
(\cref{app:switch-noiseless,app:bcs-setup});
\item[(iv)] $\mathrm{row}_m(r, j) = (x^r y^j a, x^r y^j b)$: the check row of $\mathrm{BC}(\ell, m)$
at slice $r$ and position $j$, on that code's own positions, with the same support for both
Pauli types;
\item[(v)] the embedding shift $C = (C_0, C_1) = (0, 6)$ (\cref{subsec:switching}).
\end{itemize}

\textbf{Anticommutation criterion.}
\begin{itemize}
\item[(i)] pairing of two supports $f$ and $h$:
$\langle f, h \rangle := [f_0 h_0^{*}]_0 + [f_1 h_1^{*}]_0$, where $[u]_0$ is the coefficient
of $x^0 y^0$ in $u \in \mathcal{R}$; a single qubit $(\beta, i, j)$ enters as its unit support
$x^i y^j$ on half $\beta$;
\item[(ii)] $\langle f, h \rangle$ is the overlap parity of $f$ and $h$, so the $X$-type operator of
support $f$ anticommutes with the $Z$-type operator of support $h$ if and only if $\langle f, h \rangle = 1$;
\item[(iii)] $X(f)$, $Y(f)$, $Z(f)$: the products of $X$, $Y$, $Z$ over the qubits of a support $f$;
\item[(iv)] the superscript $\perp$ on a space of supports denotes the supports with even overlap with all of its
elements. For the stabilizer space of one Pauli type of a code, this is the
centralizer of the stabilizers of the other type, that is, the supports of the undetectable operators, stabilizers and
logical operators alike.
\end{itemize}

\textbf{Ring polynomials.}
\begin{itemize}
\item[(i)] for odd $m$, the ring $R_m := \mathbb{F}_2[y]/(y^m - 1)$: the content of a binary support on one ring is
$f \in R_m$, position $j$ the monomial $y^j$; the weight is $\operatorname{wt} f$, the
reciprocal $f^{*}(y) = f(y^{-1})$, the parity $\pi(f) := f(1) \in \mathbb{F}_2$; the all-ones ring is $\Sigma := 1 + y + \dots + y^{m-1}$, written
$\Sigma_m$ where $m$ must be shown, so that
$\langle \Sigma, f \rangle = \pi(f)$ and $f\Sigma = \pi(f)\Sigma$; on a ring the pairing above reads
$\langle f, h \rangle = [f h^{*}]_0$;
\item[(ii)] a support on the $2\ell$ rings of $\mathrm{BC}(\ell,m)$ is a vector $c = (c_{\beta i}) \in R_m^{2\ell}$, and
$\pi(c) := (\pi(c_{\beta i})) \in \mathbb{F}_2^{2\ell}$.
\end{itemize}

\section{Code structure}
\applabel{app:code-structure}

\subsection{Rank and ring footprints}
\label[appendix]{app:rank-footprint}

\begin{lemma}[Check rank]
\label{lem:rank}
Let $H := H_X = H_Z$ be the check matrix of $\mathrm{BC}(\ell,m)$.
For every $\ell \ge 1$ and every odd $m$ with $5 \nmid m$,\footnote{For $5 \mid m$ the code is not used here.}
$\operatorname{rank}_{\mathbb{F}_2} H = \ell(m-1)$, so $\mathrm{BC}(\ell,m)$ encodes $2\ell$ logical qubits.
Moreover, $\mathcal{N} := \{u \in \mathcal{R} : ua = ub = 0\}$ is $\{f(x)\,\Sigma(y) : f \in
\mathbb{F}_2[x]/(x^{\ell}-1)\}$.
\end{lemma}
\begin{proof}
In $\mathcal{R}$ the rows of \cref{eq:bc-check} are $(ua, ub)$ with $b = a^{*}$ and $u$ a monomial,
and a general $u \in \mathcal{R}$, a sum of monomials, selects a sum of rows. So the rowspace is the image of the linear map
$u \mapsto (ua, ub)$ on $\mathcal{R}$, and $\mathcal{N}$ is its kernel.
Hence $\operatorname{rank} H = \ell m - \dim \mathcal{N}$, and the code encodes
$2\ell m - 2\operatorname{rank} H = 2\dim \mathcal{N}$ logical qubits (cf.\ Lemma~1 of
Ref.~\cite{Bravyi_2024_memory}). We show $\mathcal{N} = \{f(x)\,\Sigma(y)\}$, so that $\dim \mathcal{N} = \ell$.

\emph{A relation in $y$ alone.}
With $a = a_0 + x a_1$ (Notation), $b = a^{*} = a_0^{*} + x^{-1} a_1^{*}$, so $x b = a_1^{*} + x a_0^{*}$.
For $u \in \mathcal{N}$, $ua = ub = 0$ gives
\begin{equation*}
0 = y^{3} a_0^{*}\,(ua) + y^{3} a_1 x\,(ub) = y^{3}u\,\bigl(a_0^{*} a + a_1\,(x b)\bigr).
\end{equation*}
The bracket contains no $x$:
\begin{equation}
\begin{aligned}
a_0^{*} a + a_1\,(x b)
&= a_0^{*}(a_0 + x a_1) + a_1(a_1^{*} + x a_0^{*})\\
&= a_0 a_0^{*} + a_1 a_1^{*} + x\,(a_0^{*} a_1 + a_1 a_0^{*})\\
&= a_0 a_0^{*} + a_1 a_1^{*}\\
&= (1+y^{3})(1+y^{-3})\\
&\quad + (y^{2}+y^{4})(y^{-2}+y^{-4})\\
&= y^{3} + y^{-3} + y^{2} + y^{-2}\\
&= y^{-3}(1+y)(1+y^{5}) .
\end{aligned}
\label{eq:rank-det}
\end{equation}
With $v := u\,(1+y^{5})$ this gives
\begin{equation*}
0 = y^{3}u \cdot y^{-3}(1+y)(1+y^{5}) = v\,(1+y).
\end{equation*}

\emph{Showing $v = 0$.}
Since $v = yv$, the coefficient of $x^{i}y^{j}$ in $v$ does not depend on $j$, so $v = v'(x)\,\Sigma(y)$.
Each $x^{i}$-slice of $v = u\,(1+y^{5})$ has an even number of terms, since multiplying by $1+y^{5}$ turns every
monomial into two, whereas $v'(x)\,\Sigma(y)$ has $m$, an odd number, in every slice where $v'$ has a term. So
$v' = 0$, that is, $v = 0$.

\emph{The form of $u$.}
Now $v = 0$ means $u = y^{5}u$. For $5 \nmid m$ the multiples of $5$ exhaust $\mathbb{Z}_m$, so $u = y^{j}u$ for every $j$,
and the coefficient argument used for $v$ gives $u = f(x)\,\Sigma(y)$.

Conversely, $y^{j}\Sigma = \Sigma$ for every $j$, and each of $a_0, a_1, a_0^{*}, a_1^{*}$ is a sum of two powers of $y$,
so $\Sigma a = \Sigma b = 0$ and $f(x)\Sigma \in \mathcal{N}$. Hence
$\mathcal{N} = \{f(x)\,\Sigma(y)\}$, $\dim \mathcal{N} = \ell$, and $\operatorname{rank} H = \ell(m-1)$. The basis elements
$x^{r}\Sigma(y)$ of $\mathcal{N}$ are the $\ell$ product relations of \cref{subsec:bc-code}.
\end{proof}

\begin{lemma}[Ring footprints]
\label{lem:nl-footprint}
Let $m \ge 5$. The check row $\mathrm{row}_m(r,j)$ of $\mathrm{BC}(\ell,m)$ meets only the four
rings below, in the listed positions (indices modulo $\ell$ and $m$; the last two columns are reduced at
$m = 7$ and $m = 13$); for $\ell \ge 2$ these rings are distinct, each holding two qubits of the row.
\begin{equation*}
\begin{array}{c|c|c|c}
\text{ring} & \text{positions} & m = 7 & m = 13\\
\hline
(0,r) & \{j, j{+}3\} & \{j, j{+}3\} & \{j, j{+}3\}\\
(0,r{+}1) & \{j{+}2, j{+}4\} & \{j{+}2, j{+}4\} & \{j{+}2, j{+}4\}\\
(1,r) & \{j, j{-}3\} & \{j, j{+}4\} & \{j, j{+}10\}\\
(1,r{-}1) & \{j{-}2, j{-}4\} & \{j{+}3, j{+}5\} & \{j{+}9, j{+}11\}
\end{array}
\end{equation*}
\end{lemma}

\begin{figure}[!h]
\includegraphics[width=\columnwidth]{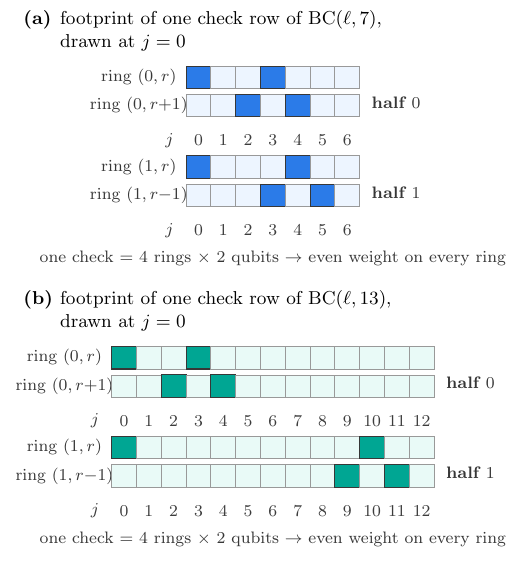}
\caption{Check-row footprints of \cref{lem:nl-footprint}, one panel per switched code:
filled cells are the qubits that one check row occupies on its four rings, two per ring, and the
pattern repeats for every row index. (a) $\mathrm{BC}(\ell,7)$: the check row
$\mathrm{row}_7(r, 0)$, each ring one loaded Steane block of $7$ qubits.
(b) $\mathrm{BC}(\ell,13)$: the check row $\mathrm{row}_{13}(r, 0)$, rings of
$13$ qubits.}
\label{fig:footprint}
\end{figure}

\begin{proof}
In $\mathrm{row}_m(r,j) = (x^{r}y^{j}a, x^{r}y^{j}b)$, the monomials $1$, $y^{3}$ of $a$ give positions $j$, $j{+}3$ of
ring $(0,r)$, and $xy^{2}$, $xy^{4}$ give $j{+}2$, $j{+}4$ of ring $(0,r{+}1)$. Since $b = a^{*}$, the right half
gives the same offsets with the opposite sign, on rings $(1,r)$ and $(1,r{-}1)$. The two positions of a pair differ by $2$ or $3$, nonzero modulo $m \ge 5$, and $r$,
$r \pm 1$ are distinct for $\ell \ge 2$. The last two columns reduce modulo $m$, e.g.\ $j{-}3 \equiv j{+}4$ modulo $7$,
and so on; \cref{fig:footprint} draws both cases.
\end{proof}

\begin{lemma}[Ring operators as a logical basis]
\label{lem:nl-ringops}
Let $m$ be odd, and let $\mathcal{T}$ be a stabilizer group on $\Lambda$ pairwise disjoint rings $(\beta,i)$ of $m$
qubits each (for $\mathrm{BC}(\ell,m)$, $\Lambda = 2\ell$), generated by $X$- and
$Z$-type operators of even weight on every ring. Then:
\begin{itemize}
\item[(i)] every ring operator commutes with $\mathcal{T}$;
\item[(ii)] $\bar{X}_{\beta i}$ and $\bar{Z}_{\beta' i'}$ anticommute if and only if
$(\beta,i) = (\beta',i')$, other pairs of ring operators commute, and no nontrivial product of
ring operators lies in $\mathcal{T}$, even up to a phase;
\item[(iii)] if $\mathcal{T}$ encodes $\Lambda$ logical qubits, the ring-operator pairs
$(\bar{X}_{\beta i}, \bar{Z}_{\beta i})$ form a symplectic basis of its logical space.
\end{itemize}
\end{lemma}

\begin{proof}
(i) A ring operator overlaps a generator of the other type in the generator's weight on that ring, which is even.

(ii) $\bar{X}_{\beta i}$ and $\bar{Z}_{\beta' i'}$ overlap in $m$ qubits, an odd number, if $(\beta,i) = (\beta',i')$,
and share no qubit otherwise. Hence a nontrivial product of ring operators anticommutes with some ring operator. By (i)
every element of $\mathcal{T}$ commutes with all ring operators, so such a product is not in $\mathcal{T}$, even up to
a phase.

(iii) By (i) the ring operators are logical operators, and by (ii) no nontrivial product of them is a stabilizer. The
logical operators, taken up to stabilizers and phases, form a binary vector space of dimension $2\Lambda$
\cite[Secs.~3.2 and~3.4]{Gottesman_1997_thesis}. The $2\Lambda$ ring operators are therefore a basis of it, and by (ii)
a symplectic one, with one anticommuting pair per ring.
\end{proof}

\begin{corollary}[Even ring parity]
\label{cor:nl-ring-parity}
For all $\ell \ge 1$ and $m \ge 5$, every element $w$ of the check rowspace of $\mathrm{BC}(\ell,m)$ satisfies
\begin{equation}
\operatorname{wt}\big( w \cap (\beta,i) \big) \;\equiv\; 0 \pmod{2}
\quad \text{on every ring } (\beta,i).
\label{eq:nl-even}
\end{equation}
Hence the ring operators commute with every check. For odd $m$, no nontrivial product of ring
operators is a stabilizer, and if moreover $5 \nmid m$, the $2\ell$ ring-operator pairs form a symplectic
basis of the logical operators.
\end{corollary}
\begin{proof}
A check row holds two qubits on each of its four rings (\cref{lem:nl-footprint}, \cref{fig:footprint}), and weight parity on a ring is additive under products, which gives
\cref{eq:nl-even}.

The check rows commute: by the definition of the pairing (Notation), which counts the overlap of two supports
modulo $2$,
\begin{equation*}
\langle (ua, ub), (va, vb) \rangle = [u v^{*} a a^{*}]_0 + [u v^{*} b b^{*}]_0 = 0,
\end{equation*}
since $b = a^{*}$ gives $b b^{*} = a^{*} a = a a^{*}$, so the two terms are equal.

Thus the stabilizer group of
$\mathrm{BC}(\ell,m)$ satisfies the hypothesis of \cref{lem:nl-ringops}, which for odd $m$ gives
the remaining claims, using \cref{lem:rank} for the basis.
\end{proof}

\subsection{\texorpdfstring{$\mathrm{BC}(1,7)$}{BC(1,7)} as two Steane codes}
\label[appendix]{app:bc17-steane}

{\renewcommand\therestatedthm{\ref{thm:bc17-steane}}\renewcommand\theHrestatedthm{r\ref{thm:bc17-steane}}%
\begin{restatedthm}[$\mathrm{BC}(1,7)$ is two Steane codes, restated]
Setting $\ell = 1$ gives $g = a(1,y) = 1 + y^2 + y^3 + y^4$ (Notation), with mirror image
$g^{*} = 1 + y^3 + y^4 + y^5$. For each Pauli type, the stabilizer group of $\mathrm{BC}(1,7)$ is generated by the
rows $(y^{j}g \mid 0)$ and $(0 \mid y^{j}g^{*})$, $j \in \mathbb{Z}_7$. Each half thus carries a $[[7,1,3]]$ Steane
code \cite{Steane_1996}, half~1 in the mirror orientation $j \mapsto -j$, and $\mathrm{BC}(1,7) = [[14,2,3]]$ is
their direct sum, the first entry of \cref{tab:bc-instances}.
\end{restatedthm}}

\begin{proof}[Proof of \cref{thm:bc17-steane}]
By construction $H_Z = H_X$ (\cref{eq:bc-check}), so it suffices to treat the $X$ type. At $\ell = 1$, $m = 7$,
row $j \in \mathbb{Z}_7$ of $H_X$ is $(U_j \mid V_j)$, half-0 columns first, with $U_j = y^{j}g$ and
$V_j = y^{j}g^{*}$; $H_{\mathrm{S}}$ is the block-diagonal matrix with rows $(U_j \mid 0)$ and $(0 \mid V_j)$,
$j = 0, 1, 2$:
\[
H_X \;=\; {\setlength{\arraycolsep}{2.6pt}\left[\begin{array}{ccccccc|ccccccc}
1&0&1&1&1&0&0&1&0&0&1&1&1&0\\
0&1&0&1&1&1&0&0&1&0&0&1&1&1\\
0&0&1&0&1&1&1&1&0&1&0&0&1&1\\
1&0&0&1&0&1&1&1&1&0&1&0&0&1\\
1&1&0&0&1&0&1&1&1&1&0&1&0&0\\
1&1&1&0&0&1&0&0&1&1&1&0&1&0\\
0&1&1&1&0&0&1&0&0&1&1&1&0&1\\
\end{array}\right]}
\]
\[
H_{\mathrm{S}} \;=\; {\setlength{\arraycolsep}{2.6pt}\left[\begin{array}{ccccccc|ccccccc}
1&0&1&1&1&0&0&0&0&0&0&0&0&0\\
0&1&0&1&1&1&0&0&0&0&0&0&0&0\\
0&0&1&0&1&1&1&0&0&0&0&0&0&0\\
0&0&0&0&0&0&0&1&0&0&1&1&1&0\\
0&0&0&0&0&0&0&0&1&0&0&1&1&1\\
0&0&0&0&0&0&0&1&0&1&0&0&1&1\\
\end{array}\right]}
\]
The two matrices are related row by row. Summing rows $j+1$, $j+2$, $j+4$ of $H_X$ gives $(U_j \mid 0)$, and summing
rows $j+3$, $j+5$, $j+6$ gives $(0 \mid V_j)$, as one checks on the columns at $j = 0$ and then by cyclic shift.
Conversely, each row $(U_j \mid V_j)$ of $H_X$ is $(U_j \mid 0) + (0 \mid V_j)$. Hence, for each Pauli type, the
stabilizer group is generated by the rows $(U_j \mid 0)$ and $(0 \mid V_j)$, and is the product of a group on half~0
and a group on half~1.

On half~0, the matrix shows $U_3 = U_0 + U_2$, and by cyclic shift $U_{j+3} = U_j + U_{j+2}$ for every $j$. So all
seven $U_j$ are sums of $U_0$, $U_1$, $U_2$, the upper block of $H_{\mathrm{S}}$. The seven columns of that block
are the seven nonzero vectors of $\mathbb{F}_2^{3}$, so it is a parity-check matrix of the $[7,4,3]$ Hamming code,
and half~0 carries the $[[7,1,3]]$ Steane code. Half~1 is the same with $V_{j+3} = V_j + V_{j+1}$ and the lower
block of $H_{\mathrm{S}}$. Since $V_j$ is $U_{-j}$ under $j \mapsto -j$, half~1 carries the Steane code in the
mirror orientation.

Finally, the distance of a direct sum of codes is the smallest distance of its factors, so
$\mathrm{BC}(1,7) = [[14,2,3]]$.
\end{proof}
\subsection{Stabilizer centers}
\label[appendix]{app:ring-lemmas}

For two stabilizer groups as in \cref{lem:nl-ringops}, the next lemma gives the sum and the intersection of their rowspaces. In
\cref{app:window} these are the span $W$ of the supports of a window and its common stabilizer $I$.

\begin{lemma}[Window center]
\label{lem:window-center}
Let $G$ and $H$ be lists of rows giving, on both Pauli types, the supports of two stabilizer groups, each as in
\cref{lem:nl-ringops} and encoding $\Lambda$ logical qubits, on the same $\Lambda$ rings of odd size $m$. Let $W$ and $I$ be the sum and the intersection of their
rowspaces, and $\Pi$ the span of the $\Lambda$ ring operators. Then:
\begin{itemize}
\item[(i)] $\operatorname{rowspace}(G)^{\perp} = \operatorname{rowspace}(G) \oplus \Pi$, and likewise for $H$;
\item[(ii)] $W^{\perp} = I \oplus \Pi$ and $W \cap W^{\perp} = I$;
\item[(iii)] $I^{\perp} = W \oplus \Pi$, and a support in $I^{\perp}$ lies in $W$ if and only if it has even weight
on every ring.
\end{itemize}
\end{lemma}

\begin{proof}
Every element of $W$ has even weight on every ring, whereas a nontrivial product of ring operators fills some ring,
of odd size $m$; so $W \cap \Pi = 0$.

(i) This is ``centralizer equals stabilizer plus logical'' on one Pauli type. The rows of $G$ commute with each other
and $\Pi$ has even overlap with them, so the sum $\operatorname{rowspace}(G) \oplus \Pi$ lies in the centralizer
$\operatorname{rowspace}(G)^{\perp}$. The code has $2\operatorname{rank} G$ independent stabilizer generators on
$\Lambda m$ qubits and encodes $\Lambda$ logical qubits, so $\Lambda m - 2\operatorname{rank} G = \Lambda$, and therefore
\begin{equation*}
\operatorname{rank} G + \Lambda = \Lambda m - \operatorname{rank} G = \dim \operatorname{rowspace}(G)^{\perp}.
\end{equation*}
The two spaces have equal dimension, so they are equal.

(ii) As $W$ is the sum of the two rowspaces, $W^{\perp} = \operatorname{rowspace}(G)^{\perp} \cap \operatorname{rowspace}(H)^{\perp}$,
the intersection of the two centralizers.
To show $W^{\perp} \subseteq I \oplus \Pi$, let $z \in W^{\perp}$. By (i), $z$ reads
$z = f + \rho = h + \rho'$ with $f$, $h$ in the two rowspaces and $\rho, \rho' \in \Pi$. Adding the two expressions
gives $f + h = \rho + \rho'$, whose left side lies in $W$ and right side in $\Pi$; as $W \cap \Pi = 0$, both vanish,
so $f = h$ lies in both rowspaces, that is, in $I$, and $z \in I \oplus \Pi$. For the reverse inclusion
$I \oplus \Pi \subseteq W^{\perp}$: $I$ lies in both rowspaces, so by (i) $I \oplus \Pi$ lies in both centralizers,
that is, in $W^{\perp}$.

For the second equality, $I \subseteq W \cap W^{\perp}$ by the above. If moreover $z \in W$ in the decomposition
above, then $\rho = z + f \in W \cap \Pi = 0$, so $z = f \in I$.

(iii) We first show $I^{\perp} = W \oplus \Pi$. By (ii), $I \subseteq W^{\perp}$, so $W \subseteq I^{\perp}$. The
elements of $I$ are stabilizers, of even weight on every ring, so they are orthogonal to the ring operators and
$\Pi \subseteq I^{\perp}$. Hence $W \oplus \Pi \subseteq I^{\perp}$, the sum being direct as $W \cap \Pi = 0$. By (ii),
$\dim W = \Lambda m - \dim W^{\perp} = \Lambda m - \dim I - \Lambda$, so
\begin{equation*}
\dim (W \oplus \Pi) = \Lambda m - \dim I = \dim I^{\perp},
\end{equation*}
and the inclusion is an equality.

For the second claim, take orthogonal complements in $W^{\perp} = I \oplus \Pi$ from (ii): $W = I^{\perp} \cap
\Pi^{\perp}$. A support is orthogonal to a ring operator exactly when it has even weight on that ring, so $\Pi^{\perp}$
is the set of supports of even weight on every ring, and $W$ consists of the elements of $I^{\perp}$ with this
property.
\end{proof}

\section{Noiseless code switching}
\applabel{app:switch-noiseless}

Both switches rest on two facts: the ring operators are logical operators of the code before and
after the switch (\cref{lem:nl-ringops}), and every measured check commutes with them.
\Cref{prop:nl-ringwise} shows that, for any logical basis common to the two codes, such a measurement acts as the identity on the logical qubits, and
\cref{thm:switch-noiseless,thm:switch-noiseless2} follow from it.

A stabilizer group is an abelian group of signed Pauli operators without $-\mathbf{1}$; the measurement outcomes set
the signs, which are tracked as the Pauli frame, and logical qubits are identified through the ring operators on both
sides of a switch.

\begin{proposition}[Switch preserving a common logical basis]
\label{prop:nl-ringwise}
Let $\mathcal{T}_{\mathrm{in}}$ and $\mathcal{T}_{\mathrm{out}}$ be stabilizer groups on the same physical qubits,
both encoding $\Lambda$ logical qubits, and let $\mathcal{L}$ be a set of $\Lambda$ pairs of Pauli operators that
forms a symplectic basis of the logical operators of both. Let commuting Pauli operators $\mathcal{P}_1, \ldots, \mathcal{P}_K$ generate
$\mathcal{T}_{\mathrm{out}}$ up to signs. Then, for every code state of $\mathcal{T}_{\mathrm{in}}$ and every
outcome sequence $(\omega_1, \ldots, \omega_K) \in \{\pm 1\}^K$ of nonzero probability, with $\omega_t$ the
eigenvalue found for $\mathcal{P}_t$, measuring $\mathcal{P}_1, \ldots, \mathcal{P}_K$ leaves the state in the
code space of $\langle \omega_t \mathcal{P}_t \rangle$, which is $\mathcal{T}_{\mathrm{out}}$ with frame signs, and
acts as the identity on the logical qubits defined by $\mathcal{L}$.
\end{proposition}

\begin{proof}
By assumption, $\mathcal{L}$ is a symplectic basis of the logical
operators of both groups, whatever the signs. Each $\mathcal{P}_t$ lies in $\pm\mathcal{T}_{\mathrm{out}}$ and so commutes with $\mathcal{L}$.
Let $G = \langle \omega_t \mathcal{P}_t \rangle$. The measurement takes a code state $\rho$ of
$\mathcal{T}_{\mathrm{in}}$ to $P\rho P/\operatorname{tr}(P\rho)$, with $P = \prod_t (\mathbf{1} + \omega_t \mathcal{P}_t)/2$
and $\operatorname{tr}(P\rho) > 0$. Since $\omega_t\mathcal{P}_t P = P$ for each $t$, $gP = P$ for every $g \in G$.
As $P \neq 0$ (the outcomes have nonzero probability), $G$ does not contain $-\mathbf{1}$, so $G$ is a stabilizer group,
and expanding the product gives
\begin{equation*}
P = \frac{1}{|G|}\sum_{g \in G} g ,
\end{equation*}
the projector onto the code space of $G$, where the state ends.

The logical state is fixed by the expectation values of the products $L$ of operators in $\mathcal{L}$. Each $L$
commutes with $P$, and $P^2 = P$, so
\begin{equation*}
\operatorname{tr}(L\,P\rho P) = \operatorname{tr}(PLP\rho) = \operatorname{tr}(LP\rho) = \frac{1}{|G|}\sum_{g \in G}\operatorname{tr}(Lg\rho).
\end{equation*}
If $g \in \pm\mathcal{T}_{\mathrm{in}}$, then $g \in \mathcal{T}_{\mathrm{in}}$: otherwise $-g \in \mathcal{T}_{\mathrm{in}}$
fixes $\rho$ and commutes with $P$, so the final state would be fixed by both $g$ and $-g$, which is impossible. Hence
$g\rho = \rho$, and the term is $\operatorname{tr}(L\rho)$.
Otherwise $g$ anticommutes with some $h \in \mathcal{T}_{\mathrm{in}}$: $g$ commutes with $\mathcal{L}$, and an operator
commuting with both $\mathcal{T}_{\mathrm{in}}$ and $\mathcal{L}$ lies in $\pm\mathcal{T}_{\mathrm{in}}$
\cite[Secs.~3.2 and~3.4]{Gottesman_1997_thesis}.
As $L$ commutes with $h$ and $h\rho = \rho h = \rho$, the term vanishes:
\begin{equation*}
\begin{aligned}
\operatorname{tr}(Lg\rho) &= \operatorname{tr}(Lg\,h\rho) = -\operatorname{tr}(hLg\,\rho) \\
&= -\operatorname{tr}(Lg\,\rho h) = -\operatorname{tr}(Lg\rho) .
\end{aligned}
\end{equation*}
So the sum is $c\operatorname{tr}(L\rho)$, with $c$ the fraction of $G$ in $\mathcal{T}_{\mathrm{in}}$; for
$L = \mathbf{1}$ it gives the outcome probability $\operatorname{tr}(P\rho) = c$. Hence
\begin{equation*}
\frac{\operatorname{tr}(L\,P\rho P)}{\operatorname{tr}(P\rho)} = \operatorname{tr}(L\rho)
\end{equation*}
for every $L$, and the logical state is unchanged.
\end{proof}

For the switches here, $\mathcal{L}$ is formed by the ring operators, with $\Lambda = 2\ell$ rings of odd size $m$
($7$ or $13$), the loaded group as $\mathcal{T}_{\mathrm{in}}$ and the stabilizer group of $\mathrm{BC}(\ell,m)$ as
$\mathcal{T}_{\mathrm{out}}$. By \cref{lem:nl-ringops}(iii), it suffices that (i) both groups are generated by $X$- and
$Z$-type operators of even weight on every ring and (ii) both encode $2\ell$ logical qubits; the proofs below check (i)
and (ii) in turn. For (ii), the generators number the same for both Pauli types, as $H_X = H_Z$ and each Bell
pair carries $XX$ and $ZZ$ on one support, and the number of logical qubits is the number of physical qubits minus twice
that number.

{\renewcommand\therestatedthm{\ref{thm:switch-noiseless}}\renewcommand\theHrestatedthm{r\ref{thm:switch-noiseless}}%
\begin{restatedthm}[restated]
Load $\mathrm{BC}(\ell,7)$ with $2\ell$ Steane blocks, one per ring in any orientation, and let the
switching measurement be the check rows of $\mathrm{BC}(\ell,7)$. Then the $2\ell$ ring-operator pairs
$(\bar X_{\beta i}, \bar Z_{\beta i})$ (\cref{subsec:bc-code}) form a symplectic basis of the logical space of both
the loaded Steane blocks and $\mathrm{BC}(\ell,7)$, so the noiseless switch implements the identity on the
encoded information.
\end{restatedthm}}

\begin{proof}[Proof of \cref{thm:switch-noiseless}]
(i) For $\mathcal{T}_{\mathrm{out}}$, this is \cref{cor:nl-ring-parity}. Each loaded block is a Steane code, in either
orientation, whose three independent weight-$4$ stabilizer generators per type lie on its ring, so
$\mathcal{T}_{\mathrm{in}}$ is even on every ring.

(ii) $\mathrm{BC}(\ell,7)$ encodes $2\ell$ logical qubits (\cref{lem:rank}), and $\mathcal{T}_{\mathrm{in}}$ encodes
$14\ell - 2 \cdot 6\ell = 2\ell$.

Then \cref{lem:nl-ringops} gives the common symplectic basis of ring-operator pairs, and \cref{prop:nl-ringwise}
the identity on the logical qubits.
\end{proof}

{\renewcommand\therestatedthm{\ref{thm:switch-noiseless2}}\renewcommand\theHrestatedthm{r\ref{thm:switch-noiseless2}}%
\begin{restatedthm}[restated]
Load $\mathrm{BC}(\ell,13)$ as in \cref{fig:switch-loading}(b): $\mathrm{BC}(\ell,7)$ embedded ring-wise by
$(\beta, i, j') \mapsto (\beta, i, j' + C_\beta)$ with $C = (0, 6)$, plus one Bell pair
$\ket{\Phi^+}$ on each of the three fresh position pairs of every ring, and measure the check
rows of $\mathrm{BC}(\ell,13)$. Then the $2\ell$ ring-operator pairs of $\mathrm{BC}(\ell,13)$ form a symplectic
basis of the logical space of both $\mathrm{BC}(\ell,13)$ and the loaded state, the embedded $\mathrm{BC}(\ell,7)$
state tensored with the $6\ell$ Bell pairs.
On each ring the ring operator of each Pauli type equals the old seven-qubit one times the
ring's three Bell-pair rows of that type, so the noiseless switch implements the identity on the
encoded information.
\end{restatedthm}}

\begin{proof}[Proof of \cref{thm:switch-noiseless2}]
For $\mathcal{T}_{\mathrm{out}}$, \cref{cor:nl-ring-parity} gives both hypotheses. For each Pauli type,
$\mathcal{T}_{\mathrm{in}}$ is generated by the embedded rows, the check rows of $\mathrm{BC}(\ell,7)$ relabeled by the
embedding, and by the rows of the $6\ell$ Bell pairs.

(i) The embedding relabels qubits within each ring, so the embedded rows keep their pairings and per-ring weights: they
commute and are even on every ring (\cref{cor:nl-ring-parity}). A Bell row has weight two on one ring and lies on fresh
positions, which no embedded row touches, and the $XX$ and $ZZ$ rows of one pair overlap in two qubits. So all
generators commute and are even on every ring.

(ii) Per type, the embedded rows have rank $6\ell$ (\cref{lem:rank}) and the Bell rows add $6\ell$ on the fresh
positions, so $\mathcal{T}_{\mathrm{in}}$ encodes $26\ell - 2\,(6\ell + 6\ell) = 2\ell$ logical qubits.

Then \cref{lem:nl-ringops} gives the common symplectic basis of ring-operator pairs, and \cref{prop:nl-ringwise}
the identity on the logical qubits. Finally, each thirteen-qubit ring operator is the old seven-qubit one times the ring's three Bell rows
of that type, which are stabilizers of the loaded state; so the two lie in the same logical class, and the logical
qubits are those of the embedded $\mathrm{BC}(\ell,7)$ state.
\end{proof}

\section{Switching distance}
\applabel{app:distance-proofs}

\subsection{Window framework}
\label[appendix]{app:window}

Throughout this appendix, statements are code-level: the faults are Pauli errors on the data qubits before the
switching round, with ideal measurements, and measurement errors and circuit faults are treated in the circuit-level
analysis of \cref{subsec:switching}. Such errors can trigger only first-layer detectors, so an error is
\emph{undetectable} when it triggers none of them, that is, when it commutes with the common stabilizer, as in
\cref{eq:switch-distance}.

\textbf{Rowspaces and the switching window.}
\begin{itemize}
\item[(i)] $\operatorname{rowspace}(G)$: the span of the rows of a row list $G$;
\item[(ii)] gauge rowspace of window $t \in \{1, 2\}$: $W_t = \operatorname{rowspace}(G_t) +
\operatorname{rowspace}(H_m)$, with $m = 7$ for $t = 1$ and $m = 13$ for $t = 2$. On one Pauli type, $G_1$ lists the
stabilizer generators of the loaded Steane blocks, $G_2$ the $7\ell$ embedded rows and the $6\ell$ Bell rows, and $H_m$,
the check matrix $H$ at ring size $m$, the new checks;
\item[(iii)] common stabilizer of window $t$: $I_t = \operatorname{rowspace}(G_t) \cap \operatorname{rowspace}(H_m)$;
in \cref{eq:switch-distance} and \cref{lem:window-center}, $I$ denotes the common stabilizer of the window at hand.
\end{itemize}

The window group $\mathcal{G}$ of switch $t$ is the joint gauge group of Ref.~\cite{Vuillot_2019_gauge}, generated by
the stabilizers of the old code (the input stabilizers, here the rows of $G_t$) and the new checks, of both Pauli
types. Every code involved is a \emph{self-dual} CSS code, and the input stabilizers have the same supports on both
types, so up to phases the elements of $\mathcal{G}$ are the operators with $X$-support $e_X$ and $Z$-support $e_Z$ for
$(e_X, e_Z) \in W_t \times W_t$, and the common stabilizer consists of those with $(e_X, e_Z) \in I_t \times I_t$. The
group $\mathcal{G}$ is in general not abelian, as input stabilizers may anticommute with individual new checks. An
error $(e_X, e_Z)$ is undetectable exactly when $e_X, e_Z \perp I_t$, and harmful exactly when $e_X \notin W_t$ or
$e_Z \notin W_t$.

For the window at hand we drop the index $t$. Both windows satisfy the hypotheses of \cref{lem:window-center} (proved in
\cref{app:ring-lemmas}) with $\Lambda = 2\ell$ and $(G, H) = (G_1, H_7)$ or $(G_2, H_{13})$: in each window
the old and the new stabilizer groups, those of \cref{thm:switch-noiseless,thm:switch-noiseless2}, are even on every ring and encode $2\ell$
logical qubits on the same $2\ell$ rings of odd size. An operator with supports $(e_X, e_Z)$ is central in
$\mathcal{G}$ if and only if $e_X, e_Z \in W \cap W^{\perp}$, which is $I$ by \cref{lem:window-center}(ii); so the center
of $\mathcal{G}$ is the common stabilizer, and the undetectable errors of \cref{eq:switch-distance} are those commuting
with the center. A \emph{dressed} logical operator of $\mathcal{G}$ commutes with the center and is not generated by
$\mathcal{G}$, so the harmful undetectable errors are exactly the dressed logical operators, and $d_{\mathrm{switch}}$ is
their minimum weight, the dressed distance of Ref.~\cite{Vuillot_2019_gauge}. For a harmful undetectable error
$(e_X, e_Z)$, the pure error $(e_X, 0)$ or $(0, e_Z)$ with support outside $W$ is also undetectable and harmful, and of no larger weight; so
$d_{\mathrm{switch}}$ is attained by a pure error, and it suffices to examine $X$-type errors $e$.

\textbf{Syndromes.} Translation invariance of the stabilizer group reduces the syndrome analysis to finite tables. Both
proofs use $3\ell$ common stabilizers $v_k(r) \in I_t$, $k \in \{0, 1, 2\}$ and $r \in \mathbb{Z}_\ell$, given in
\cref{lem:step1-generators,lem:step2-generators} (in \cref{app:switch-step2} they are written $v'_k(r)$): $v_k(0)$ is a
sum of check rows of the new code with $x$-exponent $0$, and $v_k(r)$ is its translate by $x^{r}$. We call
$v_0(r), v_1(r), v_2(r)$ \emph{slice}~$r$. By \cref{lem:nl-footprint}, for $\ell \ge 3$ a row with $x$-exponent $r$
meets only the four distinct rings $(0, r)$, $(0, r{+}1)$, $(1, r)$, $(1, r{-}1)$, in positions that depend on $m$ but
not on $\ell$, so a qubit on ring $(0, i)$ meets only the slices $i$ and $i - 1$, and a qubit on ring $(1, i)$ only the
slices $i$ and $i + 1$:
\begin{itemize}
\item[(i)] the syndrome $s(q) \in \mathbb{F}_2^{3\ell}$ of a qubit $q$ is the vector of pairings $\langle q, v_k(r) \rangle$
over $k$ and $r$; for an error $e$, $s(e) = \bigoplus_{q \in e} s(q)$, which is the zero vector $\mathbf{0}$ if $e$ is
undetectable;
\item[(ii)] the value of a qubit $(\beta, i, j)$ on slice $i{+}\delta$ is the triple $s_\delta(\beta, j) := \bigl(\langle (\beta, i, j), v_k(i{+}\delta)
\rangle\bigr)_{k = 0, 1, 2}$. It can be nonzero only on the qubit's own slice, $\delta = 0$, and on its
neighboring slice, $\delta = -1$ on half~$0$ and $\delta = +1$ on half~$1$, which we write $\delta = \mp 1$. These two
triples are the \emph{slice values} of the qubit; together they form the \emph{basic syndrome} of position $j$ on
half~$\beta$, a $6$-bit string, which is $s(\beta, 0, j)$ restricted to the slices $0$ and $\mp 1$.
\end{itemize}
As $v_k(r)$ is a translate of $v_k(0)$, a slice value depends neither on $i$ nor, by \cref{lem:nl-footprint}, on $\ell$,
so both syndrome tables hold for every $\ell \ge 3$. A \emph{syndrome class} is a maximal set of positions $j$ on one half
with the same basic syndrome. The $14$ basic syndromes of the first switch and the $26$ of the second are listed in
\cref{tab:step1-syndromes,tab:step2-syndromes}.

\textbf{Slices.} Suppose every slice value is nonzero, as holds in both switches. Then the syndrome of a qubit on
ring $(0,i)$ or $(1,i{-}1)$ is nonzero exactly on the two adjacent slices $i-1$ and $i$; these qubits form
\emph{interface}~$i$.

\begin{lemma}[Slice argument]
\label{lem:slice}
Suppose every slice value is nonzero, and let $e$ be an error with $s(e) = \mathbf{0}$ whose weight is at most $2$ if
$\ell = 3$ and at most $3$ if $\ell \ge 4$. Then
\begin{itemize}
\item[(i)] all qubits of $e$ lie on one interface $i$, the rings $(0,i)$ and $(1,i{-}1)$;
\item[(ii)] the values of the qubits of $e$ add to zero on each of the slices $i$ and $i-1$: with $J_0$ and $J_1$ the
positions of the qubits of $e$ on the rings $(0,i)$ and $(1,i{-}1)$,
\begin{align*}
\textstyle\sum_{j \in J_0} s_0(0, j) + \sum_{j \in J_1} s_{+1}(1, j) &= 0 \quad \text{(slice $i$)},\\
\textstyle\sum_{j \in J_0} s_{-1}(0, j) + \sum_{j \in J_1} s_0(1, j) &= 0 \quad \text{(slice $i-1$)}.
\end{align*}
\end{itemize}
\end{lemma}
\begin{proof}
Say a qubit \emph{meets} a slice if its syndrome is nonzero there; a qubit on interface $i$ meets exactly the
slices $i-1$ and $i$, and two different interfaces share at most one slice. A slice met by only one qubit of $e$ would
keep that qubit's nonzero value, so $s(e) = \mathbf{0}$ forces every met slice to be met at least twice.

\emph{Case $\ell = 3$.} Here $\operatorname{wt}(e) \le 2$. An error of weight $1$ meets each of its two slices once, so $e$ has two qubits. If they lie on
different interfaces, each of the two interfaces has a slice that the other does not meet, and that slice is met by one
qubit only. So both qubits of $e$ lie on one interface. The lemma stops at weight $2$ here because for $\ell = 3$ the three slices are pairwise adjacent: three qubits on the three different interfaces meet each slice exactly twice, so no slice is met by one qubit only.

\emph{Case $\ell \ge 4$.} If $\operatorname{wt}(e) \le 2$, the argument of the case $\ell = 3$ applies. Let
$\operatorname{wt}(e) = 3$ and suppose $e$ lies on two or more interfaces. Then at least three slices are met, each at
least twice, while the three qubits of $e$ make six meetings in all; so exactly three slices are met, each exactly
twice. No two qubits of $e$ lie on one interface, since they would already meet its two slices
twice and the third qubit would meet one of them a third time. So the three qubits lie on three different
interfaces that together meet only three slices. The two slices of each interface are adjacent, so these three slices
are pairwise adjacent, which is impossible for $\ell \ge 4$.

In both cases all qubits of $e$ lie on one interface $i$, so only the slices $i-1$ and $i$ are met, and
$s(e) = \mathbf{0}$ says that the values on each of them add to zero, which is (ii).
\end{proof}

\subsection{First switch (Stage~2): Steane codes to \texorpdfstring{$\mathrm{BC}(\ell,7)$}{BC(l,7)}}
\label[appendix]{app:switch-step1}

In the same-orientation loading of
\cref{thm:switch-step1} every block carries the Steane stabilizer words $y^{t}S$,
$t \in \mathbb{Z}_7$, the translates within its ring of the support $S = \{0, 2, 3, 4\}$ of
$g = a(1,y) = 1 + y^{2} + y^{3} + y^{4}$ (Notation); here and below $y^{t} \Omega = \{t + j \bmod 7 : j \in \Omega\}$ translates a set $\Omega$
of ring positions. These words span the $[7,3,4]$ simplex code $A$ generated by $g$, with basis $S$, $yS$, $y^{2}S$.
A check row
$\mathrm{row}_7(r,k)$ of $\mathrm{BC}(\ell,7)$ has a piece of weight $2$ on each of its four rings, not a Steane word;
multiplying it by $g$ makes every piece a Steane word, and gives the generators of $I_1$.

\begin{lemma}[First-switch generators]
\label{lem:step1-generators}
For $k \in \{0,1,2\}$ and $r \in \mathbb{Z}_\ell$ let $v_k(r)$ be the product of the four check
rows $\mathrm{row}_7(r,k)$, $\mathrm{row}_7(r,k{+}2)$, $\mathrm{row}_7(r,k{+}3)$,
$\mathrm{row}_7(r,k{+}4)$, i.e.,\ the pair $(ua, ub)$ with $u = x^{r} y^{k} g$. Then
$v_k(r) \in I_1$, and the $3\ell$ elements $v_k(r)$ form a basis of $I_1$, so $\dim I_1 = 3\ell$ for every
$\ell \ge 1$. Explicitly, for $\ell \ge 2$, $v_k(r)$ meets ring $(0,r)$ in the four
positions $y^k\{2,4,5,6\}$ and ring $(0,r{+}1)$ in $y^k\{0,1,2,5\}$ on half~$0$, and rings $(1,r)$
and $(1,r{-}1)$ in $y^k\{1,2,3,6\}$ on half~$1$.
\end{lemma}

\begin{proof}
\emph{Membership.} Every ring component of $(ua, ub)$ is a multiple of $g$, hence a Steane stabilizer word of the block loaded
onto that ring, so $v_k(r) \in \operatorname{rowspace}(G_1)$; as a sum of check rows,
$v_k(r) \in \operatorname{rowspace}(H_7)$. Hence $v_k(r) \in I_1$. The explicit supports follow by multiplying out
$y^{k} g$ times $a_0$, $a_1$ and $a_0^{*} = 1 + y^{4}$, $a_1^{*} = y^{3} + y^{5}$ in $R_7$, the components on the
rings $(0,r)$, $(0,r{+}1)$, $(1,r)$ and $(1,r{-}1)$ respectively.

\emph{Basis.} An element of $\operatorname{rowspace}(H_7)$ is a sum of check rows, $(ua, ub)$ with $u \in \mathcal{R}$
recording which rows are summed: $\mathrm{row}_7(r,k)$ for each monomial $x^{r}y^{k}$ of $u$. It lies in $I_1$ exactly
when every ring component is a Steane word, that is, lies in $A = gR_7$; we determine the $u$ for which this holds.

First, each ring splits into Steane words and the rest. Let $h = 1 + y^{2} + y^{3}$. As $y^{7} - 1 = gh$ has no repeated
factor, $g$ and $h$ are coprime, so every element of $R_7$ is uniquely a multiple of $g$ plus a multiple of $h$ (the
Chinese remainder theorem): $R_7 = gR_7 \oplus hR_7 = A \oplus hR_7$. A ring component is thus a Steane word if and only if its $hR_7$ part vanishes. Coefficient by
coefficient in $x$, every $u \in \mathcal{R}$ likewise splits uniquely as $u = u_g + u_h$ with $u_g \in g\mathcal{R}$ and
$u_h \in h\mathcal{R}$.

Second, only $u_g$ matters. The ring components of $u_g a$ and $u_g b$ are multiples of $g$, and those of $u_h a$ and
$u_h b$ multiples of $h$. So every ring component of $(ua, ub)$ is a Steane word if and only if $u_h a = u_h b = 0$, that
is, the rows selected by $u_h$ cancel. By \cref{lem:rank} ($m = 7$) this means $u_h \in \mathcal{N} =
\{f(x)\,\Sigma_7(y)\}$: for some values of $r$, $u_h$ selects all seven rows $\mathrm{row}_7(r,k)$, $k \in \mathbb{Z}_7$,
and these sum to zero. Then $(ua, ub) = (u_g a, u_g b)$, and $I_1$ is the image of $g\mathcal{R}$ under $u \mapsto (ua, ub)$.

Third, distinct $u_g$ give distinct elements. If $u_g$ and $u'_g$ give the same element, their difference
$d = u_g + u'_g \in g\mathcal{R}$ has $da = db = 0$, so $d \in \mathcal{N}$. As $h$
has three terms, $h\Sigma_7 = h(1)\Sigma_7 = \Sigma_7$, so $\mathcal{N} \subseteq h\mathcal{R}$; thus $d$ is a multiple of
both $g$ and $h$, and $d = 0$. Hence the basis $x^{r} y^{k} g$, $k \in \{0,1,2\}$, $r \in \mathbb{Z}_\ell$, of
$g\mathcal{R}$ is sent to a basis of $I_1$, the $v_k(r)$, and $\dim I_1 = 3\ell$.
\end{proof}

\begin{table}[ht]
\caption{Basic syndromes of the first switch: the $14$ values $s(\beta, 0, j)$ of
\cref{lem:step1-syndromes}(i) as $6$-bit strings, in two $3$-bit groups for the qubit's own and neighboring slices,
$\delta = 0 \,\vert\, \mp 1$ ($\mp$: $-$ on half~$0$, $+$ on half~$1$), each group listing $k = 0, 1, 2$ from left to right.}
\label{tab:step1-syndromes}
\centering
\setlength{\tabcolsep}{18pt}
\vspace{\baselineskip}
\begin{tabular}{ccc}
\toprule
$\beta$ & $j$ & $s(\beta,0,j)$ \\
\midrule
0 & 0 & $011\,\vert\,101$ \\
0 & 1 & $001\,\vert\,110$ \\
0 & 2 & $100\,\vert\,111$ \\
0 & 3 & $010\,\vert\,011$ \\
0 & 4 & $101\,\vert\,001$ \\
0 & 5 & $110\,\vert\,100$ \\
0 & 6 & $111\,\vert\,010$ \\
\midrule
1 & 0 & $010\,\vert\,010$ \\
1 & 1 & $101\,\vert\,101$ \\
1 & 2 & $110\,\vert\,110$ \\
1 & 3 & $111\,\vert\,111$ \\
1 & 4 & $011\,\vert\,011$ \\
1 & 5 & $001\,\vert\,001$ \\
1 & 6 & $100\,\vert\,100$ \\
\bottomrule
\end{tabular}
\vspace{\baselineskip}
\end{table}

For an integer $t$, let $B_t$ be the $3 \times 7$ matrix whose rows are $y^{t}S$, $y^{t+1}S$, $y^{t+2}S$, as vectors
in $\mathbb{F}_2^{7}$. Its rows are $y^{t}$ times the basis $S$, $yS$, $y^{2}S$ of $A$, so they are again a basis of $A$.

\begin{lemma}[First-switch syndromes]
\label{lem:step1-syndromes}
For $\ell \ge 3$:
\begin{itemize}
\item[(i)] the slice values $s_0(0, j)$, $s_{-1}(0, j)$ and $s_0(1, j) = s_{+1}(1, j)$ of the qubits $(0,i,j)$ and
$(1,i,j)$ are the $j$-th columns of $B_2$, $B_5$ and $B_6$, respectively; these give \cref{tab:step1-syndromes};
\item[(ii)] every slice value is nonzero, as \cref{lem:slice} requires; in particular, no single-qubit error has
$s(e) = \mathbf{0}$;
\item[(iii)] the minimum weight of a nonzero $e$ with $s(e) = \mathbf{0}$ is $3$, attained by the Hamming triples
$y^{t}\{0,1,3\}$ on a single ring. For $\ell \ge 4$ these are the only ones of weight $3$; for $\ell = 3$ there are
others, such as one qubit at the same position on each of the three half-1 rings.
\end{itemize}
\end{lemma}

\begin{proof}
(i) A half-0 qubit $(0, i, j)$ lies on the ring $(0, r)$ of $v_k(r)$ for $r = i$ ($\delta = 0$)
and on its ring $(0, r{+}1)$ for $r = i - 1$ ($\delta = -1$); a half-1 qubit $(1, i, j)$ lies on
the ring $(1, r)$ for $r = i$ ($\delta = 0$) and on the ring $(1, r{-}1)$ for $r = i + 1$
($\delta = +1$). Reading the supports of \cref{lem:step1-generators} on these rings gives (i).

(ii) In every row of \cref{tab:step1-syndromes} both groups are nonzero.

(iii) \emph{Minimum weight $3$.} By (ii), no single qubit has $s(e) = \mathbf{0}$. By \cref{lem:slice}, an $e$ of weight $2$ with
$s(e) = \mathbf{0}$ would be two qubits on one interface with equal values on both slices, that is, two equal rows of
\cref{tab:step1-syndromes}; no two rows are equal. The half-0 rows $j \in y^{t}\{0,1,3\}$ add to zero in each group,
and so do the half-1 rows; so the minimum weight is $3$, attained by these triples.

\emph{For $\ell \ge 4$, only these triples have weight $3$.} Let $\ell \ge 4$, $\operatorname{wt}(e) = 3$ and
$s(e) = \mathbf{0}$. By (ii) and \cref{lem:slice}, $e$ lies on an interface $i$, and its
positions $J_0$ and $J_1$ on the rings $(0,i)$ and $(1,i{-}1)$ satisfy the two equations of \cref{lem:slice}(ii).
Write the half-0 row $j$ of \cref{tab:step1-syndromes} as $L_j \vert R_j$ and the half-1 row $j$ as $M_j \vert M_j$;
the equations read
\begin{align*}
\textstyle\sum_{j \in J_0} L_j + \sum_{j \in J_1} M_j &= 0 \quad \text{(slice $i$)},\\
\textstyle\sum_{j \in J_0} R_j + \sum_{j \in J_1} M_j &= 0 \quad \text{(slice $i-1$)}.
\end{align*}
Adding them gives $\sum_{j \in J_0} (L_j + R_j) = 0$. By \cref{tab:step1-syndromes}, the seven sums $L_j + R_j$ are
$110$, $111$, $011$, $001$, $100$, $010$, $101$ for $j = 0, \ldots, 6$, distinct and nonzero, and so are the seven
$M_j$. As one or two distinct nonzero vectors never add to zero, $J_0$ is empty or has three elements, and in the first
case $J_1$ has three elements. So $e$ lies on one ring, where the own-slice values of its three positions add to zero.
By (i) these values are columns of $B_2$ or $B_6$, whose rows are a basis of $A$; so the three positions form a
weight-$3$ word of $A^{\perp}$, one of the seven translates of $\{0,1,3\}$.

\emph{For $\ell = 3$, there are others.} One qubit at the same position on each of the three half-1
rings meets each slice twice. All half-1 qubits at one position have the same two slice values, so the two values on
each slice are equal and cancel; this error has $s(e) = \mathbf{0}$ without lying on one ring.

\end{proof}

{\renewcommand\therestatedthm{\ref{thm:switch-step1}}\renewcommand\theHrestatedthm{r\ref{thm:switch-step1}}\hbadness=6000
\begin{restatedthm}[restated]
\leavevmode
\begin{itemize}
\item[(i)] Load the $2\ell$ rings of $\mathrm{BC}(\ell,7)$ with Steane $[[7,1,3]]$ blocks in the same
orientation: both halves carry the stabilizer pattern of $a(1,y)$, not its mirror.
\item[(ii)] The input stabilizers are those of the loaded Steane blocks.
\end{itemize}
Then $d_{\mathrm{switch}}(\ell) = 3$ for every $\ell \ge 3$.
\end{restatedthm}}

\begin{proof}[Proof of \cref{thm:switch-step1}]
\emph{Lower bound.} An undetectable $e$ commutes with $I_1$, which contains every $v_k(r)$
(\cref{lem:step1-generators}), so $s(e) = \mathbf{0}$; by \cref{lem:step1-syndromes}(iii), a nonzero such $e$ has
weight at least $3$, for every $\ell \ge 3$.

\emph{Upper bound.} A weight-$3$ word $e$ of $A^{\perp}$ on one ring is a logical operator of the
Steane block there, so $e \perp \operatorname{rowspace}(G_1) \supseteq I_1$; it is odd on its ring,
so it is harmful (\cref{lem:window-center}(iii)).
\end{proof}

\textbf{Orientation.} The same-orientation loading of \cref{thm:switch-step1}(i) is irrelevant for
the noiseless switch but decisive for its switching distance: with half~1 loaded in the mirror orientation of
\cref{thm:bc17-steane} and half~0 unchanged, enumeration for $3 \le \ell \le 6$ gives
$\dim I_1 = 6$ (against $3\ell$, \cref{lem:step1-generators}) and $d_{\mathrm{switch}} = 2$,
attained by two qubits at the same position on two rings of one half.

\subsection{Second switch (Stage~3): \texorpdfstring{$\mathrm{BC}(\ell,7)$}{BC(l,7)} plus Bell pairs to
\texorpdfstring{$\mathrm{BC}(\ell,13)$}{BC(l,13)}}
\label[appendix]{app:switch-step2}

In the second window, $G_2$ lists the embedded rows and the
Bell rows, and $H_{13}$ the rows $\mathrm{row}_{13}$ (support rules in
\cref{lem:nl-footprint} and the Notation); the embedded row $\mathrm{row}_7^{\mathrm{emb}}(r, j)$
is the image of $\mathrm{row}_7(r, j)$ under the embedding (positions taken
modulo $7$, then shifted by $C_\beta$). On every ring the Bell pairs of \cref{fig:switch-loading}(b)
occupy the fresh position pairs $\{7,8\}$, $\{9,12\}$, $\{10,11\}$ on half~$0$ and
$\{0,3\}$, $\{1,2\}$, $\{4,5\}$ on half~$1$. Write $\mathcal{R}_x := \mathbb{F}_2[x]/(x^{\ell}-1)$,
acting on supports by ring translation.

The proof of \cref{thm:switch-step2} splits the common stabilizer $I_2$ into two parts. The first is the span
$\mathcal{V}$ of the $3\ell$ elements $v'_k(r)$ of \cref{lem:step2-generators}, against which the syndromes $s$ of
\cref{tab:step2-syndromes} are taken; it settles the errors of weight at most $2$ (\cref{lem:step2-syndromes}). The
second, present only when $5 \mid \ell$, consists of four further elements $\psi, \ldots, x^{3}\psi$
(\cref{lem:step2-common}) and settles the errors of weight $3$.

\begin{lemma}[Second-switch generators]
\label{lem:step2-generators}
Let $v'_k(r) := \bigoplus_{j \in \Omega_k} \mathrm{row}_{13}(r, j)$ for the position sets
$\Omega_0 = \{1, 2, 7, 8\}$, $\Omega_1 = \{1, 3, 4, 7, 9, 10\}$, and $\Omega_2 = \{1, 3, 5, 7, 9, 11\}$. Then
every $v'_k(r)$ is also a sum of embedded rows and Bell rows, so
$\mathcal{V} := \operatorname{span}\{v'_k(r)\} \subseteq I_2$. Every nonzero element of $\mathcal{V}$ occupies a fresh
position, and $\dim_{\mathbb{F}_2} \mathcal{V} = 3\ell$.
\end{lemma}

\begin{proof}
By \cref{lem:nl-footprint}, the elements $v'_k(r)$, $k = 0, 1, 2$ in turn, have the
footprints
$\{1,2,4,5,7,8,10,11\}$, $\{0,1,3,6,9,12\}$, $\{3,4,\ldots,12\}$ on ring $(0,r)$ (the sets
$\bigoplus_{j \in \Omega_k} \{j, j{+}3\}$);
$\{3,4,5,6,9,10,11,12\}$, $\{0,1,3,6,7,8,9,12\}$, $\{2,3\}$ on ring $(0,r{+}1)$;
$\{1,2,4,5,7,8,11,12\}$, $\{0,3,6,9,10,11\}$, $\{0,\ldots,9\}$ on ring $(1,r)$; and
$\{0,3,4,5,6,10,11,12\}$, $\{0,1,2,3,6,7,8,10\}$, $\{9,10\}$ on ring $(1,r{-}1)$.
On the old positions these agree, ring by ring, with the footprints of the sums of the embedded
rows $\mathrm{row}_7^{\mathrm{emb}}(r,j)$ over $j \in \Omega_k \cap \{0,\ldots,6\}$, that is, $\{1,2\}$, $\{1,3,4\}$, and $\{1,3,5\}$ for $k = 0, 1, 2$.
On the fresh positions every footprint
above is a union of Bell pairs (\cref{fig:switch-loading}(b)). Adding these embedded rows to $v'_k(r)$
therefore clears the old positions. As the embedded rows avoid the fresh positions, what remains is a union
of Bell pairs, that is, a sum of Bell rows. This decomposition of $v'_k(r)$ into embedded rows and Bell rows holds in $\mathcal{R}$, hence for every $\ell$.
So $v'_k(r) \in \operatorname{rowspace}(G_2) \cap \operatorname{rowspace}(H_{13}) = I_2$.

\emph{Independence.} For $f_k \in \mathcal{R}_x$, read the half-$0$ part of $\sum_k f_k\, v'_k(0)$ as a polynomial in
$y$ with coefficients in $\mathcal{R}_x$. As $v'_k(0)$ meets half~$0$ only on the rings $(0,0)$ and $(0,1)$, its
coefficient at a half-$0$ position $j$ is $0$, $1$, $x$, or $1+x$ as $j$ lies in neither of its two half-$0$
footprints, only the first, only the second, or both; that of $\sum_k f_k v'_k(0)$ is the sum of these times $f_k$.
At the fresh positions $7$, $9$, $10$ the footprints above give the coefficients $M (f_0, f_1, f_2)^{\mathsf{T}}$ with
\begin{equation*}
M = \begin{pmatrix} 1 & x & 1\\ x & 1+x & 1\\ 1+x & 0 & 1 \end{pmatrix},
\end{equation*}
whose rows, for the positions $7$, $9$, $10$ in turn, list the coefficients of $v'_0(0)$, $v'_1(0)$, $v'_2(0)$ there.
Expanding along the third
column, $\det M = (1+x)^{2} + x(1+x) + (1 + x + x^{2}) = x^{2}$, which is invertible in $\mathcal{R}_x$.
Hence $M$ is invertible: if $\sum_k f_k v'_k(0)$ vanishes at $7$, $9$, $10$, then all $f_k = 0$. So every
nonzero element of $\mathcal{V}$ occupies a fresh position, and the $3\ell$ elements $v'_k(r) = x^{r} v'_k(0)$
are independent.
\end{proof}

\begin{table}[ht]
\caption{The $26$ basic syndromes $s(\beta, 0, j)$ of \cref{lem:step2-syndromes}, grouped by class:
the positions $j$ of a class share the syndrome shown, and the syndromes of distinct classes of one
half differ. Syndromes are $6$-bit strings in two $3$-bit groups for the qubit's own and neighboring slices,
$\delta = 0 \,\vert\, \mp 1$ ($\mp$: $-$ on half~$0$, $+$ on half~$1$; on every other slice the value is zero),
in this order, each group listing $k = 0, 1, 2$ from left to right.}
\label{tab:step2-syndromes}
\centering
\setlength{\tabcolsep}{14pt}
\vspace{\baselineskip}
\begin{tabular}{cll}
\toprule
$\beta$ & Class & Syndrome\\
\midrule
0 & $\{0\}$ & $010\,\vert\,010$\\
0 & $\{1\}$ & $110\,\vert\,010$\\
0 & $\{2\}$ & $100\,\vert\,001$\\
0 & $\{3\}$ & $011\,\vert\,111$\\
0 & $\{4,5,10,11\}$ & $101\,\vert\,100$\\
0 & $\{6,9,12\}$ & $011\,\vert\,110$\\
0 & $\{7,8\}$ & $101\,\vert\,010$\\
\midrule
1 & $\{0,3,6\}$ & $011\,\vert\,110$\\
1 & $\{1,2,7,8\}$ & $101\,\vert\,010$\\
1 & $\{4,5\}$ & $101\,\vert\,100$\\
1 & $\{9\}$ & $011\,\vert\,001$\\
1 & $\{10\}$ & $010\,\vert\,111$\\
1 & $\{11\}$ & $110\,\vert\,100$\\
1 & $\{12\}$ & $100\,\vert\,100$\\
\bottomrule
\end{tabular}
\vspace{\baselineskip}
\end{table}

\begin{lemma}[Second-switch syndromes]
\label{lem:step2-syndromes}
For $\ell \ge 3$:
\begin{itemize}
\item[(i)] the basic syndromes $s(\beta, 0, j)$ are those of \cref{tab:step2-syndromes};
\item[(ii)] every slice value is nonzero---$s_0$ and $s_{-1}$ on half~$0$, $s_0$ and $s_{+1}$ on
half~$1$---as \cref{lem:slice} requires, so every single-qubit error has a nonzero syndrome;
\item[(iii)] qubits $q \neq q'$ have $s(q) = s(q')$ if and only if they lie on one ring and in one
syndrome class.
\end{itemize}
\end{lemma}

\begin{proof}
(i) The $k$-th bit of $s_\delta(\beta, j)$ is $1$ exactly when position $j$ lies in the
footprint of $v'_k(i + \delta)$ on ring $(\beta, i)$, listed in the proof of
\cref{lem:step2-generators}: the own-slice value ($\delta = 0$) is read off the ring-$(\beta, r)$ footprint,
and the neighboring-slice value off the ring-$(0, r{+}1)$ footprint on half~$0$ and off the
ring-$(1, r{-}1)$ footprint on half~$1$.

(ii) In every row of \cref{tab:step2-syndromes} both groups are nonzero.

(iii) One ring and one class give equal basic syndromes, hence equal syndromes. Conversely, by (ii)
and \cref{lem:slice}, $q$ and $q'$ lie on an interface $i$, the rings $(0,i)$ and $(1,i{-}1)$.
On one ring, equal syndromes mean equal basic syndromes, that is, one class. Across the two rings,
they would make a half-$0$ row $s_0 \vert s_{-1}$ of \cref{tab:step2-syndromes} equal to a half-$1$
row with its two groups swapped; the swapped half-$1$ rows are $110\vert011$, $010\vert101$,
$100\vert101$, $001\vert011$, $111\vert010$, $100\vert110$, $100\vert100$, and none is a half-$0$ row.
\end{proof}

So among the errors of weight at most $2$, $\mathcal{V}$ misses exactly the pairs of one class on one ring.
We show that these pairs lie in $W_2$. Write $\{j, j'\}_{\beta, r}$ for the pair $\{j, j'\}$ on ring $(\beta, r)$. The Bell rows are the
pairs $\{7,8\}$, $\{9,12\}$, $\{10,11\}$ of half~$0$ and $\{0,3\}$, $\{1,2\}$, $\{4,5\}$ of half~$1$ on every ring. Adding
a row $\mathrm{row}_{13}$ and an embedded row, the two canceling wherever their supports coincide, gives six more:
\begin{equation*}
\begin{aligned}
\mathrm{row}_{13}(r,0) \oplus \mathrm{row}_7^{\mathrm{emb}}(r,0) &= \{0,6\}_{1,r},\\
\mathrm{row}_{13}(r,1) \oplus \mathrm{row}_7^{\mathrm{emb}}(r,1) &= \{1,7\}_{1,r},\\
\mathrm{row}_{13}(r,2) \oplus \mathrm{row}_7^{\mathrm{emb}}(r,2) &= \{2,8\}_{1,r} \oplus \{0,6\}_{1,r-1},\\
\mathrm{row}_{13}(r,12) \oplus \mathrm{row}_7^{\mathrm{emb}}(r,6) &= \{6,12\}_{0,r},\\
\mathrm{row}_{13}(r,11) \oplus \mathrm{row}_7^{\mathrm{emb}}(r,5) &= \{5,11\}_{0,r},\\
\mathrm{row}_{13}(r,10) \oplus \mathrm{row}_7^{\mathrm{emb}}(r,4) &= \{4,10\}_{0,r} \oplus \{6,12\}_{0,r+1}.
\end{aligned}
\end{equation*}
So $\{0,6\}$, $\{1,7\}$, $\{2,8\}$ on every half-$1$ ring and $\{4,10\}$, $\{5,11\}$, $\{6,12\}$ on every half-$0$ ring lie
in $W_2$. Together with the Bell pairs, they join the positions of each ring into exactly the classes of
\cref{tab:step2-syndromes}. Hence every pair of one class on one ring lies in $W_2$: it is a product of rows of $G_2$ and
$H_{13}$, not a logical error.

\textbf{The second part.} Whether $I_2$ is larger than $\mathcal{V}$ decides the errors of weight $3$. Let
$\Phi_5(x) := 1 + x + x^2 + x^3 + x^4$. It is irreducible over
$\mathbb{F}_2$, so $\gcd(\Phi_5, x^{\ell}-1)$ is $\Phi_5$ if
$5 \mid \ell$ and $1$ otherwise.

\begin{lemma}[Common stabilizer of the second switch]
\label{lem:step2-common}
For every $\ell \ge 1$, $\dim I_2 = 3\ell + 4\,[5 \mid \ell]$. Hence $I_2 = \mathcal{V}$ if
$5 \nmid \ell$. If $5 \mid \ell$, then $I_2 = \mathcal{V} \oplus \mathcal{R}_x \psi$, where
$\dim \mathcal{R}_x \psi = 4$ with basis $\psi, x\psi, x^2\psi, x^3\psi$, and
$\psi$ is the support whose positions on ring $(\beta, i)$ are the entry in row $\beta$ and column $i \bmod 5$ of the
following table; it has period five in the ring index and avoids every fresh position:
\begin{equation*}
\begin{array}{c|ccccc}
i \bmod 5 & 0 & 1 & 2 & 3 & 4\\
\hline
\beta = 0 & \{1,2\} & \{0,3\} & \varnothing & \{1,3\} & \{0,2\}\\
\beta = 1 & \{9,12\} & \{10,11\} & \{10,12\} & \{9,11\} & \varnothing
\end{array}
\end{equation*}
\end{lemma}

\begin{proof}
\emph{Setup.} We compute in the polynomial ring $\mathcal{R}_x[y]$, reading an element of
$\mathcal{R}$ at $m = 7$ or $m = 13$ through its representative of $y$-degree below $m$; $\deg$ is the degree in $y$.
At either $m$,
\begin{equation*}
y^{4} b = x^{-1}(1 + y^{2}) + y + y^{4}
\end{equation*}
is a polynomial of degree $4$, the same for both codes.

The coefficient ring $\mathcal{R}_x$ has zero divisors, for instance $(1 + x)(1 + x + \dots + x^{\ell-1}) = x^{\ell} - 1 = 0$,
so a nonzero factor cannot in general be canceled from both sides of an equation in $\mathcal{R}_x[y]$. Call the
coefficient of the highest power of $y$ in a polynomial its leading coefficient.
If the leading coefficient of $f$ is invertible in $\mathcal{R}_x$, then $f$ can be canceled from both sides of an
equation $fg = fh$.

A support $w = (w_0, w_1)$ commutes with the check row $(ua, ub)$ of $\mathrm{BC}(\ell,m)$ exactly when (Notation)
\begin{equation*}
\begin{aligned}
\langle w, (ua, ub) \rangle &= [w_0 u^{*} a^{*}]_0 + [w_1 u^{*} b^{*}]_0\\
&= [u^{*}(w_0 b + w_1 a)]_0 = 0,
\end{aligned}
\end{equation*}
the last step by $a^{*} = b$ and $b^{*} = a$. For $u = x^{r}y^{j}$ this is the coefficient of $x^{r}y^{j}$ in $w_0 b + w_1 a$, so the
support commutes with every check row if and only if $w_0 b + w_1 a = 0$ in $\mathcal{R}$ at that $m$. If it is also even on every ring, it lies in the check rowspace
(\cref{lem:window-center}(iii) with $G = H$).

\emph{$\psi$ is a common stabilizer.} Let $5 \mid \ell$. We show that $\psi$ is a stabilizer of both codes, that is,
$\psi \in \operatorname{rowspace}(H_{13}) \cap \operatorname{rowspace}(G_2) = I_2$. By the Setup, this takes two facts
for each code: $\psi$ commutes with every check row ($w_0 b + w_1 a = 0$), so it is a stabilizer up to a logical
operator; and $\psi$ is even on every ring, which excludes the logical operator. The second holds because every
entry of the table has $0$ or $2$ positions.

For the first, we write $\psi$ as polynomials. Let $\Gamma := \sum_{k=0}^{\ell/5-1} x^{5k}$, so
that $x^{5}\Gamma = \Gamma$; a term $\Gamma x^{t} y^{j}$ occupies position $j$ on the rings with $i \bmod 5 = t$,
column $t$ of the table, so the table gives $\psi = (U_\psi, y^{9}V_\psi)$ with
\begin{equation*}
\begin{aligned}
U_\psi &= \Gamma\big((x + x^{4}) + (1 + x^{3})y\\
&\qquad + (1 + x^{4})y^{2} + (x + x^{3})y^{3}\big),\\
V_\psi &= \Gamma\big((1 + x^{3}) + (x + x^{2})y\\
&\qquad + (x + x^{3})y^{2} + (1 + x^{2})y^{3}\big).
\end{aligned}
\end{equation*}
Multiplying out, with $x^{5}\Gamma = \Gamma$,
\begin{equation*}
\begin{aligned}
&U_\psi\, y^{4}b = V_\psi a\\
&\quad = \Gamma\big((1 + x^{3}) + (x + x^{2})y + (x^{3} + x^{4})y^{2}\\
&\qquad + (x^{2} + x^{3})y^{5} + (1 + x^{4})y^{6} + (x + x^{3})y^{7}\big).
\end{aligned}
\end{equation*}

At $m = 13$, $b = y^{9} \cdot y^{4}b$, so for $w = \psi$
\begin{equation*}
w_0 b + w_1 a = y^{9}\big(U_\psi\, y^{4}b + V_\psi a\big) = 0,
\end{equation*}
and $\psi \in \operatorname{rowspace}(H_{13})$. For $G_2$, shift the half-$1$ positions of $\psi$ back by $6$ to get
$\psi_7 := (U_\psi, y^{3}V_\psi)$ on $\mathrm{BC}(\ell,7)$, with the same weight as $\psi$ on every ring. At $m = 7$,
$b = y^{3} \cdot y^{4}b$, so for $w = \psi_7$
\begin{equation*}
w_0 b + w_1 a = y^{3}\big(U_\psi\, y^{4}b + V_\psi a\big) = 0,
\end{equation*}
and $\psi_7$ lies in the check rowspace of $\mathrm{BC}(\ell,7)$. The embedding maps this rowspace into
$\operatorname{rowspace}(G_2)$ and $\psi_7$ to $\psi$, so $\psi \in \operatorname{rowspace}(G_2)$.
Both codes are invariant under the ring shift $x$, hence so is $I_2$; with $\psi$, also $x\psi$, $x^{2}\psi$, $x^{3}\psi$
lie in $I_2$.

\emph{Lower bound.} For $5 \nmid \ell$ the bound is $\dim\mathcal{V} = 3\ell$ (\cref{lem:step2-generators}). Let
$5 \mid \ell$. We show that $\psi, x\psi, x^{2}\psi, x^{3}\psi$ are linearly independent and that
$\mathcal{V} \cap \mathcal{R}_x\psi = 0$.

Multiplying by $x$ moves the contents of ring $(\beta, i)$ to ring $(\beta, i+1)$ and keeps the positions, so on ring
$(\beta, i)$ the support $x^{s}\psi$ occupies the entry of the table in column $(i - s) \bmod 5$. Suppose that
\begin{equation*}
c_0\psi + c_1 x\psi + c_2 x^{2}\psi + c_3 x^{3}\psi = 0
\end{equation*}
with $c_0, \dots, c_3 \in \mathbb{F}_2$ not all zero. On a half-$0$ ring with $i \bmod 5 = 2$, the four supports occupy
$\varnothing$, $\{0,3\}$, $\{1,2\}$, $\{0,2\}$. Position $3$ occurs only in $x\psi$, so $c_1 = 0$; then position $1$
occurs only in $x^{2}\psi$, so $c_2 = 0$; then position $0$ occurs only in $x^{3}\psi$, so $c_3 = 0$. This leaves
$c_0 = 1$ and $\psi = 0$, which is false. Hence the four supports are linearly independent. Every element of
$\mathcal{R}_x\psi$ avoids the fresh positions, while every nonzero element of $\mathcal{V}$ occupies one
(\cref{lem:step2-generators}), so $\mathcal{V} \cap \mathcal{R}_x\psi = 0$. Hence
$\dim I_2 \ge 3\ell + 4\,[5 \mid \ell]$.

\emph{Upper bound.} It remains to show $\dim I_2 \le 3\ell + 4\,[5 \mid \ell]$. By \cref{lem:window-center}(ii),
$W_2^{\perp} = I_2 \oplus \Pi$, where $\Pi$ is spanned by the $2\ell$ ring operators, which have disjoint supports, so
$\dim\Pi = 2\ell$. It therefore suffices to show $\dim W_2^{\perp} \le 5\ell + 4\,[5 \mid \ell]$. Every
$z \in W_2^{\perp}$ has the following two properties.

First, $W_2$ contains, on every ring, the weight-$2$ support of any two positions of one class (see after
\cref{lem:step2-syndromes}). Commuting with it means that its overlap with $z$ is even, that is, $z$ takes the same
value at both positions. As this holds for any two positions of one class, on every ring $z$ is constant on each
class of \cref{tab:step2-syndromes}.

Second, as $\operatorname{rowspace}(H_{13}) \subseteq W_2$, $z$ commutes with every check row of $\mathrm{BC}(\ell,13)$.

Now let $\rho \colon W_2^{\perp} \to \mathbb{F}_2^{5\ell}$ be the linear map that reads an element at positions $0$, $7$,
$9$, $10$ of every half-$0$ ring and at position $4$ of every half-$1$ ring, and let $\mathcal{K} := \ker\rho$, the
subspace of elements that vanish at these $5\ell$ positions. By the rank--nullity theorem,
\begin{equation*}
\dim W_2^{\perp} = \dim\ker\rho + \dim\operatorname{im}\rho \le \dim\mathcal{K} + 5\ell,
\end{equation*}
as $\operatorname{im}\rho \subseteq \mathbb{F}_2^{5\ell}$. It remains to show $\dim\mathcal{K} \le 4\,[5 \mid \ell]$.

\emph{The polynomials $\hat a$ and $\hat b$.} Both $a$ and $y^{4}b$ vanish at $y = 1$, so both have the factor $1+y$; to cancel this common factor in the equations below, put
\begin{equation*}
\begin{aligned}
\hat b &:= y^{4}b/(1+y) = x^{-1}(1 + y) + y + y^{2} + y^{3},\\
\hat a &:= a/(1+y) = 1 + y + (1+x)\,y^{2} + x y^{3}.
\end{aligned}
\end{equation*}
They satisfy
\begin{equation*}
\hat a + x\hat b = xy + y^{2} = y(x + y).
\end{equation*}
Also $\hat a(x,x) = 1 + x + x^{2} + x^{3} + x^{4} = \Phi_5$, and $\hat a$ has constant term $1$ and the invertible
leading coefficient $x$.

\emph{The form of $\mathcal{K}$.} We show that every element of $\mathcal{K}$ is $(U, y^{9}V)$ with
$\deg U, \deg V \le 3$, $U(x,0) = 0$, and $U\, y^{4}b = Va$. Let $z = (U, \tilde V) \in \mathcal{K}$. The classes
$\{4,5,10,11\}$, $\{6,9,12\}$, $\{7,8\}$ of half~$0$ contain the positions $10$, $9$, $7$, where $z$ vanishes, so $z$
vanishes on these classes, that is, at positions $4$ to $12$; hence $\deg U \le 3$, and $U(x,0) = 0$ as $z$ vanishes
at position $0$.

On half~$1$, $z$ vanishes on the class $\{4,5\}$; let $\mu_1, \mu_2 \in \mathcal{R}_x$ record the
rings on which $z$ occupies the classes $\{0,3,6\}$ and $\{1,2,7,8\}$, and let $y^{9}V$, $\deg V \le 3$, be the part at
positions $9$ to $12$, which lie in no class. Then
\begin{equation*}
\tilde V = \mu_1(1 + y^{3} + y^{6}) + \mu_2(y + y^{2} + y^{7} + y^{8}) + y^{9}V.
\end{equation*}
As $z$ commutes with every check row of $\mathrm{BC}(\ell,13)$, the Setup gives, with $b = y^{9} \cdot y^{4}b$ at $m = 13$,
\begin{equation*}
y^{9}U\, y^{4}b + \tilde V a = 0.
\end{equation*}
The terms $y^{9}U\, y^{4}b$ and $y^{9}Va$ have exponents $9, \ldots, 16$, that is, $9, \ldots, 12$ and $0, \ldots, 3$
at $m = 13$, so the coefficients of $y^{6}$ and $y^{7}$ come from the class terms alone. With
$a = 1 + xy^{2} + y^{3} + xy^{4}$ they read
\begin{equation*}
\begin{aligned}
y^{6}&:\quad x\mu_2 = 0,\\
y^{7}&:\quad x\mu_1 + \mu_2 = 0.
\end{aligned}
\end{equation*}
As $x$ is invertible, $\mu_2 = 0$ and then $\mu_1 = 0$. So $y^{9}(U\, y^{4}b + Va) = 0$, and multiplying by $y^{4}$, as
$y^{13} = 1$, gives $U\, y^{4}b + Va = 0$ at $m = 13$. Both terms have degree at most $7 < 13$, so this holds as an
equation of polynomials,
\begin{equation*}
U\, y^{4}b = Va.
\end{equation*}

\emph{Bounding the solutions of $U\, y^{4}b = Va$.} We do not solve this equation. Instead we attach to each
$z \in \mathcal{K}$ an element $\lambda \in \mathcal{R}_x$ with $\Phi_5\lambda = 0$, and show that $\lambda$ determines $z$.
As $y^{4}b = (1+y)\hat b$ and $a = (1+y)\hat a$, canceling $1+y$, whose leading coefficient is $1$, gives
\begin{equation*}
U\hat b = V\hat a.
\end{equation*}
Multiplying by $x$ and substituting $x\hat b = \hat a + y(x+y)$ gives the first line below; moving $U\hat a$ to the right
gives the second:
\begin{equation*}
\begin{aligned}
U\hat a + y(x+y)U &= xV\hat a,\\
y(x+y)U &= (U + xV)\hat a.
\end{aligned}
\end{equation*}
Put $P := U + xV$. At $y = 0$ the left side vanishes and $\hat a$ equals $1$, so $P(x,0) = 0$: $y$ divides $P$. The
left side has degree at most $5$, and $\hat a$ has degree $3$ with the invertible leading coefficient $x$, so
$\deg P \le 2$. Hence $P = y(\lambda_0 + \lambda y)$ with $\lambda_0, \lambda \in \mathcal{R}_x$, and canceling $y$,
\begin{equation*}
(x+y)U = (\lambda_0 + \lambda y)\hat a.
\end{equation*}
At $y = 0$ this reads $xU(x,0) = \lambda_0$, so $\lambda_0 = 0$. Setting $y = x$, where $x + y$ vanishes and $\hat a$
equals $\Phi_5$, gives $x\lambda\Phi_5 = 0$, so
\begin{equation*}
\Phi_5\lambda = 0.
\end{equation*}
Moreover $\lambda$ determines $z$: if $z, z' \in \mathcal{K}$ give the same $\lambda$, then $(x+y)(U + U') = 0$, so
$U = U'$ by canceling $x + y$, whose leading coefficient is $1$, and $xV = U + P = U + \lambda y^{2}$ gives $xV = xV'$, so $V = V'$ as $x$ is invertible. So
$z \mapsto \lambda$ is an injective linear map from $\mathcal{K}$ to $\{\lambda \in \mathcal{R}_x : \Phi_5\lambda = 0\}$.

\emph{Counting the $\lambda$.} Reading $\lambda$ as a polynomial of degree less than $\ell$, $\Phi_5\lambda = 0$ means that
$x^{\ell} - 1$ divides $\Phi_5\lambda$. If $5 \nmid \ell$, $x^{\ell} - 1$ is coprime to $\Phi_5$, so $\Phi_5$ is invertible in
$\mathcal{R}_x$, and $\lambda = 0$. If $5 \mid \ell$, canceling $\Phi_5$ shows that $(x^{\ell} - 1)/\Phi_5$, of degree $\ell - 4$, divides $\lambda$;
so $\lambda = h\,(x^{\ell} - 1)/\Phi_5$ with $\deg h < 4$, a space of dimension $4$. So $\dim\mathcal{K} \le 4\,[5 \mid \ell]$,
hence $\dim W_2^{\perp} \le 5\ell + 4\,[5 \mid \ell]$ and $\dim I_2 \le 3\ell + 4\,[5 \mid \ell]$.

\emph{Conclusion.} With the lower bound, $\dim I_2 = 3\ell + 4\,[5 \mid \ell]$. If $5 \nmid \ell$, then
$\mathcal{V} \subseteq I_2$ has the full dimension $3\ell$, so $I_2 = \mathcal{V}$. If $5 \mid \ell$, then
$\mathcal{V} \oplus \mathcal{R}_x\psi \subseteq I_2$ has dimension at least $3\ell + 4$, as $\mathcal{R}_x\psi$ contains
the four independent supports of the lower bound; so $I_2 = \mathcal{V} \oplus \mathcal{R}_x\psi$, and
$\dim\mathcal{R}_x\psi = 4$ with basis $\psi, x\psi, x^{2}\psi, x^{3}\psi$.
\end{proof}

{\renewcommand\therestatedthm{\ref{thm:switch-step2}}\renewcommand\theHrestatedthm{r\ref{thm:switch-step2}}%
\begin{restatedthm}[restated]
Load $\mathrm{BC}(\ell,13)$ as in \cref{thm:switch-noiseless2}, so that the input
stabilizers are the embedded $\mathrm{BC}(\ell,7)$ checks together with
one $ZZ$ row (for the $Z$ type) and one $XX$ row (for the $X$ type) per Bell pair. Then, for the switching distance
defined in \cref{eq:switch-distance},
\begin{itemize}
\item[(i)] $d_{\mathrm{switch}}(\ell) = 3$ for every $\ell \ge 3$ with $5 \nmid \ell$;
\item[(ii)] $d_{\mathrm{switch}}(\ell) = 4$ for every $\ell$ with $5 \mid \ell$, in particular $d_{\mathrm{switch}}(5) = 4$.
\end{itemize}
\end{restatedthm}}

\begin{proof}[Proof of \cref{thm:switch-step2}]
\emph{Lower bound.} Each $v'_k(r)$ lies in $I_2$ (\cref{lem:step2-generators}), so an undetectable $e$ has
$s(e) = \mathbf{0}$. By \cref{lem:step2-syndromes}(ii) and~(iii), if
$\operatorname{wt}(e) \le 2$, then $e = 0$ (no error) or $e$ is a pair of one class on one ring. Such a pair is even on every ring, so it lies in $W_2$ by
\cref{lem:window-center}(iii) and is not harmful. Hence $d_{\mathrm{switch}}(\ell) \ge 3$ for every $\ell \ge 3$, from $\mathcal{V}$ alone.

\emph{(i)} Let $5 \nmid \ell$, so $I_2 = \mathcal{V}$ (\cref{lem:step2-common}). For every $\ell \ge 3$ the triple $\{1,4,6\}$ on a
half-$0$ ring has zero syndrome, its three rows of \cref{tab:step2-syndromes} adding to zero:
\begin{equation*}
110\vert010 \,\oplus\, 101\vert100 \,\oplus\, 011\vert110 = 000\vert000.
\end{equation*}
So it commutes with $I_2$; having odd weight on its ring, it is harmful (\cref{lem:window-center}(iii)), and $d_{\mathrm{switch}} = 3$.

\emph{(ii), no undetectable error of weight $3$.} Let $5 \mid \ell$, so $\ell \ge 5$ and
$I_2 = \mathcal{V} \oplus \mathcal{R}_x \psi$ (\cref{lem:step2-common}). Suppose that an error $e$ of weight $3$ commutes
with $I_2$. We derive a contradiction in three steps, using first $\mathcal{V}$, then $\psi$, then the slice values again.

\emph{The constraints from $\mathcal{V}$.} As $e$ commutes with $\mathcal{V}$, $s(e) = \mathbf{0}$. Every slice value
is nonzero (\cref{lem:step2-syndromes}(ii)), so by \cref{lem:slice} $e$ lies on one interface $i$, the rings $(0,i)$ and
$(1,i{-}1)$, and its slice-$i$ values and its slice-$(i{-}1)$ values each add to zero. The three qubits of $e$ lie in
distinct classes: two qubits of one class lie on one ring and have the same syndrome (\cref{lem:step2-syndromes}(iii)),
so the third would have zero syndrome, against \cref{lem:step2-syndromes}(ii).

\emph{The constraints from $\psi$.} The error $e$ commutes with $\mathcal{R}_x\psi$ exactly when it commutes with
every shift $x^{\omega}\psi$, $\omega \in \mathbb{Z}_\ell$. Put
$t := (i - \omega) \bmod 5$; as $\omega$ runs over $\mathbb{Z}_\ell$ and $5 \mid \ell$, $t$ takes every value modulo $5$. By
\cref{lem:step2-common}, $x^{\omega}\psi$ occupies on ring $(0,i)$ the half-$0$ entry of column $t$ of the table there,
and on ring $(1,i{-}1)$ the half-$1$ entry of column $t - 1$. So on the interface the shifts occupy
\begin{equation*}
\begin{array}{c|cc}
t & \text{ring } (0,i) & \text{ring } (1,i{-}1)\\
\hline
0 & \{1,2\} & \varnothing\\
1 & \{0,3\} & \{9,12\}\\
2 & \varnothing & \{10,11\}\\
3 & \{1,3\} & \{10,12\}\\
4 & \{0,2\} & \{9,11\}
\end{array}
\end{equation*}
These positions are the singleton classes of \cref{tab:step2-syndromes}, and $e$ commutes with every $x^{\omega}\psi$
exactly when every row, the support of the corresponding shift on the interface, contains an even number of its qubits. The rows
$t = 0, 1, 2$ together contain each singleton position exactly once, so $e$ has an even number of singleton-class
qubits, $0$ or $2$. Two such qubits must lie in the same rows, as every row contains both or neither of them; this happens only for half-$0$ position $0$ with
half-$1$ position $9$, both in rows $1$ and $4$, and for $3$ with $12$, both in rows $1$ and $3$. So $e$ consists either
(a) of three larger-class qubits, or (b) of the pair $0, 9$ or the pair $3, 12$ and one larger-class qubit.

\emph{Excluding the remaining cases.} Write the values of a qubit on the slices $i$ and $i - 1$ as a $6$-bit string;
for half~$0$ it is the entry of \cref{tab:step2-syndromes}, for half~$1$ the two groups of that entry swapped. For the
classes that remain,
\begin{equation*}
\begin{array}{ll|ll}
\text{half } 0 & & \text{half } 1 &\\
\hline
\{4,5,10,11\} & 101\vert100 & \{0,3,6\} & 110\vert011\\
\{6,9,12\} & 011\vert110 & \{1,2,7,8\} & 010\vert101\\
\{7,8\} & 101\vert010 & \{4,5\} & 100\vert101\\
\{0\} & 010\vert010 & \{9\} & 001\vert011\\
\{3\} & 011\vert111 & \{12\} & 100\vert100
\end{array}
\end{equation*}
By the constraints from $\mathcal{V}$, the strings of the three qubits of $e$ add to zero. In case (b) the string of the
third qubit must equal the sum for the pair, $011\vert001$ for $0, 9$ and $111\vert011$ for $3, 12$, and no larger class
has either.

In case (a), the first halves of the three strings add to zero. They are distinct: if two of them were equal, these two
would add to $000$, so the third would be $000$, which is the first half of no class in the table. Among the first
halves $101$, $011$, $110$, $010$, $100$ of the larger classes, the only three distinct ones that add to zero are
$101 \oplus 011 \oplus 110$ and $110 \oplus 010 \oplus 100$. The second halves then add to
\begin{align*}
100 \oplus 110 \oplus 011 &= 001,\\
010 \oplus 110 \oplus 011 &= 111,\\
011 \oplus 101 \oplus 101 &= 011,
\end{align*}
the first two lines for the two half-$0$ classes with first half $101$; none is zero. So no case remains, every error
of weight $3$ is detected, and with the lower bound, $d_{\mathrm{switch}} \ge 4$.

\emph{(ii), upper bound.} Take the error
\begin{equation*}
e_4 = \{(0,1,0), (0,1,7), (0,2,2), (1,1,11)\}.
\end{equation*}
It lies on the rings $(0,1)$, $(0,2)$, $(1,1)$, which meet the slices $0$, $1$, $2$, and its syndrome vanishes slice by
slice:
\begin{align*}
\text{slice } 0&:\ s_{-1}(0,0) \oplus s_{-1}(0,7) = 010 \oplus 010,\\
\text{slice } 1&:\ s_0(0,0) \oplus s_0(0,7) \oplus s_{-1}(0,2) \oplus s_0(1,11)\\
&\phantom{:}\ = 010 \oplus 101 \oplus 001 \oplus 110,\\
\text{slice } 2&:\ s_0(0,2) \oplus s_{+1}(1,11) = 100 \oplus 100.
\end{align*}
Against $x^{\omega}\psi$, put $t := (1 - \omega) \bmod 5$. By the table of shifts above, the qubit $(0,1,0)$, on
interface $1$, lies in the support of $x^{\omega}\psi$ exactly when $t \in \{1,4\}$. The qubits $(0,2,2)$ and $(1,1,11)$ lie on
interface $2$, where the row is $t + 1$; they lie in rows $\{0,4\}$ and $\{2,4\}$, that is, exactly when $t \in \{3,4\}$ and
$t \in \{1,3\}$. The qubit $(0,1,7)$, of a larger class, never does. So the overlap is $0$, $2$, $0$, $2$, $2$ for $t = 0, \ldots, 4$, and $e_4$ commutes with $I_2$. Its
single qubit on ring $(0,2)$ makes it odd on that ring, so it is harmful (\cref{lem:window-center}(iii)), and
$d_{\mathrm{switch}} = 4$.
\end{proof}

\subsection{Bell-pair faults and choice of embedding}
\label[appendix]{app:applicability}

\textbf{Applicability.} \Cref{thm:switch-step2} concerns Pauli errors on the loaded state,
Bell-pair qubits included. A Bell pair is prepared by a Clifford circuit acting on the pair alone ($X$- and $Z$-basis
resets and a CX), so a single Pauli fault anywhere in it, including the attached noise channels, propagates to a Pauli
operator $E_1 \otimes E_2$ on the prepared state $\ket{\Phi^+} \propto \ket{00} + \ket{11}$. Multiplying by the pair
stabilizer $E_2 \otimes E_2$ ($XX$, $ZZ$, or $YY$ up to sign, or the identity) turns it into $(E_1 E_2) \otimes \mathbf{1}$
up to a phase, an error of weight at most one. The pair stabilizers $XX$ and $ZZ$ are rows of $G_2$, hence window
elements, and multiplying by a window element changes neither detectability ($I_2$ is central) nor harmfulness, so
such faults are covered by $d_{\mathrm{switch}} \ge 3$.

\textbf{Choice of embedding.} The embedding and Bell pairing of \cref{fig:switch-loading}(b) come from an exhaustive search at $\ell = 3$
over the embeddings $j' \mapsto \pm j' + C_\beta$ (sign chosen per half, $C_0 = 0$) into
$\mathrm{BC}(\ell,13)$, with the fresh positions of each half paired in any way, the same on every
ring; it is the only one with $d_{\mathrm{switch}} \ge 3$.

\section{Magic checks on BC codes}
\applabel{app:bc-check}
This appendix proves the statements of \cref{subsec:bc-check} on the global double check of the gigaquop route, on
$\mathrm{BC}(5,7)$ with $\ket{T}$ on every ring. \Cref{lem:bc-check-product,lem:bc-ideal-check} hold on every
$\mathrm{BC}(\ell,7)$, and the fault analysis of \cref{app:bc-check-sources,app:bc-check-circuit} is for $\ell=5$.
\Cref{cor:bc-check-y} carries the code-level statements over to $\ket{Y}$ blocks (\cref{app:s-resource}), checked by
$Y^{\otimes n}=\prod_{\beta,i}\bar Y_{\beta i}$ in place of $\mathcal{A}$; the circuit-level enumeration of
\cref{app:bc-check-circuit} is for $\ket{T}$ blocks.

\subsection{Transversal check operator}
\label[appendix]{app:bc-check-op}
\textbf{Conventions.} One has $SXS^{\dagger} = Y$,
$H_{X,-Y} = e^{-\mathrm{i}\pi/4}XS$ and $H_{X,+Y} = e^{\mathrm{i}\pi/4}XS^{\dagger}$, and $\ket{T}$ is the
$+1$ eigenstate of $H_{X,+Y}$.

{\renewcommand\therestatedlem{\ref{lem:bc-check-product}}\renewcommand\theHrestatedlem{r\ref{lem:bc-check-product}}%
\begin{restatedlem}[restated]
On the code space of $\mathrm{BC}(\ell,7)$, exactly and with no residual phase,
\begin{equation*}
\mathcal A = H_{X,-Y}^{\otimes n} = \prod_{\beta,i}\bar H_{X,+Y};
\end{equation*}
in particular, $\ket T^{\otimes2\ell}$ is its $+1$ eigenstate.
\end{restatedlem}}

\begin{proof}[Proof of \cref{lem:bc-check-product}]
Every check row has weight $8$, and two elements $u, v$ of $M_\ell$ (Notation) overlap evenly ($X(u)$ and $Z(v)$ commute), so
$\operatorname{wt}(u \oplus v) = \operatorname{wt}u + \operatorname{wt}v - 2\operatorname{wt}(u \cap v)$ keeps weights
divisible by $4$; hence $\operatorname{wt}c \equiv 0 \pmod 4$ for every $c \in M_\ell$.

The code state $\ket{0} = |M_\ell|^{-1/2}\sum_{c\in M_\ell}\ket{c}$ has $\bar Z_{\beta i} = +1$ on every ring
(\cref{eq:nl-even}), and as $\operatorname{wt}c \equiv 0 \pmod 4$,
\begin{equation*}
S^{\otimes n}\ket{0} = |M_\ell|^{-1/2}\sum_{c\in M_\ell}\mathrm{i}^{\operatorname{wt}c}\ket{c} = \ket{0}.
\end{equation*}
The states $\ket{x} = \prod_{\beta,i}\bar X_{\beta i}^{x_{\beta i}}\ket{0}$, $x \in \mathbb{F}_2^{2\ell}$, have distinct
eigenvalues of the $\bar Z_{\beta i}$, so they form a basis of the code space, of dimension $2^{2\ell}$. As
$SXS^{\dagger} = Y$, conjugation by $S^{\otimes n}$ sends each $\bar X_{\beta i}$ to
$Y^{\otimes 7} = -\bar Y_{\beta i} = -\mathrm{i}\bar X_{\beta i}\bar Z_{\beta i}$ (Notation), so
\begin{equation*}
S^{\otimes n}\ket{x} = \prod_{\beta,i}\bigl(-\mathrm{i}\bar X_{\beta i}\bar Z_{\beta i}\bigr)^{x_{\beta i}}\ket{0}
= (-\mathrm{i})^{\operatorname{wt}x}\ket{x}.
\end{equation*}
This is the action of $\prod_{\beta,i}\bar S^{\dagger}_{\beta i}$, with $\bar S^{\dagger}_{\beta i}$ the gate $S^{\dagger}$ on
the logical qubit of ring $(\beta,i)$; gates on these logical qubits carry a bar.

As the rings partition the qubits, $X^{\otimes n} = \prod_{\beta,i}\bar X_{\beta i}$. Using the Conventions
and $e^{-\mathrm{i}n\pi/4} = (e^{\mathrm{i}\pi/4})^{2\ell}$ for $n = 14\ell$,
\begin{align*}
H_{X,-Y}^{\otimes n} &= e^{-\mathrm{i}n\pi/4} X^{\otimes n} S^{\otimes n}\\
&= \prod_{\beta,i} \bigl( e^{\mathrm{i}\pi/4}\, \bar X_{\beta i}\, \bar S^{\dagger}_{\beta i} \bigr)
= \prod_{\beta,i}\bar H_{X,+Y},
\end{align*}
and each factor fixes $\ket{T}$ on its ring.
\end{proof}

\subsection{Acceptance criterion}
\label[appendix]{app:bc-check-accept}
{\renewcommand\therestatedlem{\ref{lem:bc-ideal-check}}\renewcommand\theHrestatedlem{r\ref{lem:bc-ideal-check}}%
\begin{restatedlem}[restated]
Let a logical Pauli $\bigotimes_s P_s$, with $s=(\beta,i)$ running over the $2\ell$ rings, act on $\ket T^{\otimes2\ell}$ in
$\mathrm{BC}(\ell,7)$; let $J=\{s:P_s\ne \mathbf{1}\}$ be the affected rings, and $\ket{T^\perp}$ the $-1$ eigenstate of
$\bar H_{X,+Y}$ on a ring. Then $P_s\ket{T}$ is $\ket{T^\perp}$ for $P_s=\bar Z$ and an equal-weight superposition of
$\ket{T}$ and $\ket{T^\perp}$ for $\bar X$, $\bar Y$, and an ideal measurement of $\mathcal A$, kept on $+1$, keeps
exactly the components with an even number of rings in $\ket{T^\perp}$. Hence:
\begin{itemize}
\item[(i)] For $|J|\le1$, it either rejects the state or returns the target state.
\item[(ii)] For $|J|\ge2$, if every affected ring carries $\bar Z$, the state is rejected for odd $|J|$ and accepted,
wrong, for even $|J|$; otherwise a wrong component is accepted with nonzero probability.
\end{itemize}
\end{restatedlem}}
\begin{proof}[Proof of \cref{lem:bc-ideal-check}]
Fix one ring, where $\bar H_{X,+Y} = (\bar X+\bar Y)/\sqrt2$ and $\ket{T}$ has
$\langle\bar X\rangle = \langle\bar Y\rangle = 1/\sqrt2$. As $\bar Z$ anticommutes with $\bar X$ and $\bar Y$,
$\bar Z\ket{T}$ is the $-1$ eigenstate $\ket{T^\perp}$. Conjugation by $\bar X$ or $\bar Y$ flips the sign of the other
Pauli and sends $\bar H_{X,+Y}$ to $\pm(\bar X-\bar Y)/\sqrt2$, whose expectation in $\ket{T}$ is $0$; so $\bar X\ket{T}$
and $\bar Y\ket{T}$ have weight $1/2$ on each eigenstate.

Expand $\bigl(\bigotimes_s P_s\bigr)\ket{T}^{\otimes2\ell}$ ring by ring: rings outside $J$ stay in $\ket{T}$, the $z$
rings carrying $\bar Z$ are in $\ket{T^\perp}$, and rings carrying $\bar X$ or $\bar Y$ contribute both states. By
\cref{lem:bc-check-product}, a component with $k$ rings in $\ket{T^\perp}$ has $\mathcal{A}$-eigenvalue $(-1)^k$, so
the check keeps exactly the components with even $k$. Here $k$ takes every value from $z$ to $|J|$, and a component is
wrong exactly when $k \ge 1$.

(i) For $|J| \le 1$, $k$ is $0$ or $1$: the $k = 0$ component is the target and $k = 1$ is rejected.

(ii) For $|J| \ge 2$, if $z = |J|$, then $k = |J|$ for every component, so the state is rejected for odd $|J|$ and kept
entire, and wrong, for even $|J|$. Otherwise $k$ takes both values $|J|-1$ and $|J|$; one of them is even and at least
$|J|-1 \ge 1$, so that component is wrong, has nonzero amplitude, and is kept.

\end{proof}

On the gigaquop route every ring is injected before the check: a ring left in $\ket{+}$ is a superposition of the two
eigenstates of the ring factor of the check, $\bar H_{X,+Y}$, or $\bar Y$ for a $\ket{Y}$ block (\cref{cor:bc-check-y}),
so the check would reject even an error-free block with a probability of order one.

\subsection{Error sources before the check}
\label[appendix]{app:bc-check-sources}
Two error sources can reach the check: data errors in the first switching window (\cref{app:window}) and wrong Stage-1 inputs.
Undetectable by the first switch means commuting with the common stabilizer $I_1 = \operatorname{rowspace}(G_1) \cap \operatorname{rowspace}(H_7)$, with $G_1$ the loaded Steane generators and $H_7$ the new checks (\cref{app:window}): for
$E=X(u)Z(v)$ that passes the first-layer detectors, $u$ and $v$ lie in $I_1^{\perp}=W_1\oplus\Pi$ (\cref{lem:window-center}(iii)), where $W_1 = \operatorname{rowspace}(G_1) + \operatorname{rowspace}(H_7)$.
Their components in $\Pi$ give the logical $X$ and $Z$ actions on the output rings.
The component in $W_1$ is the gauge freedom of the switch: a product of an input Steane
stabilizer and a measured BC check. The input stabilizer acts trivially, and the measured check
contributes only its known outcome sign, so neither changes the output logical state.

\begin{figure}[t]
\includegraphics[width=\columnwidth]{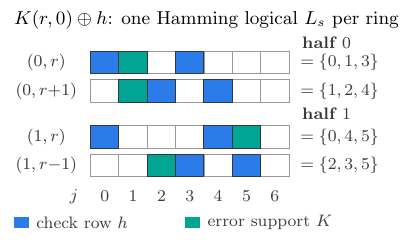}
\caption{The weight-four errors of \cref{eq:bc-blind-family} at $j_0=0$. The support $K(r,0)$ (teal) has one
qubit on each of the four rings met by the check row $h=\mathrm{row}_7(r,0)$ (blue). On each ring, $K\oplus h$ is
a Hamming triple $L_s$ (tagged right), a weight-$3$ Steane logical, so $Z(K)Z(h)$ acts as $\prod_s\bar Z_s$: the same
logical error on all four rings, and likewise for uniform $X$ or $Y$. Ring labels left, position indices $j$ below.}
\label{fig:blind-witness}
\end{figure}

\textbf{Weight-four errors.} A check row $h=\mathrm{row}_7(r,j_0)$ meets four rings in two qubits each,
and on each such ring $s$ exactly one Hamming triple $L_s=\{t,t+1,t+3\}$, with $t\in\{0,\dots,6\}$ and positions modulo $7$,
contains both. Taking the third point of each triple gives a support with one qubit on each ring,
\begin{equation}
\begin{split}
K(r,j_0)=\{&(0,r,j_0+1),(0,r+1,j_0+1),\\
          &(1,r-1,j_0+2),(1,r,j_0+5)\},
\end{split}
\label{eq:bc-blind-family}
\end{equation}
with ring indices modulo $5$; \cref{fig:blind-witness} shows the case $j_0=0$.
By construction $K\oplus h=\bigoplus_s L_s$. Each $L_s$ is a Steane logical on its ring: its complement is a
weight-$4$ Steane stabilizer, so $Z(L_s)$ is the ring operator $\bar Z_s$ times a stabilizer. As $Z(h)$ is a measured
check, $Z(K)$ thus acts, up to the switch gauge, as $\prod_s\bar Z_s$, the same logical error on four logical qubits at
once; uniform $X$ and $Y$ on $K$ likewise act as $\prod_s\bar X_s$ and $\prod_s\bar Y_s$, up to a phase.

Four single-qubit faults, one on each of these rings, can produce $Z(K)$: idling or CX faults on the data qubits during
the switching round, before the checks that would detect them are measured. By the identity above, $Z(K)$ passes the
first-layer detectors and acts as $\bar Z$ on four rings, an even number, so the ideal check accepts it
(\cref{lem:bc-ideal-check}(ii)) and four faults leave a wrong state, with probability of order $p^4$. This does not
conflict with the distance $6$ of $\mathrm{BC}(5,7)$: $Z(K)$ fails to commute with some $\mathrm{BC}(5,7)$ checks, so
it is not a logical operator of that code, and acts as one only through the gauge identity above.

\textbf{Wrong Stage-1 inputs.} Independently cultivated input blocks have wrong-state
probability $p_{\mathrm{init}} = O(p^3)$ each (\cref{subsec:cultivation}). In the
code-level counting model, the cost of an event is the exponent of $p$ in its probability: a block entering in $\ket{T^\perp}$ costs $3$ and a first-window data error costs its weight.
One wrong input alone is rejected by the ideal check. Data errors added to it pass the first-layer detectors only at
weight at least $3$ (\cref{lem:step1-syndromes}(iii)), and a second wrong input costs $3$ more, so against the ideal check a
wrong component involving a wrong input costs at least $6$. Against the noisy global double check, the single-ring $\bar Z$ left by
one wrong input escapes detection only through $\nu=2$
further faults (\cref{eq:magic-cascade,app:double-check}), with probability $O(p^{2})$; the wrong-input channel thus enters at order $p_{\mathrm{init}}\,p^{2} = O(p^{5})$, at
cost $3 + 2 = 5$, and is counted at circuit level as the leading term of $\Delta_{\bar Z}$, the infidelity contributed by wrong inputs (\cref{app:bc-check-circuit}).

{\renewcommand\therestatedprop{\ref{prop:bc-check-distance}}\renewcommand\theHrestatedprop{r\ref{prop:bc-check-distance}}%
\begin{restatedprop}[restated]
Count one fault per single-qubit data error and three per wrong Stage-1 input block, three being the magic distance
$d_{\mathrm{magic}} = 3$ of Stage~1 (\cref{subsec:cultivation}).
In the first switch to $\mathrm{BC}(5,7)$, every wrong component of cost $3$ acts on a single ring, so an ideal check
removes it (\cref{lem:bc-ideal-check}(i)): a first-window error that passes the first-layer detectors needs at least
three faults, and with three it lies on one ring, while a wrong Stage-1 input is a single-ring $\bar Z$.
The lightest first-window error that survives the check has weight $4$: one fault on each of
the four rings met by one BC check (\cref{app:bc-check-sources}).
Hence the global double check raises the code-level magic distance from $3$ to $4$.
\end{restatedprop}}

\begin{proof}[Proof of \cref{prop:bc-check-distance}]
\emph{Three faults.} The ideal check removes every wrong component that acts on a single ring
(\cref{lem:bc-ideal-check}(i)). Let $E=X(u)Z(v)$ be a nonzero first-window error that passes the first-layer
detectors. Each nonzero part, $u$ or $v$, passes on its own, so by \cref{lem:step1-syndromes}(iii) it has weight at
least $3$, with equality exactly for a Hamming triple on a single ring.
As $\operatorname{wt}E \ge \max(\operatorname{wt}u, \operatorname{wt}v)$, fewer than three faults leave no such error,
and with three faults every nonzero part is a triple on the three qubits of $E$, so $E$ acts on a single ring. A wrong Stage-1 input already costs $3$, so it comes with no
further fault and leaves a single-ring $\bar Z$ (wrong Stage-1 inputs, above). This is the first claim.

\emph{Minimum weight.} By the first claim, a first-window error that leaves a wrong component after the check has weight
at least $4$. The family $K(r,j_0)$ attains $4$: it passes the first-layer detectors and $Z(K)$ acts as $\bar Z$ on four
rings, an even number, so the check accepts it and the state stays wrong.

\emph{Magic distance.} Before the check, one wrong Stage-1 input, of cost $3$, already leaves a wrong state, which is
the starting value $3$. Four channels contribute after the check. The single-ring wrong components of cost $3$ leak through the double
check only with $\nu=2$ further faults, as stipulated in \cref{eq:magic-cascade}, at cost $5$; two wrong Stage-1
inputs flip two rings, an even number, and pass even the ideal check (\cref{lem:bc-ideal-check}(ii)), at cost
$2\cdot3=6$; a logical error of $\mathrm{BC}(5,7)$ itself needs at least $d=6$ faults; and the family above costs $4$. So
\begin{equation*}
d_{\mathrm{magic}}=\min(5,6,6,4)=4.
\end{equation*}
The count covers data faults and this stipulated check-leakage channel;
faults inside the check circuit are enumerated in \cref{app:bc-check-circuit}.
\end{proof}

\begin{corollary}[Check of $\ket{Y}$ blocks]
\label{cor:bc-check-y}
On the code space of $\mathrm{BC}(\ell,7)$, $Y^{\otimes n}=\prod_{\beta,i}\bar Y_{\beta i}$, with $\ket{Y}^{\otimes2\ell}$ as
its $+1$ eigenstate. A logical Pauli acting on $\ket{Y}^{\otimes2\ell}$ passes an ideal measurement of $Y^{\otimes n}$
exactly when an even number of rings carry $\bar X$ or $\bar Z$, and leaves the target exactly when none does. Hence
\cref{lem:bc-ideal-check}(i) and \cref{prop:bc-check-distance} hold for $\ket{Y}$ blocks: after the global double
check, they also have code-level magic distance $4$.
\end{corollary}

\begin{proof}
On each ring the transversal $Y$ is $-\bar Y_{\beta i}$ (Notation), and the $2\ell$ signs cancel. On one ring, $\bar Y$
fixes $\ket{Y}$, while $\bar X$ and $\bar Z$ anticommute with $\bar Y$ and map $\ket{Y}$ to the $-1$ eigenstate; so the
state is an eigenstate of $Y^{\otimes n}$ with eigenvalue $(-1)^{|J'|}$, with $J'$ the rings carrying $\bar X$ or
$\bar Z$, and equals the target exactly when $J'=\emptyset$. For a single affected ring this is part (i).
\Cref{prop:bc-check-distance} uses the check only through part (i) and the family $K(r,j_0)$: $X(K)$ and $Z(K)$ flip
four rings and pass, while $Y(K)$ acts as $\bar Y$ on four rings and is harmless, so the minimum weight stays $4$.
\end{proof}

\subsection{Circuit-level enumeration}
\label[appendix]{app:bc-check-circuit}
We enumerate the faults of the gigaquop circuit: the first switching round to $\mathrm{BC}(5,7)$, the global double check of
\cref{app:double-check}, and two rounds of $\mathrm{BC}(5,13)$, with exact $T$ gates \cite{Wang_2026_magna}, the noise
of \cref{app:noise} at $p = 10^{-3}$, and hard postselection on all detectors. A combination of faults is malignant if it
passes all detectors and leaves a wrong state. Restricted to the faults of the check segment, no combination of up to
three faults is malignant, so the check segment alone has fault distance at least $4$. In the whole circuit no
combination of one or two faults is malignant, and the $70$ malignant combinations of three faults all lie in the
switching round, as described in \cref{subsec:bc-check}.

\textbf{Origin of the three-fault combinations.} Each of the $70$ combinations consists of $YY$ faults after the second
CX layer of the switching round on three checks $\mathrm{row}_7(r,j)$ of one Pauli type, which share a slice $r$ and
whose positions form a triple $j\in\{k,k+1,k+3\}$ modulo $7$. Each fault is a hook equivalent to a weight-$2$ data
error, an $X$ on one ring and a $Z$ on another, on the qubits of the first two CX layers of the check (\cref{app:syndrome-circuit}). For all three checks these lie on the same two rings, at position $j$ plus a fixed offset, so the three $X$ parts form a Hamming triple on one ring $s$, a translate of $\{0,1,3\}$ (\cref{lem:step1-syndromes}(iii)), and the three $Z$ parts form one on another ring $s'$. Together the three form $\bar X_s\bar Z_{s'}$ on two rings $s \neq s'$, which the
check accepts with probability $1/2$, always leaving a wrong state (\cref{lem:bc-ideal-check}(ii)).

\textbf{Flagged alternative and choice.} Any two triples $\{k,k+1,k+3\}$ intersect, so flagging the ancillas of the
$30$ checks at positions $j\in\{0,1,3\}$ of every slice ($15$ of $X$ type and $15$ of $Z$ type) catches all $70$
combinations. With two extra CX layers in the switching round, and with the flags placed on $\mathrm{BC}(5,13)$
ancillas that are idle at that time, the enumeration of up to three faults then finds no malignant combination, and the
circuit-level magic distance reaches its code-level value $4$.
The extra flag detections, however, lower the fraction of
shots that pass the hard postselection of the first three rounds of the gigaquop route (\cref{fig:pipeline}(a)) from $5.5\times10^{-2}$ to $3.8\times10^{-2}$, a
loss of $31\%$ of the accepted blocks on top of the two extra layers, while the term they remove, the infidelity $\Delta_3$ added by these three-fault combinations, is only
$9.8\times10^{-12}$, small against the other leading terms below. We therefore keep the unflagged first
switch and accept this term: the circuit-level magic distance of $3$ is a trade-off between overhead, retention and a
small $p^{3}$ term, not a limit of the construction.

\textbf{Leading-order infidelity.} To leading order, each malignant combination adds its probability, divided by the
acceptance, to the infidelity of an accepted block. The $70$ three-fault combinations of the switching round add
$\Delta_3 = 9.8\times10^{-12}$, and the four-fault combinations add $\Delta_4 = 1.7\times10^{-10}$. A wrong Stage-1
input, a $\bar Z$ on one ring with probability $p_{\mathrm{init}}$, is rejected by the ideal check
(\cref{lem:bc-ideal-check}(i)), and no single further fault lets it pass. With two, three and four further faults it adds
$4.7\times10^{-10}$, $5.7\times10^{-11}$ and $3.8\times10^{-12}$, for $\Delta_{\bar Z} = 5.3\times10^{-10}$ in total;
the four-fault term is computed on one ring and multiplied by the ten rings. The two further faults need not lie in the
check. The leading pairs are two $Z$ errors on the same data qubit, one in the last CX layers of the $\mathrm{BC}(5,7)$
round before the check and one in the last step of the check: they cancel on the data but flip the outcome of each
cat state (\cref{app:double-check}) once, which undoes the flip caused by the $\bar Z$. The sum
$\Delta_3 + \Delta_4 + \Delta_{\bar Z} = 7.1\times10^{-10}$ is a leading-order estimate under hard
postselection; it omits combinations of more faults and wrong inputs on several rings, as we expect their logical error
rates to lie far below the $10^{-10}$ scale of the leading terms.

\section{Error models, circuits and statistics}
\applabel{app:simulation}

\subsection{Error model}
\label[appendix]{app:noise}
\textbf{Main error model.} All simulated circuits, of all three stages, use the uniform depolarizing
circuit noise model of Ref.~\cite{Gidney_2024_magic} with rate $p$. Operations are scheduled in time
steps, with at most one operation per qubit and step.
\begin{itemize}
\item[(i)] \emph{Reset.} A reset to $\ket{0}$ is followed by an $X$ error, and a reset to $\ket{+}$ by a $Z$
error, each with probability $p$.
\item[(ii)] \emph{CX.} Each CX gate is followed by two-qubit depolarizing noise of probability $p$ on its two qubits.
\item[(iii)] \emph{Single-qubit gates.} Each single-qubit gate is followed by single-qubit depolarizing noise of
probability $p$.
\item[(iv)] \emph{Measurement.} A $Z$ measurement is preceded by an $X$ error and an $X$ measurement by a $Z$
error, each with probability $p$; the measurement itself is ideal.
\item[(v)] \emph{Idling.} A qubit that has been prepared, has not yet been measured, and has no operation in a
time step suffers single-qubit depolarizing noise of probability $p$ in that step. A qubit that is not yet prepared or
already measured carries no noise.
\end{itemize}

\textbf{Other settings.} A measurement and a later reset of the same qubit are separate operations in different steps. A Bell pair is prepared by
resetting one qubit to $\ket{+}$ and the other to $\ket{0}$, followed by a CX, and carries only their noise. The reference qubits, the ideal encoding of the input
blocks, and the final round and readout carry no noise.

Each input block of Stage~2 is encoded ideally and then receives a logical $\bar{Z}$ error with probability
$p_{\mathrm{init}}$, 
the kept-state error rate of Stage~1 (\cref{subsec:sim-stage1}). A $\bar{Z}$ is the conservative choice: among the logical Pauli errors on $\ket{T}$ it carries the largest infidelity weight, $1$ against $\tfrac12$ for $\bar{X}$ and $\bar{Y}$ (\cref{app:statistics}).
We assume that kept Steane
blocks are available on demand, and insert one idle step, with the idling noise above, before their first CX.
This step accounts for both extraction and the residual physical errors from Stage~1, as the real protocol has
no noiseless measurement at the end of Stage~1. A magic-state factory of fixed size would also have to choose the number and timing of its
Stage-1 factories so as to limit the idling of kept blocks while a batch is gathered.

\subsection{Statistics}
\label[appendix]{app:statistics}

\textbf{Cultivation attempts.} The cost $A_T$ of a route is the mean number of cultivation attempts per
delivered magic state. Cultivation keeps a Steane block with probability $\eta$ (\cref{subsec:sim-stage1}),
so a batch of $2\ell$ kept blocks costs $2\ell/\eta$ attempts on average.
The switched shot is retained with probability $\kappa$,
independently of the cultivation attempts, and a rejected shot discards the whole batch, whose $2\ell$
states already share one host block. A retained shot thus costs on average $2\ell/(\eta\kappa)$ attempts and
delivers $2\ell$ magic states, so that
\[
  A_T = \frac{1}{\eta\,\kappa} ,
\]
with $A_T = 1/\eta$ for Stage~1 alone.

\textbf{Block error rate.} 
The primary logical error rate is the block error rate
$P_{\mathrm{block}}$, the fraction of retained shots in which any of the $4\ell$ correlators
$\bar X_{\beta i} X^{\mathrm{ref}}_{\beta i}$ and $\bar Z_{\beta i} Z^{\mathrm{ref}}_{\beta i}$
(\cref{app:soft-screening}) is flipped, without weighting.
The soft-output cutoff $\tau$ is swept and the plotted points are chosen on
this rate (\cref{fig:route-cost}); the operating points are set in \cref{subsec:sim-megaquop,subsec:sim-gigaquop}. The error rates below are read off at the same $\tau$ from the
same shots.

\textbf{Per-$T$-state error rate.} Each of the $2\ell$ rings of a retained shot is read through its two
correlators, which give its logical Pauli error: $\bar Z$ flips only $\bar X_{\beta i} X^{\mathrm{ref}}_{\beta i}$,
$\bar X$ only $\bar Z_{\beta i} Z^{\mathrm{ref}}_{\beta i}$ and $\bar Y$ both. The fidelity of $\ket{T}$ is $0$
under $\bar Z$ and $\tfrac12$ under $\bar X$ or $\bar Y$ (\cref{lem:bc-ideal-check}), so, with logical Pauli probabilities averaged over the rings of accepted blocks,
\[
  \varepsilon_T = p_{\bar Z} + \tfrac12\,(p_{\bar X} + p_{\bar Y}) .
\]
With $w_{\beta i} \in \{0, \tfrac12, 1\}$ the weight of the logical error on ring $(\beta,i)$ ($0$ if it has none),
the error rate quoted per magic state is the mean over the rings,
$\varepsilon_T = \mathbb{E}\bigl[\sum_{\beta,i} w_{\beta i}\bigr]/2\ell$. It is not $P_{\mathrm{block}}/2\ell$: one logical
fault can flip several rings of a block together, so the rings are correlated and $P_{\mathrm{block}}/2\ell$
would underestimate the error of a single state.

\textbf{Intervals.} Confidence intervals are Wilson score intervals at $95\%$. For $\varepsilon_T$, the sum of
$\sum_{\beta,i} w_{\beta i}/2\ell$ over the retained shots enters in place of the number of failures; as this
per-shot value lies between $0$ and $1$, the interval is slightly conservative.

\subsection{Space-time volume and comparison with other schemes}
\begin{figure*}[t]
\includegraphics[width=\textwidth]{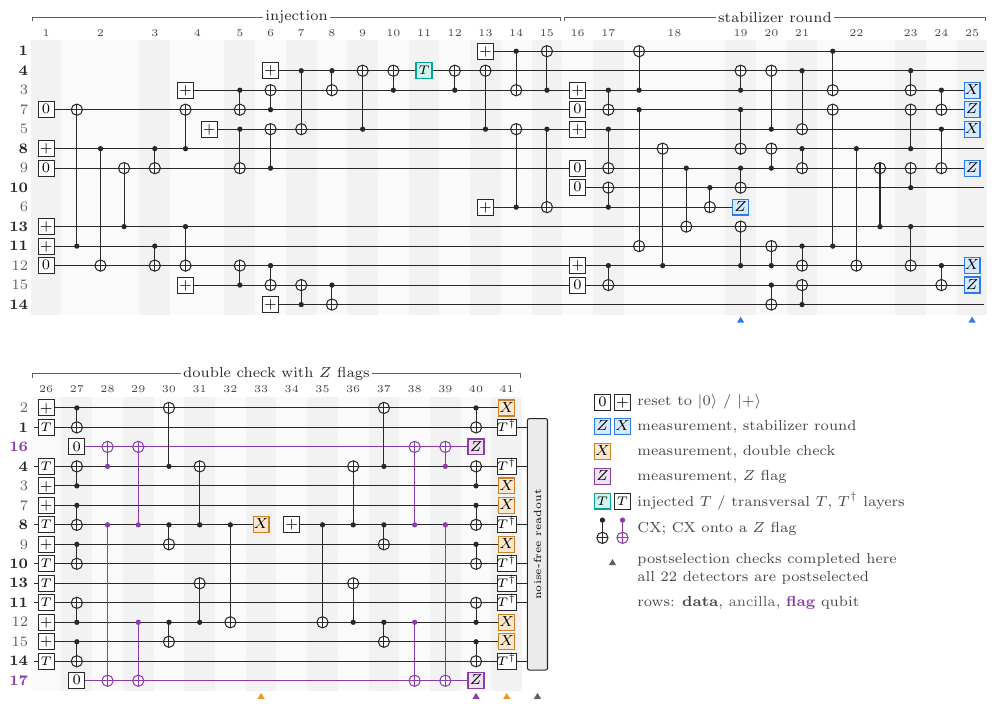}
\caption{Stage-1 circuit on the Steane code: injection (steps 1--15), a stabilizer round (steps 16--25), and the
double check with $Z$ flags (steps 26--41), followed by a noise-free readout. Time runs to the right; a wire is drawn
between a reset and the following measurement. Data qubits are in bold, ancillas in gray, the two flag qubits in purple (CX
onto a flag in purple). Triangles mark the steps at which postselection checks are completed; all $22$ detectors
are postselected. The $T$ and $T^{\dagger}$ gates are drawn as the complex conjugate of the sampled circuit, so that they
match $\mathcal{A} = H_{X,-Y}^{\otimes 7} = T^{\dagger}XT$ and the target state $T\ket{+}$.}
\label{fig:stage1-circuit}
\end{figure*}

\label[appendix]{app:cost}
\textbf{Space-time volume.} We follow the convention of Ref.~\cite{Gidney_2024_magic}, also used by
Refs.~\cite{Chen_2025_rp2,Claes_2025_surface}. A protocol segment is divided into rounds
$\rho = 1, 2, \dots$, a round being a cycle of circuit layers bounded by reset and measurement layers. Rounds,
rather than gate layers, are the unit because the reset and measurement layers last substantially longer than the
unitary layers \cite{Gidney_2024_magic}. Rounds and their qubits are counted as follows.
\begin{itemize}
\item[(i)] Each measurement, of the stabilizers or of a magic check, closes one round. The Stage-1 double check
(\cref{fig:stage1-circuit}) measures its pivot twice and therefore counts as two rounds.
\item[(ii)] The injection, the unitary circuit that encodes the injected state before the first stabilizer
measurement (steps~1--15 of \cref{fig:stage1-circuit} in Stage~1), ends without a measurement but counts as a
round of its own, as in Fig.~15 of Ref.~\cite{Gidney_2024_magic}.
\item[(iii)] The noise-free final round and readout that end a simulated circuit are not counted, as in
Ref.~\cite{Gidney_2024_magic}: they only score the delivered state, which in operation is consumed instead.
\item[(iv)] Round $\rho$ occupies $N_{\mathrm{q}}(\rho)$ qubits, data and ancilla. A qubit counts from its reset to
its measurement, as in Ref.~\cite{Chen_2025_rp2}, so a measured qubit no longer counts unless it is reset again; a
reset belongs to the round in which the qubit is first used, as in Refs.~\cite{Gidney_2024_magic,Chen_2025_rp2}.
\end{itemize}
Round $\rho$ is reached by a fraction $\phi(\rho)$ of the attempts, with
$\phi(1) = 1$: an attempt discarded by a postselection is charged only for the rounds before it. With
$\phi_{\mathrm{final}}$ the fraction of attempts that are kept, the expected volume per attempt is
\[
  \bar V = \sum_{\rho} N_{\mathrm{q}}(\rho)\,\phi(\rho) ,
\]
and the volume per kept output is
\[
  V = \frac{\bar V}{\phi_{\mathrm{final}}} ,
\]
so that the discarded attempts are charged to the kept ones.

\textbf{Volume of the megaquop route.} Stage~1 has four rounds on up to $17$ qubits
(\cref{fig:stage1-circuit}): the injection (steps~1--15), the stabilizer round (steps~16--25), and the two
halves of the double check (steps~26--33 and 34--41), each ending with a measurement of the pivot. The four
rounds occupy $13$, $14$, $15$, and $15$ qubits: the double check holds the two flag qubits but no longer the
two ancillas measured in the stabilizer round. No
detector is completed before step~19, so every attempt reaches the stabilizer round, and fractions
$0.848$ and $0.811$ reach the two halves of the double check. Hence $\phi = (1, 1, 0.848, 0.811)$, and
$\phi_{\mathrm{final}} = \eta$; a kept Steane state thus costs
\[
  \bar V_1 = 13 + 14 + 15\,(0.848+0.811) = 51.9 ,
\]
\[
  V_1 = \frac{\bar V_1}{\eta} = 76.9 .
\]
The switching part of a shot has three noisy rounds on $84$ qubits ($42$ data and $42$ ancilla): the
hard-postselected switching round and two rounds postselected on the soft output (\cref{fig:pipeline}(a)). Only the switching
round rejects a shot early, with retention $\kappa_h = 0.650$; the soft-output postselection acts after the last
round and lowers only $\phi_{\mathrm{final}} = \kappa$. Hence $\phi = (1, \kappa_h, \kappa_h)$ and
\[
  \bar V_2 = 84\,(1+2\kappa_h) = 193 .
\]
Each shot consumes $2\ell$ kept Steane states, and a fraction $\kappa$ of the shots is retained and
delivers $2\ell$ magic states, so the volume per magic state is
\[
  V_T = \frac{2\ell\,V_1 + \bar V_2}{2\ell\,\kappa} = \frac{V_1}{\kappa} + \frac{\bar V_2}{2\ell\,\kappa} .
\]
At the operating point $\kappa = 0.507$ of \cref{subsec:sim-megaquop}, $V_T = 151.5 + 63.5 = 215$.

\textbf{Volume of the gigaquop route.} The gigaquop route shares Stage~1, so $V_1 = 76.9$, and each shot
again consumes $2\ell = 10$ kept Steane states and, if retained, delivers $2\ell$ magic states, so $V_T$
takes the same form. After Stage~1 it has nine noisy rounds (\cref{subsec:sim-gigaquop}): the switching
round to $\mathrm{BC}(5,7)$ on $211$ qubits ($70$ data, $70$ ancilla, and the $71$ cat qubits initialized
during it); the global double check on $235$ qubits, whose cat states are read out once, so that it is one
round; the switching round to $\mathrm{BC}(5,13)$ on $348$ qubits, $88$ of them cat qubits still being read
out; and six further rounds on the $260$ qubits of $\mathrm{BC}(5,13)$. The first three are reached by
fractions $1$, $0.487$, and $0.426$ of the shots, sampled on the circuit with $S$ in place of $T$. This
surrogate keeps a fraction $0.05574$ of the shots through the hard postselection, against the measured
$\kappa_h = 0.05572$ of the exact-$T$ run, so it gives the survival fractions reliably. The last six rounds
are reached by the measured $\kappa_h$. Hence
\[
  \bar V_2 = 211 + 235\times0.487 + 348\times0.426 + 6\times260\,\kappa_h = 561 ,
\]
and at the operating point $\kappa = 0.0542$ of \cref{subsec:sim-gigaquop}, $V_T = 1419 + 1035 = 2.45\times10^{3}$.

\begin{table*}[t]
\caption{Magic-state schemes in the megaquop (upper block) and gigaquop (lower block) regimes comparable
under the space-time convention above, plotted in \cref{fig:comparison}(a) and (b): uniform depolarizing noise at $p = 10^{-3}$, volumes in
qubit$\cdot$rounds and error rates per delivered magic state, 
the latter with the surrogate error rates doubled as described below. The two entries of the CCZ factory are per $\ket{T}$-equivalent state:
divided by four under CCZ usage, where four $\ket{T}$ states synthesize a CCZ, and by two under
T usage, where a catalyzed CCZ state yields two $\ket{T}$ states \cite{Gidney_2019_ccz}. Its
volumes exclude the extraction of the two CCZ states from the state $\ket{\mathrm{det}}$ at which the factory stops, namely
the auxiliary blocks of the selective logical measurements; its error rates refer to the $\ket{\mathrm{det}}$ state and come from a reduced
simulation (see below). The volume of
Ref.~\cite{Xu_2025_batched} adds its input cultivation, taken there to be perfect, at our
Stage-1 price; those of Ref.~\cite{Claes_2025_surface} are recounted from its plotted curves and are upper
bounds.}
\label{tab:comparison-volumes}
\setlength{\tabcolsep}{6pt}
\begin{tabular}{lccccc}
\toprule
Scheme & State & Host & $[[n,k,d]]$ & Error rate & $V_T$ (qubit$\cdot$rounds) \\
\midrule
\emph{Megaquop} & & & & & \\
\midrule
This work & $\ket{T}$ & bicycle chain & $[[42,6,6]]$ & $4.31\times10^{-7}$ & $215$ \\
\midrule
\cite{Gidney_2024_magic} & $\ket{T}$ & grafted surface & $d{=}15$ & $2.65\times10^{-6}$ & $6.6\times10^{3}$ \\
\midrule
\cite{Chen_2025_rp2} & $\ket{T}$ & rotated surface & $[[49,1,7]]$ & $2.1\times10^{-6}$ & $897$ \\
\midrule
\cite{Claes_2025_surface} & $\ket{T}$ & rotated surface & $[[49,1,7]]$ & $1.3\times10^{-6}$ & $654$ \\
\midrule
\cite{Sahay_2025_fold} & $\ket{T}$ & rotated surface & $[[49,1,7]]$ & $9.6\times10^{-7}$ & $647$ \\
\midrule
\cite{Xu_2025_batched} & $\ket{T}$ & merged color--surface--BC & $[[324,6,7]]$ & $5\times10^{-5}$ & $\approx 1080$ \\
\midrule
\cite{Menon_2026_singleshot} & $\ket{\mathrm{CCZ}}$ & quadcycle & $[[54,6,6]]$ & $1.2\times10^{-5}$ & $215$ (CCZ) / $431$ (T) \\
\midrule\midrule
\emph{Gigaquop} & & & & & \\
\midrule
This work & $\ket{T}$ & bicycle chain & $[[130,10,10]]$ & $5.91\times10^{-10}$ & $2.45\times10^{3}$ \\
\midrule
\cite{Gidney_2024_magic} & $\ket{T}$ & grafted surface & $d{=}15$ & $7.9\times10^{-10}$ & $1.03\times10^{5}$ \\
\midrule
\cite{Chen_2025_rp2} & $\ket{T}$ & rotated surface & $[[121,1,11]]$ & $6.4\times10^{-10}$ & $7.47\times10^{3}$ \\
\midrule
\cite{Claes_2025_surface} & $\ket{T}$ & rotated surface & $[[121,1,11]]$ & $1.5\times10^{-9}$ & $1.41\times10^{4}$ \\
\midrule
\cite{Sahay_2025_fold} & $\ket{T}$ & rotated surface & $[[169,1,13]]$ & $1.06\times10^{-9}$ & $4.18\times10^{3}$ \\
\midrule
\cite{Menon_2026_singleshot} & $\ket{\mathrm{CCZ}}$ & quadcycle & $[[162,6,14]]$ & $1.6\times10^{-8}$ & $3.1\times10^{3}$ (CCZ) / $6.2\times10^{3}$ (T) \\
\bottomrule
\end{tabular}
\end{table*}

\textbf{Volumes of the compared schemes.} The schemes of \cref{tab:comparison-volumes} were chosen
because they report, or allow us to convert to, the convention above: uniform depolarizing noise at
$p = 10^{-3}$, volumes in qubit$\cdot$rounds per delivered state including retries, and $T$-state
error rates.

\textbf{Error rates of the compared schemes.}
Refs.~\cite{Gidney_2024_magic,Chen_2025_rp2,Claes_2025_surface} sample a Clifford surrogate in
which $T$ is replaced by $S$, 
whereas we, and Ref.~\cite{Sahay_2025_fold} in the megaquop regime, sample the exact-$T$
circuit; following Assumption~3.1 of Ref.~\cite{Gidney_2024_magic}, their error rates are
converted to $T$-state values 
by doubling the surrogate error rate, in both regimes. The gigaquop entry of
Ref.~\cite{Sahay_2025_fold} is a surrogate value entered undoubled (item~(v)). The factor of two is likely
conservative: in the data of Ref.~\cite{Gidney_2024_magic}, the state-vector $T$-state error rate
of its distance-$3$ cultivation circuit is $2.8$ times its surrogate error rate.\footnote{At distance~$5$ the doubling is less safe than at distance~$3$. Exact-$T$ simulations at
$p = 10^{-3}$ put the pre-escape $T$-state error rate of the distance-$5$ color-code circuit of
Ref.~\cite{Gidney_2024_magic} at about $9.6$ times its surrogate, and that of the distance-$5$
$\mathbb{RP}^2$ circuit of Ref.~\cite{Chen_2025_rp2} at about $4.3$ times, against $1.5$ at
distance~$3$~\cite{Wan_2026_exact}; the excess is traced to hook errors that lower the fault
distance~\cite{Chan_2026_degraded}. The entries of these two references may therefore understate their
error rates by factors of up to about $5$ and $2$. For a distance-$5$ version of the fold-transversal
surface-code protocol of Ref.~\cite{Sahay_2025_fold}, without the escape, an exact matrix-product-state
simulation estimates the ratio at $0.72$~\cite{Hartweg_2026_mps}. We know of no exact-$T$ simulation
of the circuit of Ref.~\cite{Claes_2025_surface}.}

Each entry below gives the source of its numbers and how we recount them under the convention above, then its
megaquop and its gigaquop point, and last its caveats.
\begin{itemize}
\item[(i)] \emph{This work.} \emph{Megaquop.} The operating point above: $\varepsilon_T = 4.31\times10^{-7}$ and $V_T = 215$.
\emph{Gigaquop.} The operating point of \cref{subsec:sim-gigaquop}: $\varepsilon_T = 5.91\times10^{-10}$ and
$V_T = 2.45\times10^{3}$.
\item[(ii)] \emph{Ref.~\cite{Gidney_2024_magic}.} Recounted from its published code. Its volume code charges a qubit
to every round from the first one in which the qubit is reset or measured, so that a measured qubit keeps counting,
and it places the reset of the surface-code qubits added at the escape in the round before their first use. We keep
its rounds and survival fractions and count qubits as above: the added qubits are charged from the round of their
first use, and measured qubits no longer count. Its error and discard rates come from circuits that, after the
escape, run $d_1 + 7$ stabilizer rounds on the grown code, ten for $d_1 = 3$, whereas its volume is evaluated on the
same circuit with four fewer of the closing rounds; we keep this, so its entries in both regimes leave out those
four rounds.
\emph{Megaquop.} The end point of its curve on the doubled scale, $2.65\times10^{-6}$, after escaping to a
distance-$15$ grafted surface code, a surface code deformed at a corner that its own measurements rate as roughly a
distance-$11$ surface code. Its own count gives $\bar V = 1819$ qubit$\cdot$rounds per attempt and
$V_T = 8.1\times10^{3}$. Ours charges the $447$ added qubits from their first use rather than from the round
before, in which only $7$ qubits act and a fraction $0.731$ of the attempts survives, which removes
$447\times0.731 \approx 327$, and drops measured qubits, which removes about $10$ more. Thus $\bar V = 1482$ and
$V_T = 6.6\times10^{3}$, both lower by the factor $0.815$.
\emph{Gigaquop.} The end point of its $d_1 = 5$ curve on the doubled scale, $7.9\times10^{-10}$, a point resting on
four failures. Our count lowers its volume by the factor $0.808$, to $V_T = 1.03\times10^{5}$
($1.27\times10^{5}$ as published).
We list the grafted code by its distance alone, since its stabilizers are irregular, of weights two to six, and
the code built from the distance-$5$ color code also leaves a gauge qubit unfixed besides the encoded qubit.
\item[(iii)] \emph{Ref.~\cite{Chen_2025_rp2}.} Original data, with the doubling. Its volume code counts qubits as
above, but after the last stabilizer round it adds a term for the noise-free logical readout, the qubits of that
round once more at the final survival; we drop it, as we do not count our own noise-free readout as a round, which
removes the qubit count of that round from $V_T$.
\emph{Megaquop.} Its MSC-3 curve, read from its Fig.~4(b), ends at the
surrogate error rate $1.06\times10^{-6}$, which the doubling turns into $2.1\times10^{-6}$, at
$V_T = 994$; dropping the $97$ qubits of the distance-$7$ surface code gives $V_T = 897$.
\emph{Gigaquop.} Its MSC-5 curve ends at the surrogate error rate $3.2\times10^{-10}$, which the doubling
turns into $6.4\times10^{-10}$, at $V_T = 7.71\times10^{3}$; dropping the $241$ qubits of the
distance-$11$ surface code gives $V_T = 7.47\times10^{3}$.
\item[(iv)] \emph{Ref.~\cite{Claes_2025_surface}.} Recounted from its Fig.~1, as no code or data are published; its
error rates are doubled already. That figure divides each protocol into steps and plots, step by step, the number
of qubits activated so far and the fraction of attempts still surviving; its volume is the sum of their products
divided by the overall success rate. We read the steps off the figure and apply our definitions, which changes two
things. The step that performs half a round of syndrome extraction and then deforms the code with CNOT-SWAP gates
contains no measurement, so it joins the magic check that follows. The last step, labeled ``escaped'', charges the
whole escaped code once more at the final survival, which is the noise-free readout, and is dropped as for
Ref.~\cite{Chen_2025_rp2}; the rounds on the escaped code are kept.
\emph{Megaquop.} Its distance-$3$ protocol injects on $9$ qubits, runs one distance-$3$ round on $17$, both
reached by every attempt, two magic checks on $26$ qubits reached by fractions $0.8878$ and $0.8072$, a closing
round with the undeformation on $26$ at $0.6534$, and three distance-$7$ rounds on $94$ at $0.487$, so
\begin{align*}
  \bar V &= 9 + 17 + 26\,(0.8878 + 0.8072) + 26\times0.6534\\
  &\quad + 3\times94\times0.487 = 224.4 .
\end{align*}
At the operating point marked in its Fig.~2 it reaches $1.3\times10^{-6}$ with retention $0.343$, so
\begin{equation*}
  V_T = \frac{224.4}{0.343} = 654 .
\end{equation*} Its Table~1 gives $900$ at $1\times10^{-6}$; the same steps summed under its
own definition give $809$, a gap we could not trace.
\emph{Gigaquop.} Its distance-$5$ protocol begins with the same steps ($9$ and $17$ qubits, then two magic checks
on $26$ at $0.8856$ and $0.8044$), closes the distance-$3$ stage with the undeformation on $40$ qubits at $0.6505$,
runs a distance-$5$ round with the expansion on $55$ at $0.4848$, two magic checks on $76$ at $0.3717$ and
$0.2799$, a closing round on $76$ at $0.0884$, and three distance-$11$ rounds on $236$ at $0.0267$, so
\begin{align*}
  \bar V &= 9 + 17 + 26\,(0.8856 + 0.8044) + 40\times0.6505\\
  &\quad + 55\times0.4848 + 76\,(0.3717 + 0.2799)\\
  &\quad + 76\times0.0884 + 3\times236\times0.0267 = 197.8 .
\end{align*}
At the operating point marked in its Fig.~2 it reaches about $1.5\times10^{-9}$ with retention $0.014$, so
\begin{equation*}
  V_T = \frac{197.8}{0.014} = 1.41\times10^{4} .
\end{equation*} Its Table~1 pairs $2\times10^{-9}$ with
$V_T = 2.46\times10^{4}$, but that volume belongs to the lower retention $0.010$, at which the same steps under its
own definition give $2.44\times10^{4}$ and its Fig.~2 curve reads about $8\times10^{-10}$ on few failures; we take
both numbers at the marked point.
Its qubit counts are cumulative and cannot be reduced to live qubits without its circuits, so both entries are
upper bounds.
\item[(v)] \emph{Ref.~\cite{Sahay_2025_fold}.} Counted directly from its published data and circuits, under the
round definition above; the reference itself reports volumes in qubit$\cdot$gate layers.
\emph{Megaquop.} Its fault-distance-$3$ protocol. Its exact $\ket{T}$-state simulation, which needs no doubling,
reaches $9.6\times10^{-7}$ in the distance-$7$ rotated surface code when its complementary-gap
postselection keeps a fraction $0.403$ of the attempts. Its rounds are the injection and a stabilizer
round on the $17$ qubits of the distance-$3$ rotated code, two magic checks on $13$ data qubits and
a three-qubit GHZ state, a stabilizer round on the $25$ qubits of the distance-$3$ unrotated code,
and three stabilizer rounds on the $97$ qubits of the distance-$7$ rotated code, reached by
fractions $1$, $0.9472$, $0.8312$, $0.7695$, $0.7413$, and $0.6304$ of the attempts. Hence
\begin{align*}
  \bar V &= 17 + 17\times0.9472 + 16\,(0.8312 + 0.7695)\\
  &\quad + 25\times0.7413 + 3\times97\times0.6304 = 260.7 ,
\end{align*}
\begin{equation*}
  V_T = \frac{260.7}{0.403} = 647 .
\end{equation*}
\emph{Gigaquop.} Its fault-distance-$5$ protocol, for which only a simulation of the surrogate $\ket{Y}$ state is
available. It reaches $1.06\times10^{-9}$ in the distance-$13$ rotated surface code when its
postselection keeps a fraction $0.101$ of the attempts, the point at which it reaches $10^{-9}$ in
fewer than ten expected attempts. We enter this value undoubled; for a distance-$5$ version of this
protocol without the escape, Ref.~\cite{Hartweg_2026_mps} estimates the ratio of the $T$-state to the
surrogate error rate at $0.72$. Its circuit has eleven rounds under the definition above, the measurement of a
flag qubit of its GHZ state ending no round. They hold $17$, $17$, $16$, $16$, $49$, $49$, $47$, and $47$ qubits,
and then $337$ in each of the three closing stabilizer rounds on the distance-$13$ rotated code, reached by
fractions $1$, $0.9472$, $0.8308$, $0.7692$, $0.7412$, $0.5137$, $0.3759$, $0.3069$, and $0.2673$, so
\begin{align*}
  \bar V &= 17 + 17\times0.9472 + 16\,(0.8308 + 0.7692)\\
  &\quad + 49\,(0.7412 + 0.5137) + 47\,(0.3759 + 0.3069)\\
  &\quad + 3\times337\times0.2673 = 422.5 ,
\end{align*}
\begin{equation*}
  V_T = \frac{422.5}{0.101} = 4.18\times10^{3} .
\end{equation*}
In the fault-distance-$3$ protocol 
each magic check applies a CCZ gate to each of the four mirrored pairs of data
qubits, controlled by a qubit of the GHZ state, eight three-qubit gates per attempt, and its simulation charges them the two-qubit error rate $p$;
three-qubit gates are generally noisier, so the megaquop entry is an optimistic estimate.
\item[(vi)] \emph{Ref.~\cite{Xu_2025_batched}.} Original data, with a correction for input cultivation. It counts
code cycles, one round of stabilizer extraction each, so its volume enters unconverted. It takes its input states,
cultivated on distance-$3$ color codes as in Ref.~\cite{Gidney_2024_magic}, to be perfect and leaves out their
cost; we charge them at our Stage-1 price $V_1$.
\emph{Megaquop.} Its volume is $860$, and its error rate $5\times10^{-5}$, the sum of the $X$, $Z$, and time-like
logical error rates of its Table~II, is that of the states held in the merged $[[324,6,7]]$ block, which the table
lists as the output code. A homomorphic CNOT onto a data block $[[66,6,8]]$ then consumes them to teleport $T$
gates, and, as for the other schemes, this consumption is not counted. With the overall success rate
$0.65^{2}\times0.94\times0.89 = 0.354$ of its Table~II, each delivered state consumes $2.8$ cultivated
inputs, and charging them at $V_1$ adds $217$, for $V_T \approx 1080$.
\emph{Gigaquop.} It reports no scheme in this regime.
\item[(vii)] \emph{Ref.~\cite{Menon_2026_singleshot}.} Counted directly from its factory layout, under the round
definition above.
\emph{Megaquop.} Its $f = 3$ factory, at the error rate $1.2\times10^{-5}$ of its Table~1, has two rounds: the single-shot preparation of its tricycle and
quadcycle blocks, each closed by one stabilizer measurement and run in parallel, and the
fan-out, CCZ and homomorphic CNOT layers, closed by the transversal $X$ measurement of the tricycle
blocks. The first round holds its $432$ qubits: $54$ on each tricycle block, $27$ data qubits and $27$ $Z$-check
ancillas (its $X$ checks are not measured), and $90$ on each quadcycle block, $54$ data qubits and $36$
$X$-check ancillas. The $X$-check ancillas are measured at the end of that round and the fan-out reuses the
$Z$-check ancillas, so the second round holds $324$: the tricycle data qubits with their fan-out copies and the
quadcycle data qubits. Both rounds are charged in full, since the factory postselects only at the end, so
\begin{equation*}
  \bar V = 432 + 324 = 756 .
\end{equation*} 
Its Fig.~1(c) gives an acceptance of $76\%$ per block pair for CCZ gates as noisy as the two-qubit gates,
so $0.76^{3} = 0.439$ for the factory. This series, not that of CCZ gates twice as noisy stated in its Methods,
reproduces the volumes of its Table~1. The volume per CCZ state is therefore
\begin{equation*}
  V = \frac{756}{2\times0.76^{3}} \approx 861 ,
\end{equation*}
or $215$ under CCZ usage and $431$ under T usage per $\ket{T}$-equivalent state.
\emph{Gigaquop.} Its $f = 5$ factory pairs $[[81,3,5]]$ tricycle blocks with $[[162,6,14]]$ quadcycle blocks,
three times the size of the $f = 3$ codes. Its Table~1 gives the error rate $1.6\times10^{-8}$, and the reference
states that the volumes of its larger factories grow with the code size at fixed depth, so the two rounds above
carry three times as many qubits,
\begin{equation*}
  \bar V = 3\times(432 + 324) = 2268 .
\end{equation*}
Its Fig.~1(c) gives an acceptance of $45\%$ per block pair in the same series, so the factory costs
\begin{equation*}
  V = \frac{2268}{2\times0.45^{3}} = 1.24\times10^{4}
\end{equation*}
qubit$\cdot$rounds per CCZ state, or $3.1\times10^{3}$ under CCZ usage and $6.2\times10^{3}$ under T usage per
$\ket{T}$-equivalent state.
Since the reference gives no layout for the $f = 5$ factory, these counts are scaled from the $f = 3$ layout,
every block having three times as many data and ancilla qubits, rather than counted qubit by qubit.
As a check on this scaling, its own count for $f = 3$, $3834$ qubit$\cdot$layers per attempt in its SI Table~2,
scaled in the same way reproduces the volumes per CCZ state of its Table~1 for $f = 4$ and $f = 5$, once the one
exception it states is included. The quadcycle code $[[54,6,6]]$ of the $f = 3$ factory has checks of weight six,
measured in $10$ layers, whereas the larger quadcycle codes have checks of weight up to eight, measured in $12$; the
$36$ $X$-check ancillas of each of the three quadcycle blocks then stay two layers longer, adding $216$
qubit$\cdot$layers. With the per-pair acceptances $0.68$ and $0.45$ of its Fig.~1(c),
\begin{align*}
  \frac{(3834+216)\times\frac43}{2\times0.68^{3}} &= 8.6\times10^{3} ,\\
  \frac{(3834+216)\times3}{2\times0.45^{3}} &= 6.7\times10^{4} ,
\end{align*}
its Table~1 values.
\end{itemize}
The entries of Ref.~\cite{Menon_2026_singleshot} rest on two omissions or approximations, both
stated in the reference. The first is an omission that favors the factory: its volumes stop at the
$\ket{\mathrm{det}}$ state and leave out the cost of extracting the two CCZ states from it, whereas the
other entries of the table run up to a delivered state. The second makes its error rates approximate.
\begin{itemize}
\item[(i)] The auxiliary blocks of the extraction, not counted. The two CCZ states are extracted from the
$\ket{\mathrm{det}}$ state by measuring one logical qubit of each of the three quadcycle blocks in
the $Z$ basis; each measurement couples the block to an auxiliary quadcycle block through a
constant-depth homomorphic CNOT, of depth two for $[[54,6,6]]$, and then
reads the auxiliary block out transversally. The qubits and layers of these three auxiliary blocks are
not included in its volumes, and hence not in its entries of \cref{tab:comparison-volumes}. Each logical qubit found in $\ket{\bar 1}$ leaves logical
CZ gates on the two CCZ states; these Clifford gates merge with the corrections made when a state is
consumed, which no entry counts, as with the $S$ correction of \cref{subsec:addressable}.
\item[(ii)] Part of the noise in its error rates. The error rates, taken from the reference, refer to the
$\ket{\mathrm{det}}$ state before extraction, so they leave out the errors of processing it into the
two disjoint CCZ states, 
and come from a reduced stabilizer simulation. That simulation runs one of the three tricycle--quadcycle
pairs, rejects every run with a nontrivial detector, and replaces each physical CCZ gate by the single-qubit
marginal, of strength $32p/21$, of a three-qubit depolarizing channel of strength $2p$, as its Methods state. The non-Clifford action of the CCZ gates on errors
and the correlations between the three blocks are thus left out, and the acceptance of the full
factory is taken as the cube of that of the simulated pair.
\end{itemize}

\textbf{Our volume in gate layers.} Ref.~\cite{Menon_2026_singleshot} itself counts volumes in
qubit$\cdot$layers, with every gate, reset, and $Z$ measurement one layer, an $X$-basis reset or
measurement two, and every qubit counted from its initialization to its final measurement. Counted
this way, with early discards charged as in our convention, Stage~1 has $51$ layers and costs
$594$ qubit$\cdot$layers per attempt, hence $594/\eta = 880$ per kept Steane state; a switching round
has $12$ layers on $84$ qubits, so a shot costs
$84\times12\times(1+2\kappa_h) = 2318$. At the operating point this gives
$V_T = 880/\kappa + 2318/(2\ell\kappa) \approx 2.5\times10^{3}$ qubit$\cdot$layers. The factory of
Ref.~\cite{Menon_2026_singleshot} costs $4.3\times10^{3}$ qubit$\cdot$layers per CCZ state, or
$1.1\times10^{3}$ under CCZ usage and $2.2\times10^{3}$ under T usage per $\ket{T}$-equivalent state.
The gigaquop route has $101$ layers after Stage~1 and costs $4554$ qubit$\cdot$layers per shot, so
$V_T = 880/\kappa + 4554/(2\ell\kappa) \approx 2.5\times10^{4}$ qubit$\cdot$layers; the $f = 5$ factory of
Ref.~\cite{Menon_2026_singleshot} costs $6.7\times10^{4}$ per CCZ state, or $1.7\times10^{4}$ and
$3.4\times10^{4}$ per $\ket{T}$-equivalent state, at the higher error rate $1.6\times10^{-8}$.
The two conventions rank the schemes differently because their rounds differ in depth: the two rounds
of the factory span fourteen layers, whereas a Stage-1 round averages about thirteen and a switching
round takes twelve: eight CX layers for its weight-eight checks and two each for the $X$-basis reset
and measurement, as the reference charges its own weight-eight codes. Counting layers favors the shallower rounds;
counting rounds does not, since the reset and measurement layers dominate the duration of a round.
Under either convention we regard the two costs as comparable.

\subsection{Stage-1 circuit}
\label[appendix]{app:stage1-sim}

The circuit of \cref{fig:stage1-circuit} is the pre-escape part of the protocol of
Ref.~\cite{Gidney_2024_magic} on the Steane code: injection of a $T$ state, one round of stabilizer
measurement, and a double check, here with two $Z$ flags following Ref.~\cite{Chan_2026_degraded}. It uses
$17$ qubits, $7$ data, $2$ flag, and $8$ ancilla qubits, and $41$ time steps followed by a noise-free
readout of the logical observable $\mathcal{A}$ and of the six stabilizers.

\textbf{Circuit.} The injection (steps~1--15) prepares the ancillas and data qubits and applies one $T$ gate (step~11). The stabilizer round
(steps~16--25) first moves the injected state to its final data qubit (CX gates in steps~17--18, measurement of the
vacated qubit in step~19) and measures the six stabilizers once; the six ancillas of the injection that are not measured are reset again at the start of the round. The double check (steps~26--41) applies $T$ to all seven data qubits, measures $\mathcal{A}$ onto a pivot---one of the data qubits---through a CX fan-out tree, reverses the tree after a second pivot reset, and applies
$T^{\dagger}$ to all data qubits. The two flag qubits are prepared in $\ket{0}$ and are the targets of CX gates
from qubits of the tree, two during the fan-out tree and two, in mirror order, during the reversed tree, so that each flag
collects the same $Z$-type product of two qubits twice (the $Z$-flag construction of
Ref.~\cite{Chan_2026_degraded}); each is measured in the $Z$ basis in step~40.

\textbf{Detectors and postselection.} The circuit has $22$ detectors and the logical observable $\mathcal{A}$, whose readout is corrected by four
ancilla outcomes of step~41. The seven detectors of the stabilizer
round are the six stabilizer outcomes and the outcome of the qubit that
holds the injected state before the handover; the latter is measured in step~19, the stabilizer outcomes in step~25.
The two flags give one detector each, from their measurements in step~40. The double check gives seven detectors: the
pivot outcome referenced to the stabilizer round (step~33), and, in step~41, the second copy of it and the determined
outcomes of the ancillas after the fan-out. The six stabilizers of the final readout give the last six, the three of
$X$ type combined with the pivot outcome. We postselect on all of them: a shot is kept only if none of the $22$ detectors is triggered, and the
logical error rate $p_{\mathrm{init}}$ is the rate at which $\mathcal{A}$ is flipped among the kept shots. Since the injection is unitary, every detector is a deterministic outcome, so the circuit needs no feed-forward and the $T$ and $T^{\dagger}$ layers of the double check are fixed. Detectors completed
early could discard a shot earlier (triangles in the figure); the error rate and keep rate do not depend on
this, and only the volume of \cref{app:cost} uses it.

\textbf{Fault distance.} At the level of this circuit, an exhaustive enumeration at exact $T$ \cite{Wang_2026_magna} finds no
malignant fault of weight $1$ or $2$ (a malignant fault passes all detectors and flips the
observable), so that $p_{\mathrm{init}} = O(p^{3})$, as the $d_{\mathrm{magic}} = 3$ of one double check on the Steane code
predicts (\cref{eq:magic-cascade}).

\textbf{Degraded fault distance and $Z$ flags.} Without the flags, the double check of
Ref.~\cite{Gidney_2024_magic} has fault distance $2$ at exact $T$, so that the logical error rate per kept shot
scales as $p^{2}$ rather than $p^{3}$ \cite{Chan_2026_degraded}. Each malignant configuration identified in
Ref.~\cite{Chan_2026_degraded} consists of two error events, one of them an $X$ hook error: an $X$ fault on a qubit
of the fan-out tree that the CX gates of the tree spread to several data qubits. Together the two events leave, just
before the final layer of $T$-type gates, a Pauli error supported on a logical operator. That layer turns it into a
Clifford error, a product of $H_{X,\pm Y}$ on the affected qubits, which randomizes two $X$-type
stabilizers; with probability $1/4$ it flips no subsequent detector, and it then rotates the logical state to the
orthogonal one. With $S$ in place of $T$, the same events give a Pauli error that anticommutes with a stabilizer and
is always detected, so the $S$-state proxy keeps fault distance $3$.
Our enumeration of the original circuit of Ref.~\cite{Gidney_2024_magic} at
exact $T$ finds $96$ malignant pairs of faults, which fall into the four configurations of
Ref.~\cite{Chan_2026_degraded}. A $Z$ flag collects $Z_uZ_v$ of two tree qubits $u$ and $v$ once during the
fan-out tree and once during the reversed tree, so an $X$ error on $u$ or $v$ between the two couplings flips the
flag outcome. The two flags are placed as in Ref.~\cite{Chan_2026_degraded}, which chooses them to detect the hook
errors of all four configurations, and the enumeration with flags finds no malignant pair. The flags cost two qubits
and four CX layers.

\textbf{Simulation.} The circuit is generated and noised as a stim program \cite{Gidney_2021_stim} in which each $T$ gate is a
placeholder $S$ gate. For sampling, every placeholder is rewritten to the exact $T$ or $T^{\dagger}$ gate and the
circuit is sampled with Clifft \cite{Chase_2026_clifft}; the sampled circuit is the
complex conjugate of the drawn one, which leaves the Pauli noise and all outcome distributions unchanged.
The noise-free logical readout, a measurement of $\bar Y$ in the stim program, becomes a measurement of $\bar X$
between a layer of $T$ and one of $T^{\dagger}$ on the data qubits in the drawn circuit, that is, a measurement of
$\mathcal{A}$, whose $+1$ eigenstate is the target state; in the sampled circuit the two layers are $T^{\dagger}$ and $T$.
The result of \cref{subsec:sim-stage1} comes from a single run of $10^{10}$ shots
at $p = 10^{-3}$.

\subsection{Syndrome-extraction circuit}
\label[appendix]{app:syndrome-circuit}%
\label[appendix]{app:switch-circuits}
Every stabilizer round of $\mathrm{BC}(\ell,7)$ and of $\mathrm{BC}(\ell,13)$, the switching rounds included,
uses one ancilla per check, $\ell m$ for the $X$-type and $\ell m$ for the $Z$-type checks, and takes ten
steps: a reset step that prepares the $X$-type ancillas in $\ket{+}$ and the $Z$-type ancillas in $\ket{0}$,
eight CX layers, and a measurement step that measures the $X$-type ancillas in the $X$ basis and the
$Z$-type ancillas in the $Z$ basis.

The CX layers follow the depth-eight schedule of Ref.~\cite{Ismail_2026_star}. Label the monomials of $a$
in \cref{eq:bc-poly} as $u_1 = x y^{4}$, $u_2 = x y^{2}$, $u_3 = y^{3}$, $u_4 = 1$, with $u_k = x^{i_k} y^{j_k}$,
and write $u_k^{(\beta)}$ for the coupling of the ancilla of check $(r,j)$ to the data qubit
$(0, r+i_k, j+j_k)$ if $\beta = 0$ and $(1, r-i_k, j-j_k)$ if $\beta = 1$ (\cref{eq:bc-check}). In each
layer, every $X$-type ancilla is the control of a CX onto the data qubit given by row $X$ below, and every
$Z$-type ancilla is the target of a CX from the data qubit given by row $Z$:
\[
\renewcommand{\arraystretch}{1.3}
\begin{array}{c|cccccccc}
\text{layer} & 1 & 2 & 3 & 4 & 5 & 6 & 7 & 8\\ \hline
X & u_1^{(0)} & u_1^{(1)} & u_2^{(0)} & u_2^{(1)} & u_3^{(1)} & u_3^{(0)} & u_4^{(1)} & u_4^{(0)}\\
Z & u_4^{(1)} & u_4^{(0)} & u_3^{(1)} & u_2^{(0)} & u_3^{(0)} & u_2^{(1)} & u_1^{(0)} & u_1^{(1)}
\end{array}
\]
In every layer the two ancilla types act on opposite halves, and within a half the coupling is a
translation, so each data qubit takes part in at most one CX per layer. The schedule depends only on the
weight-four supports of $a$ and $a^{*}$, so the same schedule serves every $\ell$ and $m$; Ref.~\cite{Ismail_2026_star}
chose it among the valid depth-eight schedules as one that reaches the largest circuit-level fault distance,
$5$, on $[[42,6,6]]$. %
The hook errors it produces in our circuits are part of the circuit-level analysis of
\cref{subsec:switching}.

\subsection{Global double-check circuit on \texorpdfstring{$\mathrm{BC}(5,7)$}{BC(5,7)}}
\label[appendix]{app:double-check}
\begin{figure*}[t]
\includegraphics[width=\textwidth]{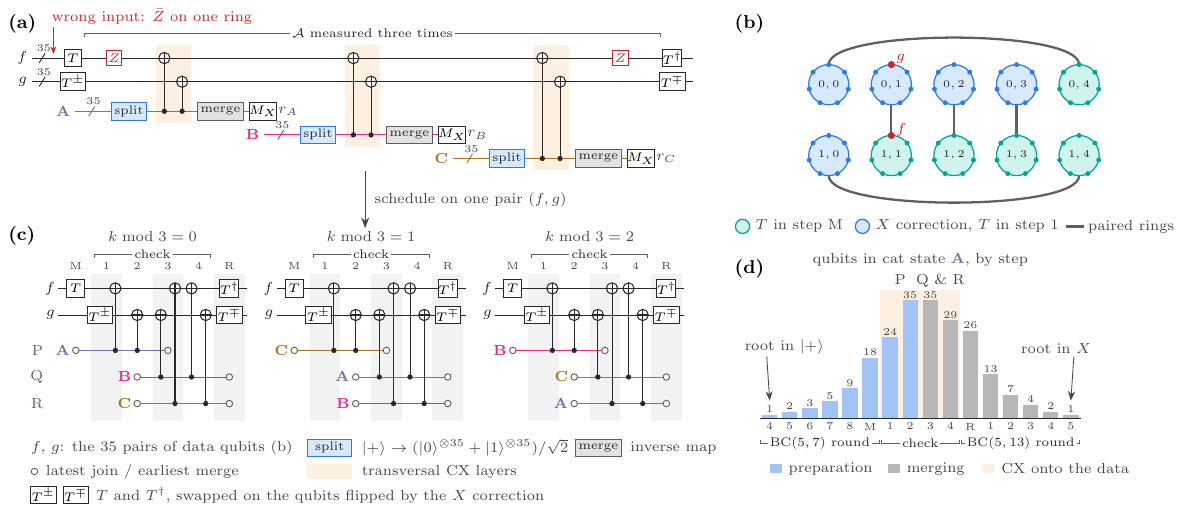}
\caption{Global double-check circuit on $\mathrm{BC}(5,7)$. (a) The circuit in an equivalent form, not in its schedule.
In red, a failure of the check: a wrong input, carrying $\bar Z$ on one ring, flips $r_{\mathrm{A}}$, $r_{\mathrm{B}}$ and
$r_{\mathrm{C}}$; two $Z$ faults on one data qubit $f$, before and after its three CX gates from cat qubits, cancel on
the data and flip all three back, so the wrong state passes with $\nu = 2$ faults. Without the $\bar Z$, the same two
faults only discard a good state.
(b) The ten rings $(\beta, i)$, each with its seven positions $j$ ($j = 0$ at the top); one pair $(f, g)$ is marked in
red. (c) The schedule on one pair $(f, g)$ for each value of $k \bmod 3$, labeled by cat state. (d) Size of cat
state A; the other two differ by at most one qubit per step.}
\label{fig:double-check}
\end{figure*}

The global double check on $\mathrm{BC}(5,7)$ (\cref{subsec:bc-check}) measures $\mathcal{A}$ on all $2\ell = 10$ rings. We
measure it with large cat states, as in earlier cat-state (GHZ-state) measurements of transversal $H$-type
operators for magic-state preparation \cite{Chamberland_2020_flag,Vaknin_2025_cultivation,Sahay_2025_fold}. The
circuit sits between the switching round of the first switch, on $\mathrm{BC}(5,7)$, and the switching round of the
second switch, on $\mathrm{BC}(5,13)$, with no stabilizer round in between. Its own part takes four time steps, the
check steps $1$--$4$, and its $105$ cat qubits bring the switching circuit from $260$ to $365$ qubits.

\textbf{Three measurements of $\mathcal{A}$.} In the form of \cref{fig:double-check}(a), a layer of $T$ on the $70$
data qubits is followed by three cat states A, B and C, each $(\ket{0}^{\otimes 35} + \ket{1}^{\otimes 35})/\sqrt{2}$
on $35$ cat qubits, and then by a layer of $T^{\dagger}$. Each cat state acts on the data by two transversal CX layers,
one onto $35$ data qubits $f$ and one onto the other $35$, $g$; it is then merged into its root, which is measured in
the $X$ basis with outcome $r_{\mathrm{A}}$, $r_{\mathrm{B}}$ or $r_{\mathrm{C}}$.

\textbf{Why this is a global double check.} Propagated back through a CX from a cat qubit $c$ onto a data qubit $q$, $X_c$
becomes $X_cX_q$. Each cat qubit acts on one $f$ and one $g$, so $X^{\otimes\mathrm{cat}}$ after the two layers equals
$X^{\otimes\mathrm{cat}}X^{\otimes 70}$ before them. The cat is a $+1$ eigenstate of $X^{\otimes\mathrm{cat}}$, which
the merging reduces to the root, so the root outcome is that of $X^{\otimes 70}$ between the layers of $T$ and
$T^{\dagger}$, that is, of $\mathcal{A} = (T^{\dagger})^{\otimes 70}X^{\otimes 70}T^{\otimes 70}$, which is $+1$ on the
target state. The three cat states thus measure the same $\mathcal{A}$ in succession, and without faults $r_{\mathrm{A}}$, $r_{\mathrm{B}}$
and $r_{\mathrm{C}}$ agree; the root detectors $r_{\mathrm{A}}$, $r_{\mathrm{A}}r_{\mathrm{B}}$ and $r_{\mathrm{B}}r_{\mathrm{C}}$ keep a shot only if all three equal $+1$. A
single-ring $\bar Z$ flips all three outcomes. A $Z$ error on a cat qubit or an error in a root measurement flips one,
so three such faults are needed to undo the flips; two $Z$ errors on one data qubit, one before and one after all its
CX gates from cat qubits, cancel on the data and flip all three, so a wrong input with a single-ring $\bar Z$ passes
with these two faults (red in \cref{fig:double-check}(a)).
The check thus has $\nu = 2$, and further cat
states would not raise it. The argument needs only that every data qubit receives $T$ before its first CX from a cat qubit and
$T^{\dagger}$ after its last, and that every cat qubit is in its cat during its CX gates; the schedule below uses this
freedom.

\textbf{$X$ correction and the pairs $(f, g)$.} The check acts on the code space with all stabilizer signs $+1$, up to the Pauli frame
(\cref{subsec:bc-check}), but the first switch leaves some signs random. Of the $35$ $Z$-type checks of
$\mathrm{BC}(5,7)$, $20$ independent combinations have determined outcomes in the switching round, $15$ stabilizers
shared with the Steane codes before the switch and $5$ redundancies among the checks; the other $15$ are random.
An $X$ string $X^{e}$ computed from these outcomes
sets the $Z$-type signs to $+1$. The support $e$ must have the measured syndrome and an even number of qubits on every
ring, so that $X^{e}$ commutes with every ring logical. A search over such strings in order of weight finds $15$ of
weight $4$ whose syndromes span the $15$ random combinations, all on the five rings $(0,0)$, $(0,1)$, $(0,2)$, $(0,3)$
and $(1,0)$; by linearity, every pattern of outcomes is corrected on these rings. The $X$-type signs need no
correction: they are recorded in the Pauli frame, since a $Z$ string commutes with $T$. The $X$ string is kept in the
Pauli frame as well; as $XTX \propto T^{\dagger}$, the qubits in $e$ receive $T^{\dagger}$ in place of $T$ and $T$ in
place of $T^{\dagger}$ ($T^{\pm}$ and $T^{\mp}$ in \cref{fig:double-check}(a)). The data qubits of these five rings
therefore receive their $T$ in check step~$1$, once the outcomes of the $\mathrm{BC}(5,7)$ round are known, and those
of the other five rings already in its measurement step M (\cref{fig:double-check}(b)). This splits the data qubits
into $35$ pairs $(f, g)$, with $f$ on a ring without $X$ correction and $g$ on a ring with it: the rings are paired as
$(0,4)$ with $(0,0)$, $(1,i)$ with $(0,i)$ for $i = 1, 2, 3$, and $(1,4)$ with $(1,0)$, and $f$ and $g$ sit at the same
position $j$. The translation $y\colon (\beta, i, j) \mapsto (\beta, i, j+1)$ is a symmetry of the code and of its
syndrome-extraction circuit (\cref{app:syndrome-circuit}), and it maps pairs to pairs, so the five ring pairs with
one position each describe all $35$ pairs.

\textbf{Roles P, Q and R.} To keep the circuit shallow, each cat state is grown and taken apart while it acts on the
data, rather than prepared in full beforehand, and the CX gates onto the data are spread over the four check steps. A
cat state has one cat qubit per pair, which acts on $f$ and on $g$ in adjacent steps. A role is the timetable of these
two CX gates, and there are three, P, Q and R (\cref{fig:double-check}(c)); each entry below names the role whose cat
qubit acts on that data qubit in that step:
\begin{center}
\begin{tabular}{lcccc}
\toprule
check step & $1$ & $2$ & $3$ & $4$ \\
\midrule
$f$ & P & -- & R & Q \\
$g$ & -- & P & Q & R \\
\bottomrule
\end{tabular}
\end{center}
\noindent With the pairs numbered $k = 0, \dots, 34$ by ring pair, in the order listed above, and then by position $j$, the cat states A, B and C
numbered $s = 0, 1, 2$, and the roles P, Q and R numbered $0, 1, 2$, cat state $s$ takes role $(s + k) \bmod 3$ on
pair $k$, so each cat state has $11$ or $12$ cat qubits in each role. Each cat state thus acts once on every $f$ and
once on every $g$, and every data qubit takes part in at most one CX per step. All data qubits receive $T^{\dagger}$ in the next
step, the reset step R of the first $\mathrm{BC}(5,13)$ round. The $210$ CX gates onto the data commute pairwise, since
any two of them share at most their control or their target, and the schedule meets the two conditions above, so it
is equal to the form of \cref{fig:double-check}(a); the faults, in contrast, are counted in the actual schedule.

\textbf{Preparation and merging.} Each cat state is grown by repeated splitting (\cref{fig:double-check}(d)). Its root
is reset to $\ket{+}$ in the fourth CX layer of the $\mathrm{BC}(5,7)$ round, and every other cat qubit is reset to
$\ket{0}$ and joined by a CX from a qubit already in the cat, no later than one step before its first CX onto
the data. The cat grows by splitting in parallel: all cat qubits of role P have
joined by the measurement step, and the last ones, of roles Q and R, join in steps $1$ and $2$, while role P acts on the
data. A cat qubit $c$ is merged out once it has acted on its pair, at the earliest in step~$3$ for role P and in the
reset step of the first $\mathrm{BC}(5,13)$ round for roles Q and R: a CX from its parent $c'$ onto $c$, followed in the
next step by a $Z$ measurement of $c$, which returns $Z_cZ_{c'}$ of the cat. The CX gates onto the data leave this product
unchanged, so each of the $3\times 34 = 102$ outcomes is a determined $Z$-type detector. An $X$ error during the
preparation spreads to the cat qubits split off after it, and the parent--child pairs are chosen across these sets, so
that each of them, unless it is the whole cat, on which the error is a stabilizer, is cut by a merge and the error
flips a merge detector. The root is measured in the $X$ basis in the
fifth CX layer of the first $\mathrm{BC}(5,13)$ round. All $105$ detectors are hard-postselected; the fault
enumeration is given in \cref{app:bc-check-circuit}.

\textbf{Connectivity.} The global double check contains two kinds of CX gates: those between cat qubits, which prepare and merge the three
cat states, and those between cat qubits and data qubits of the BC code. We place the $70$ data qubits of
$\mathrm{BC}(5,7)$ on a $5\times7$ toric array, two per site, with each check qubit at the site of its own index; in
this layout the stabilizer measurement of $\mathrm{BC}(5,7)$ itself uses gates spanning up to four sites. Arranging
the $105$ cat qubits regularly in a $5\times7$ array on top of it, with one qubit of each cat state per site, places
every cat qubit on or next to the data qubits it acts on, so the gates of the second kind are local. For the gates of
the first kind, we imposed no connectivity constraint when constructing the circuit, and they span up to five sites.
The motivation is the uniform depolarizing model, in which a qubit idling for one time step suffers the same error
rate $p$ as a gate: with arbitrary connectivity, each cat qubit can join its cat state just before it first acts on a
data qubit and be merged as soon as it has finished, so that the $105$ cat qubits idle for only $19$ qubit-steps in
total. We have also tested circuits in which cat--cat gates are restricted to nearest and diagonal next-nearest
neighbors of the array, keeping every other gate and its timing unchanged. These circuits remain fault tolerant at
low weight, but the total idling of the cat qubits grows from $19$ to $156$ qubit-steps. Under the uniform model, the
fraction of shots that pass the hard postselection of the first three rounds then drops from $5.54\%$ to $4.84\%$, a
relative decrease of $13\%$, and the error contribution of the global double check rises from $7.1\times10^{-10}$ to
$8.2\times10^{-10}$, a relative increase of $15\%$.

We expect this trade-off between idling errors and connectivity to matter much less on actual platforms. In
reconfigurable neutral-atom arrays, for instance, idling errors are much weaker than gate errors: the atoms have
coherence times much longer than the gate times, and the dominant dephasing comes from the Rydberg excitation, which
occurs only during two-qubit gates~\cite{Vaknin_2025_cultivation,Claes_2025_surface,Sahay_2025_fold}. Under such a
noise model, the costs above would then shrink substantially, so that the compactness of the circuit can be traded for
a simpler pattern of atom movement. We leave such hardware-specific optimization, including the cost of the movement
itself, to future work.

\subsection{Circuit for S-type resource states}
\label[appendix]{app:s-resource}
\begin{figure}[t]
\centering
\includegraphics[width=0.7\columnwidth]{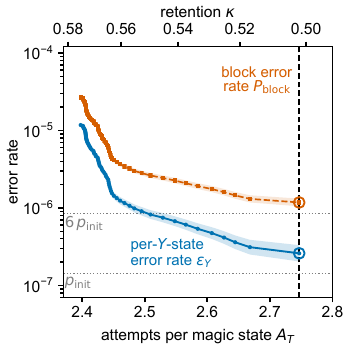}
\caption{Error rates of the megaquop route with $\ket{Y}$ injected, at $p = 10^{-3}$ under uniform noise,
from $5\times10^{8}$ shots, against the number of cultivation attempts per magic state
$A_T = 1/(\eta\kappa)$, with $\eta$ from the Stage-1 sample of $\ket{Y}$; top axis: retention $\kappa$.
The solid curve shows the per-$Y$-state error rate $\varepsilon_Y=1-F_Y$. Markers, lines, and bands as in \cref{fig:route-cost}(a), with the dashed vertical line and open circles
at the operating point, the last plotted point of the sweep; dotted lines: the input floors
$p_{\mathrm{init}}$ and $6\,p_{\mathrm{init}}$.}
\label{fig:route1-other}
\end{figure}

The $S$ blocks of \cref{subsec:switching} and the global $\ket{Y}$ blocks of \cref{sec:batched-switching} are made by
the cultivation flow of $\ket{T}$, with $\ket{Y}$ injected in place of $\ket{T}$ and the checks measuring $\bar Y$
(\cref{cor:bc-check-y}).

\textbf{Megaquop route.} Only Stage~1 changes. Its circuit is that of \cref{fig:stage1-circuit} with $S$ or
$S^{\dagger}$ in place of every $T$-type gate, so that it injects $\ket{Y} = S\ket{+}$ and its double check measures
$\bar Y$. The circuit is then Clifford, and the fault pairs that lower the fault distance of the double check at
exact $T$ leave Pauli errors that are always detected (\cref{app:stage1-sim}); the double check therefore carries no
flags, and the circuit uses $15$ qubits, $7$ data and $8$ ancilla qubits, and $37$ time steps, with $20$ detectors.
It is sampled exactly with Clifft \cite{Chase_2026_clifft}; a single run of $10^{10}$ shots at $p = 10^{-3}$ gives
$\eta = 0.72518$ and $p_{\mathrm{init}} = 1.41\times10^{-7}$. Stage~2 is unchanged: the kept Steane blocks enter the
same switching circuit, $\ket{Y}$ blocks on the chosen rings and $\ket{+}$ on the others, with the same decoder and
soft-output postselection. Only the failure criterion differs. $\bar Y$ leaves $\ket{Y}$ unchanged and does not count, while $\bar X$
and $\bar Z$ count with weight $1$ in $\varepsilon_Y$, and a block fails if any ring carries $\bar X$ or $\bar Z$.

\Cref{fig:route1-other} repeats \cref{fig:route-cost}(a) for a sample of $5\times10^{8}$ shots of the megaquop
route with every ring in $\ket{Y}$ under the uniform error model. The hard postselection of the switching round
keeps the same $\kappa_h = 0.650$ as for $\ket{T}$, with $P_{\mathrm{block}} = 4.6\times10^{-5}$ for $\ket{T}$ and
$4.1\times10^{-5}$ for $\ket{Y}$. The operating point, the last plotted point of the sweep, keeps $\kappa = 0.502$
($A_T = 2.75$, against $2.12$ for hard postselection of the switching round alone) and gives
$P_{\mathrm{block}} = 1.18\times10^{-6}$ and $\varepsilon_Y = 2.60\times10^{-7}$; the floor $6\,p_{\mathrm{init}}$
accounts for $72\%$ of $P_{\mathrm{block}}$ there.

\textbf{Gigaquop route.} The route of \cref{fig:pipeline}(a) is run with $\ket{Y}$ injected: Stage~1 as on the megaquop
route, then the first switch to $\mathrm{BC}(5,7)$, the global double check and the second switch to $\mathrm{BC}(5,13)$. The
global double check uses the circuit of \cref{fig:double-check} with $S$ in place of $T$ and $S^{\dagger}$ in place of
$T^{\dagger}$. The argument of \cref{app:double-check} needs only that every data qubit receives the first layer
before its first CX from a cat qubit and the second after its last, so each cat state now measures
$(S^{\dagger}XS)^{\otimes 70} = Y^{\otimes 70} = \prod_{\beta,i}\bar Y_{\beta i}$, which is $+1$ on the target state
and gives $\ket{Y}$ blocks the code-level magic distance $4$ (\cref{cor:bc-check-y}). The $X$ correction is kept in
the Pauli frame as before; as $XSX \propto S^{\dagger}$, it exchanges $S$ and $S^{\dagger}$ on the qubits it acts on.
Since the check operator of an $S$ block is a Pauli operator, its errors have a simpler structure than those of a $T$
block, and a circuit designed for $S$ blocks may well do better; we take the circuit of \cref{fig:double-check}
unchanged.

We have not sampled the gigaquop route with $\ket{Y}$ injected through the decoder and soft-output postselection. As on the megaquop
route, $\ket{Y}$ and $\ket{T}$ then run the same circuit up to $S$ in place of $T$, and differ in the input from
Stage~1 and in the failure criterion. On the megaquop route, $\ket{Y}$ has a higher Stage-1 keep rate $\eta$ and a
lower $p_{\mathrm{init}}$ than $\ket{T}$, and at the operating point needs fewer attempts per resource state
($A_T = 2.75$ against $2.92$) at a lower block error rate (\cref{subsec:sim-megaquop} and \cref{fig:route1-other}).
We therefore expect $S$ blocks on the gigaquop route to compare with $T$ blocks in the same way, with a slightly
higher retention and a slightly lower error rate, each counted under the failure criterion of its own state.

\section{Decoding the switching circuits}
\applabel{app:decoding}

This appendix describes how the shots of the two routes are sampled, decoded and postselected.
\Cref{app:sampling} describes the sampling and how the decoder enters it. \Cref{app:soft-screening} defines the soft
output on which the shots are postselected, our modification of the forced-gap postselection of
Ref.~\cite{Wills_2026_forced_gap}. \Cref{app:relay} describes the decoder, Relay-BP \cite{Muller_2025_relay_bp}, used
on both routes, and lists its parameters.

\subsection{Sampling and decoding}
\label[appendix]{app:sampling}

\textbf{Megaquop.} After Stage 1 the megaquop circuit contains no non-Clifford gates. Only Stage 1 is sampled at
exact $T$, with Clifft (\cref{app:stage1-sim}). Its output enters the switching circuit as a logical $\bar Z$ error
with probability $p_{\mathrm{init}}$ (\cref{app:noise}), and the switching circuit is sampled with Stim
\cite{Gidney_2021_stim} and decoded shot by shot.

\textbf{Gigaquop.} The global double check applies $T$ gates (\cref{app:double-check}), so the gigaquop circuit,
with the Stage-1 output entering as above, is sampled at exact $T$ with Magna \cite{Wang_2026_magna}. Magna simulates
Stim-style circuits with non-Clifford gates and supports classical control registers, calls to external decoders,
and postselection on detectors inside the circuit. We use these features in three passes, which together are
equivalent to calling the decoder inside the circuit. First, Magna samples the shots and applies the hard
postselection on the detectors of the two switching rounds and the double check. Second, the detector outcomes of
the kept shots are decoded in batches. Third, Magna replays each kept shot with the same random numbers and applies
the decoded Pauli correction through its classical control registers before the observables are read out. All three
passes run on NVIDIA A800 GPUs.

\textbf{Decoding model.} On the gigaquop route the baseline decode and the sector subproblems of
\cref{app:soft-screening} both use the detector error model of the Clifford surrogate, the same circuit with $S$ in
place of each $T$, as in the exact-$T$ simulations of Ref.~\cite{Chase_2026_clifft}. In the surrogate, the bookkeeping
of the noiseless reference qubits gives observable labels that differ by a flip of all $4\ell$ observables to some
pairs of faults that have the same detectors and are the same fault in the exact-$T$ circuit; the labels of each such
pair are made equal before decoding. This choice affects only the corrections the decoder
returns; the sampled outcomes, and hence the error rates, remain those of the exact-$T$ circuit.

\subsection{Soft-output postselection}
\label[appendix]{app:soft-screening}

This subsection defines the quantities used in the soft-output postselection of
\cref{subsec:decoding}. The augmented
confidence $\Delta^{\mathrm{aug}}$, a forced-gap margin in
log-likelihood units, is the \emph{soft output} of a shot. The postselection ranks shots by the score
$\Delta^{\mathrm{pen}}$, which subtracts from $\Delta^{\mathrm{aug}}$ a penalty on the decoder's
iteration count.

\textbf{The forced gap.}
A decoder returns a correction together with its logical class. Every class other than the decoded
one differs from it in at least one observable bit, so with $n_{\mathrm{obs}}$ observables the most probable
competing class can be sought with $n_{\mathrm{obs}}$ constrained decodes, one per bit, instead of
an enumeration of $2^{n_{\mathrm{obs}}}$ classes. %
In the forced-gap construction of
Ref.~\cite{Wills_2026_forced_gap} the $o$-th decode solves the original problem with the opposite
logical value appended as an extra check, and both these forced decodes and the unconstrained baseline decode use Relay-BP. A shot
whose baseline decode fails to converge gets the gap $0$, the smallest value the gap takes there, and is rejected at
every positive threshold.
The value $-\infty$ we assign such a shot below has the same meaning, the lowest confidence. A shot whose baseline
decode converges but whose
forced decodes all fail to converge gets the gap $+\infty$ and is accepted at every threshold. The appended row is a
nonlocal, high-weight check that can by itself impede an iterative decoder, and most Relay-BP legs of the forced
decodes fail to converge there; the accepted shots of gap $+\infty$ then set a floor on the logical error rate, and
Ref.~\cite{Wills_2026_forced_gap} suggests following Relay-BP with ordered-statistics decoding for the forced decodes.
We therefore solve the forced problems by belief propagation with ordered-statistics decoding (BP-OSD)
\cite{Panteleev_2021_bposd,Roffe_2020_bposd}, which returns a feasible candidate whenever the augmented system is
solvable, and give the lowest confidence to a shot for which no candidate is found.

\textbf{Observables and sectors.}
In the simulated switching circuits the $2\ell$ input blocks are loaded onto the $2\ell$ rings,
each with its logical qubit in a Bell pair with a noiseless reference qubit (\cref{app:noise}; cf.\ Refs.~\cite{Gidney_2025_yoked,Gidney_2025_yoked_data,Chen_2026_hlp}). The $4\ell$ logical observables are the correlators
$\bar{X}_{\beta i} X^{\mathrm{ref}}_{\beta i}$ and $\bar{Z}_{\beta i} Z^{\mathrm{ref}}_{\beta i}$, where
$\bar{X}_{\beta i}$ and $\bar{Z}_{\beta i}$ are the ring operators of \cref{subsec:bc-code} on the code the circuit ends on---the logical operators of the block loaded onto that ring, each read at the final boundary with a fixed ideal value. On the gigaquop route the ring
operators grow at the second switch from the $7$ qubits of a ring of $\mathrm{BC}(5,7)$ to the $13$ of
$\mathrm{BC}(5,13)$; since the Bell pairs on the fresh positions have $XX = ZZ = +1$, both have the same value, so
each observable is defined once, at the final boundary. A shot \emph{fails} when, after the decoder's correction, any of them differs
from its ideal value.
Each detector is built from $X$-type or $Z$-type checks, so detectors and observables split into two sectors (on the
gigaquop route after the restriction described below). The $X$ sector comprises
the detectors built from $X$-type checks and the $2\ell$ correlators
$\bar{X}_{\beta i} X^{\mathrm{ref}}_{\beta i}$, which $Z$-type faults trigger and flip, respectively; the $Z$ sector is defined
likewise with $X$ and $Z$ exchanged.

\textbf{Sector projection.}
The constrained subproblems below are solved by BP-OSD in each sector separately. Decoding the sectors separately
avoids the short cycles and degeneracies that $Y$ errors create in the joint Tanner graph of both sectors, which make
BP-OSD markedly less accurate on the joint graph than on the separate ones (Ref.~\cite{Beni_2025_tesseract},
Appendix~A).
The sector problem is the projection of the detector error model of the circuit (without error decomposition) onto the
sector: each mechanism keeps only its detectors and observables in the sector, and mechanisms that become identical
are merged into one, with probability $p + q - 2pq$ for two of probabilities $p$ and $q$. On the gigaquop route the
model is first restricted to the detectors after the hard-postselected part, dropping every mechanism that triggers a
hard-postselected detector, since these detectors are all zero in a kept shot. The result, for sector $P \in \{X, Z\}$, is the triple $(D_P, L_P, p_P)$ of the binary matrix $D_P$, with one row per detector of the sector and one column per mechanism, the binary matrix $L_P$, with one row per observable of the sector ($2\ell$ rows) and the same columns, and the mechanism probabilities $p_P$; the shot's syndrome restricted to the sector's detectors is $s_P$. A mechanism that acts
trivially on the sector drops out of it, and a mechanism that acts on both sectors enters each
through its projection, the correlation between the two parts being dropped. A mechanism that
triggers no detector of the sector but flips one of its observables stays as a column that is zero in $D_P$ and nonzero in $L_P$.

\textbf{Baseline decode and decoded class.}
The \emph{baseline decode} is a Relay-BP decode of the shot on the full, unprojected error model and the full detector set. It returns predicted flips of all $4\ell$ observables together with a convergence flag and the
iteration count, shared by both sectors. In each sector $P$,
the \emph{decoded class} $\lambda_P$ is the vector of predicted flips of the sector's $2\ell$
observables. Only $\lambda_P$, the convergence flag and the iteration count are taken from the baseline decode: its
correction is not scored, and the Relay-BP messages are not used as a confidence; the iteration count enters only the
postselection score $\Delta^{\mathrm{pen}}$ defined below.

\textbf{Constrained subproblems.}
Each sector is re-solved by BP-OSD \cite{Panteleev_2021_bposd,Roffe_2020_bposd} on systems that
append rows of $L_P$ to $D_P$, with $s_P$ on the detector rows.
The unknown $\mathbf e$ has one bit per column of $D_P$, set when that mechanism occurs, so that $D_P\mathbf e$ is its
syndrome and $L_P\mathbf e$ its observable flips. The \emph{pinned}
subproblem fixes the whole decoded class,
\[
  \begin{pmatrix} D_P \\ L_P \end{pmatrix} \mathbf{e} = \begin{pmatrix} s_P \\ \lambda_P \end{pmatrix},
\]
and its solution $\hat{\mathbf{e}}_P$, the most probable fault configuration that BP-OSD finds in the decoded class,
stands for that class in the scores below. For each observable $o$ of the sector
the \emph{forced} subproblem appends only row $o$ with the opposite value,
\[
  \begin{pmatrix} D_P \\ L_{P,o} \end{pmatrix} \mathbf{e} = \begin{pmatrix} s_P \\ 1 - \lambda_{P,o} \end{pmatrix},
\]
whose solution $\tilde{\mathbf{e}}_{P,o}$ is free in the other $2\ell-1$ bits, hence may lie in any class
that differs from $\lambda_P$ in bit $o$. %
Each solution $\mathbf{e}$ is scored by its log-prior
\[
  \Theta(\mathbf{e}) = \sum_k \mathbf{e}_k \ln\frac{p_k}{1-p_k},
\]
with $p_k$ the probability of mechanism $k$ of the sector, so that $\Theta(\mathbf{e}) - \Theta(\mathbf{e}') =
\ln[\Pr(\mathbf{e})/\Pr(\mathbf{e}')]$ is the log-likelihood ratio of two fault configurations of one sector.
Re-solving the decoded class as a pinned subproblem, instead of scoring the correction of the baseline decode, puts both scores on one likelihood scale: $\hat{\mathbf{e}}_P$ and $\tilde{\mathbf{e}}_{P,o}$ come from the same decoder and the same matrices up to the appended rows, rather than comparing a BP-OSD forced solution with a Relay-BP correction.

All subproblems use one BP-OSD configuration (called BP-OSD-CS30): ten iterations of
min-sum BP with unit scaling and, if BP does not satisfy the augmented syndrome,
combination-sweep OSD of order $30$, which uses the BP reliabilities and binary Gaussian
elimination to find a syndrome-consistent candidate. Every returned correction is checked
against the full augmented right-hand side, i.e.,\ the syndrome together with the pinned or
forced values (the \emph{feasibility check}), and a correction that fails is discarded.

\textbf{Forced-gap margin.}
Let $o = 1,\dots,2\ell$ label the observables of sector $P$, one forced subproblem for each. The
sector margin and the shot's reference confidence are
\[
  \Delta_P = \Theta(\hat{\mathbf{e}}_P) - \max_o \Theta(\tilde{\mathbf{e}}_{P,o}),
  \qquad
  \Delta = \min_P \Delta_P .
\]
The minimum over sectors is the margin of the joint model: treating the two projected models as independent, a full
solution scores the sum of its two sector scores, so an alternative that changes one sector $P$ and keeps the pinned
solution elsewhere differs from the decoded solution by $\Theta(\hat{\mathbf{e}}_P) - \Theta(\tilde{\mathbf{e}}_{P,o})$, and the best such
alternative, over all $P$ and $o$, gives $\min_P \Delta_P$.
The margin $\Delta_P$ is a configuration-level proxy for the log-odds of the decoded
class, approximate in two respects: it compares single solutions rather than summing the
probabilities of all solutions of each class, and BP-OSD solutions are not guaranteed to be
optimal, so a missed competitor makes $\Delta_P$ overestimate confidence. $\Delta_P$ can also be negative, when $\hat{\mathbf{e}}_P$ is itself not optimal and the search finds a more probable solution in another class.

\textbf{Augmented confidence.}
A forced BP-OSD solve need not find the most probable solution in the flipped class, so its score
$\Theta(\tilde{\mathbf{e}}_{P,o})$ can fall below that of the best alternative, and $\Delta_P$ then overestimates the
confidence. The postselection therefore acts on the augmented confidence $\Delta^{\mathrm{aug}}$, which modifies the
construction of Ref.~\cite{Wills_2026_forced_gap} in two ways: it splits the error model into the two sectors as
above, and it supplements each forced alternative by two further candidates, the best of the three replacing
$\Theta(\tilde{\mathbf{e}}_{P,o})$ in $\Delta_P$. The first candidate re-solves the pinned subproblem with bit $o$
flipped and the other bits held at their decoded values; this smaller search sometimes finds a more probable solution
than the forced subproblem does. The second adds to $\hat{\mathbf{e}}_P$ a
zero-detector mechanism of observable $o$---one that triggers no detector and flips that observable
alone---and is credited the score $\Theta(\hat{\mathbf{e}}_P) + \ln[p_{\mathrm{zd}}/(1-p_{\mathrm{zd}})]$,
with $p_{\mathrm{zd}}$ the largest probability among such mechanisms.
Should $\hat{\mathbf{e}}_P$ already contain the mechanism, removing it instead gives an alternative that
scores higher still, so the credited value is in either case a lower bound on the score of a
feasible alternative. Enlarging the candidate set can only raise the best alternative score, so
$\Delta^{\mathrm{aug}} \le \Delta$ shot by shot.

On the megaquop route these mechanisms are the kept-state errors: a logical $\bar{Z}$ of probability $p_{\mathrm{init}}$
on each input block, which flips the block's correlator $\bar{X}_{\beta i} X^{\mathrm{ref}}_{\beta i}$. Such an error
stands for a logical error of the magic state delivered by Stage 1 that its postselection missed. It is present before
the switching circuit begins and, being a logical operator, triggers none of its detectors, unlike the physical
depolarizing noise that the input stage also applies to the block qubits (\cref{app:noise}); no syndrome can therefore
rule it out. Every observable of the $X$ sector thus has one such mechanism, and the $Z$ sector has none. Whenever the
decoder's error model contains them ($p_{\mathrm{init}} > 0$), the second candidate bounds the $X$-sector margin---and,
through the minimum, the shot's confidence---by the log-odds cap
\[
  \Delta^{\mathrm{aug}} \le \ln\frac{1-p_{\mathrm{init}}}{p_{\mathrm{init}}},
\]
set by the kept-state error rate $p_{\mathrm{init}}$ of \cref{subsec:sim-stage1}; one such
mechanism in either sector would suffice. The cap states that a shot cannot be trusted more than its input state:
however clean its syndrome, the alternative in which the input carried such an error is $p_{\mathrm{init}}/(1 -
p_{\mathrm{init}})$ times as likely as the decoded solution. The reference confidence $\Delta$ obeys no such bound. On
the gigaquop route the global double check detects the kept-state errors (\cref{app:double-check}): each triggers a
detector of the double check, which is hard-postselected, so the sector models contain no zero-detector mechanism, the
second candidate never applies, and $\Delta^{\mathrm{aug}}$ has no such cap.

\textbf{Iteration penalty.}
The postselection ranks shots by
\[
  \Delta^{\mathrm{pen}} = \Delta^{\mathrm{aug}} - c_{\mathrm{it}}\,\bigl[\ln(1+n_{\mathrm{it}})\bigr]^{0.9},
  \qquad c_{\mathrm{it}} = 2.4,
\]
with $n_{\mathrm{it}}$ the total number of BP iterations of the shot's baseline decode, summed over its
legs.
The iteration count measures how hard the shot's syndrome is to decode. Measures of decoding difficulty have served as
postselection criteria before, such as the sizes of the error clusters formed by a clustering decoder
\cite{Lee_2026_cluster_postselection}; Ref.~\cite{Xie_2026_reweighting} compares several such criteria with its own
method.
In our tests we observed that shots whose baseline decode needs more iterations are more likely to end in a logical
error.
The coefficient $c_{\mathrm{it}} = 2.4$ and the exponent $0.9$ were chosen by a heuristic search.

\textbf{Failed decodes and cost.}
A shot is assigned the bottom of the confidence scale,
$\Delta = \Delta^{\mathrm{aug}} = \Delta^{\mathrm{pen}} = -\infty$, when its baseline decode does not
converge or when any pinned or forced subproblem fails its feasibility check.
Such a shot is rejected at every finite soft-output cutoff $\tau$. An augmenting re-solve
that fails its feasibility check merely contributes no candidate. Per distinct syndrome the soft-output postselection costs
one baseline decode and at most $2(1+4\ell)$ BP-OSD solves: in each sector one pinned, $2\ell$
forced and $2\ell$ augmenting subproblems. Shots with the same syndrome are decoded once, and the
sector subproblems are cached by the pair of sector syndrome and decoded class; BP-OSD is
deterministic, so the cache is exact.

\subsection{Relay-BP decoder}
\label[appendix]{app:relay}%
\label[appendix]{app:relay-params}

Relay-BP is a min-sum belief-propagation decoder with a memory
term: at each iteration every mechanism $k$ uses as its prior the sum of its initial prior, with weight
$1-\gamma_k$, and of its marginal after the previous iteration, with weight $\gamma_k$, its memory strength. Choosing the $\gamma_k$ at random,
negative values included, breaks the symmetric trapping sets that stall plain BP. A decode is a
chain of BP runs, called legs. The first leg has a common $\gamma_k = \gamma_0$; each later leg
starts from the final marginals of the previous one, with every $\gamma_k$ drawn independently
and uniformly from a fixed interval. A leg ends when its hard decision reproduces the syndrome
or when its iteration limit is reached. The chain stops after a given number of legs or after a given number of
converged legs and returns the converged solution $\mathbf{e}$ of largest log-prior
$\Theta(\mathbf{e})$, as in \cref{app:soft-screening} but over all mechanisms of the decoded model. The scaling factor $\alpha$ multiplies the magnitude of the
min-sum messages. The parameters of the two tasks are listed in \cref{tab:relay-params}, named as in the reference implementation accompanying Ref.~\cite{Muller_2025_relay_bp}.

Our decoder is based on version $0.2.2$ of that implementation; on the gigaquop route it runs as a GPU
reimplementation (\cref{app:sampling}). There it stops after $10^{4}$ iterations to bound the decoding time of the rare, slowly
converging shots, well short of the full schedule of
$60 + 500 \times 60 \approx 3 \times 10^{4}$ iterations in \cref{tab:relay-params}. A stopped decode that has already
found a solution counts as converged and returns, as above, the solution found of largest log-prior; one that has found
none is recorded as not converged and is rejected by the soft-output postselection at every cutoff (\cref{app:soft-screening}).
Stopped decodes are rare, of order $10^{-7}$ per shot, and about a third of them have found no solution.

\begin{table}[ht]
\caption{Relay-BP parameters of the two decoding tasks, on $\mathrm{BC}(3,7)$ ($42$ qubits) and on
$\mathrm{BC}(5,13)$ ($130$ qubits), used in the formal samples of \cref{subsec:sim-megaquop,subsec:sim-gigaquop}.}
\label{tab:relay-params}
\begin{ruledtabular}
\footnotesize
\begin{tabular}{llcc}
Parameter & Role & $\mathrm{BC}(3,7)$ & $\mathrm{BC}(5,13)$ \\
\colrule
$\alpha$ & min-sum scaling & $1.15$ & $0.85$ \\
$\gamma_0$ & first-leg memory & $0.2$ & $0.2$ \\
$[\gamma_{\min}, \gamma_{\max}]$ & later-leg range of $\gamma_k$ & $[-0.24,0.54]$ & $[-0.24,0.48]$ \\
\texttt{pre\_iter} & first-leg iterations & $40$ & $60$ \\
\texttt{num\_sets} & maximum later legs & $500$ & $500$ \\
\texttt{set\_max\_iter} & iterations per later leg & $80$ & $60$ \\
\texttt{stop\_nconv} & converged legs to stop & $5$ & $5$ \\
\end{tabular}
\end{ruledtabular}
\end{table}

\section{Proofs for batched code switching}
\applabel{app:batched-switching}

This appendix proves \cref{thm:bcs-existence,thm:bcs-distance} of \cref{sec:batched-switching} and the case $m = 7$. All
statements are code-level, as in \cref{app:window}: errors are Pauli errors on the data qubits and the
measurements of the switching round are ideal; as in Ref.~\cite{Xu_2025_batched}, the measurement errors of that
round are left to its batched syndrome extraction, adopted unchanged. Throughout, the \emph{old code} is $\mathrm{BC}(\ell_1,m)$ and the \emph{new code} is $\mathrm{BC}(\ell_2,m)$; on the grid of \cref{sec:batched-switching} the old blocks are its columns and the new blocks are its rows. We fix the notation, reduce $d_{\mathrm{switch}}$ to a binary
problem, and collect the algebra that holds for every ring size. The stabilizers of one code are parametrized by their
coefficients on the generators $\gamma_i$ (\cref{app:bcs-setup}); \cref{lem:bcs-field} reads these coefficients back from the
rings, and \cref{lem:bcs-contraction} applies this to the grid, the reduction shared by the
lower bounds on $d_{\mathrm{switch}}$ for $m = 13$ and for $m = 7$. We then prove the existence, determine the switching
distance for $m = 13$, and treat $m = 7$.

\subsection{Construction and algebraic tools}
\label[appendix]{app:bcs-setup}

\textbf{The check rows as ring vectors.} The ring polynomials $R_m$, $f^{*}$, $\pi$, $\Sigma$, $a_0$, $a_1$, the pairing on a ring, and the supports $c$ of $\mathrm{BC}(\ell,m)$ are those of the Notation. The check row
$\mathrm{row}_m(i,0)$ is the vector $\gamma_i$ supported on the \emph{footprint}
$\mathcal{F}_i := \{(1,i-1), (0,i), (1,i), (0,i+1)\}$ (\cref{lem:nl-footprint}), with entries
\begin{equation}
\gamma_i = \begin{pmatrix} a_1^{*} \\ a_0 \\ a_0^{*} \\ a_1 \end{pmatrix}
= \begin{pmatrix} y^{-2} + y^{-4} \\ 1 + y^{3} \\ 1 + y^{-3} \\ y^{2} + y^{4} \end{pmatrix}
\begin{array}{l} \text{on ring } (1,i-1), \\ \text{on ring } (0,i), \\ \text{on ring } (1,i), \\ \text{on ring } (0,i+1), \end{array}
\label{eq:bcs-generator}
\end{equation}
and $0$ on every other ring; further $\mathrm{row}_m(i,j) = y^j \gamma_i$. The stabilizer space of one Pauli type is
$M_\ell := \sum_i R_m\, \gamma_i$, the span of all the checks $y^j\gamma_i$, that is, the image of the map $\iota_\ell \colon R_m^{\ell} \to R_m^{2\ell}$,
$h \mapsto \sum_i h_i\, \gamma_i$, from coefficients to supports. Here $h = (h_i)$ has one coefficient $h_i \in R_m$ for each $\gamma_i$, where $h_i$ is a polynomial in $y$ over $\mathbb{F}_2$ modulo $y^m-1$, and the coefficient of $y^k$ in $h_i$ says whether $\gamma_i$ is placed at shift $k$. The centralizer of $M_\ell$ is $\mathcal{C}_\ell := M_\ell^{\perp}$.

\textbf{The grid.} A support on the $4\ell_1\ell_2m$ qubits $(r_1,r_2,j)$ of
\cref{sec:batched-switching} is a matrix $E = (E_{r_1,r_2}) \in R_m^{2\ell_1 \times 2\ell_2}$, $E_{r_1,r_2}$ the content of
ring $(r_1,r_2)$, and $\operatorname{wt} E := \sum \operatorname{wt} E_{r_1,r_2}$. Its column $E_{\cdot,r_2} \in R_m^{2\ell_1}$ lies on old block
$r_2$, a copy of $\mathrm{BC}(\ell_1,m)$. A support
$f$ of the new code in its own positions sits at $\varphi(f)(y) := f(y^{\sigma})$, and its row
$E_{r_1,\cdot} \in R_m^{2\ell_2}$ lies on new block $r_1$, a copy of $\varphi(\mathrm{BC}(\ell_2,m))$. The map
$\varphi$, applied entrywise, permutes positions, so it preserves weight, parity, and pairing, and
$\varphi(y f) = y^{\sigma}\varphi(f)$ with $y^{\sigma}$ generating all cyclic shifts, as $\gcd(\sigma, m) = 1$; hence $M_{\ell_2}' := \varphi(M_{\ell_2})$
is again closed under cyclic shifts and $\mathcal{C}_{\ell_2}' := \varphi(\mathcal{C}_{\ell_2}) = M_{\ell_2}'^{\perp}$.
We define
\begin{equation}
\begin{aligned}
\mathcal{S}_1 &:= \{E \colon E_{\cdot,r_2} \in M_{\ell_1} \,\forall r_2\}, \\
\mathcal{S}_2 &:= \{E \colon E_{r_1,\cdot} \in M_{\ell_2}' \,\forall r_1\}, \\
I &:= \mathcal{S}_1 \cap \mathcal{S}_2, \\
W &:= \mathcal{S}_1 + \mathcal{S}_2,
\end{aligned}
\label{eq:bcs-spaces}
\end{equation}
the stabilizer spaces of the old and the new code, their intersection, and their sum, all with the same
supports on both Pauli types. Finally $\pi(E) := (\pi(E_{r_1,r_2})) \in \mathbb{F}_2^{2\ell_1 \times 2\ell_2}$, the parity $\pi$ applied entrywise, collects the
ring parities, a vector; $\pi(E) = \mathbf{0}$ means that $E$ is even on every ring.

\textbf{Reduction of the switching distance.} With the old blocks in arbitrary logical states, the input
stabilizers are the stabilizers of the old code, on both Pauli types, so the common stabilizer of
\cref{eq:switch-distance} is $I$ on each type, and modulo phases $\mathcal{G}$ consists of the $X(e)Z(e')$ with
$e, e' \in W$. The self-dual reduction of \cref{app:window} applies verbatim: $X(e)Z(e')$ is undetectable if and
only if $e, e' \perp I$, harmful if and only if $e \notin W$ or $e' \notin W$, and its weight is at least that of
either part. For $m$ odd with $5 \nmid m$, the old and the new code satisfy the hypotheses of
\cref{lem:window-center} on the $4\ell_1\ell_2$ rings of the grid: their check rows have even weight on every ring
(\cref{eq:nl-even}; $\varphi$ permutes positions within a ring), and
$\mathcal{S}_1$, $\mathcal{S}_2$ each have rank $2\ell_1\ell_2(m-1)$ (\cref{lem:rank}) on $4\ell_1\ell_2 m$ qubits.
So $W^{\perp} = I \oplus \Sigma\,\mathbb{F}_2^{2\ell_1 \times 2\ell_2}$, where $\Sigma v$, for $v$ with one bit $v_r$ per ring $r$, has content $v_r\Sigma$
on ring $r$, and these form the span $\Pi$ of the ring operators in \cref{lem:window-center}; that is, $W$ is the set of $E \perp I$ with
$\pi(E) = \mathbf{0}$. The ring operators commute with $I$, and $\Sigma$ has odd weight, so
\begin{equation}
E \perp I \iff E + \Sigma\,\pi(E) \in W,
\label{eq:bcs-grid}
\end{equation}
with $\pi(E)$ arbitrary. Physically, $E$ is the original error and $\pi(E)$ is its logical class: entry $(r_1,r_2)$
records whether $E$ acts as the ring operator of ring $(r_1,r_2)$ on that ring's logical qubit. The support $\Sigma\,\pi(E)$ is
that of the ring operators this class predicts, and \cref{eq:bcs-grid} says that removing them from an undetectable error
leaves an element of $W$, which is harmless. So $\pi(E) \neq \mathbf{0}$ means that at least one logical error has occurred. Hence
\begin{equation}
d_{\mathrm{switch}} = \min\{\,\operatorname{wt} E : E \perp I,\ \pi(E) \neq \mathbf{0}\,\},
\label{eq:bcs-dsw}
\end{equation}
a minimum over binary supports.

\textbf{Parity and the inverse of $\theta$.} For odd $m$, $\Sigma f = \pi(f)\Sigma$ for every $f \in R_m$, so
$(1+\Sigma)f = f + \pi(f)\Sigma$. Hence $(1+\Sigma)f = 0$ if and only if $f \in \{0, \Sigma\}$, and multiplication by $1+\Sigma$ is
the identity on the even part ($\pi(f) = 0$). The element $\theta := a_0a_0^{*} + a_1a_1^{*} = y^{-3}(1+y)(1+y^{5})$ of \cref{eq:rank-det},
needed below, is not invertible, as $\theta\Sigma = 0$, but has an inverse $\theta^{+}$ on the even part when $5 \nmid m$:
\begin{equation}
\theta\theta^{+} = 1+\Sigma.
\label{eq:bcs-theta-inverse}
\end{equation}
Indeed, $y^{3}\theta = (1+y)(1+y^{5})$ is coprime to $\Sigma$, as $\Sigma$ does not vanish at $y = 1$ ($m$ is odd) and
$\gcd(1+y^{5}, 1+y^{m}) = 1+y^{\gcd(5,m)} = 1+y$; so $\xi\,y^{3}\theta + \zeta\Sigma = 1$ for some polynomials $\xi$, $\zeta$, and the even element
$\theta^{+} := (1+\Sigma)y^{3}\xi$ satisfies $\theta\theta^{+} = (1+\Sigma)(1+\zeta\Sigma) = 1+\Sigma$, as $\Sigma^{2} = \Sigma$. This inverse is unique on the
even part; explicitly, $\theta^{+} = y^{2}+y^{5}$ for $m = 7$ and
$\theta^{+} = y^{2}+y^{3}+y^{4}+y^{6}+y^{7}+y^{9}+y^{10}+y^{11}$ for $m = 13$, both even, as direct multiplication confirms.

\textbf{Coefficients.} Interface $i$ is the pair of rings
$\{(0,i), (1,i-1)\}$, as in \cref{app:window}: only $\gamma_{i-1}$ and $\gamma_i$ touch these two rings, and for $\ell \ge 2$ distinct
interfaces are disjoint and cover all rings. Let $h = (h_i) \in R_m^{\ell}$ be coefficients and $c = \iota_\ell h = \sum_i h_i\gamma_i$ the support they give. By
\cref{eq:bcs-generator}, only $h_{i-1}\gamma_{i-1}$ and $h_i\gamma_i$ reach the two rings of interface $i$, and the product $h_i a_0$ is the sum of the copies of $a_0$ shifted by $k$, one for each term $y^k$ of $h_i$, where copies that overlap cancel modulo $2$:
\begin{equation}
c_{(0,i)} = h_{i-1}a_1 + h_i a_0, \qquad c_{(1,i-1)} = h_{i-1}a_0^{*} + h_i a_1^{*}.
\label{eq:bcs-interface}
\end{equation}
This is a $2 \times 2$ system in $(h_{i-1}, h_i)$ of determinant $\theta = a_0a_0^{*} + a_1a_1^{*}$. Multiplying the first equation by $a_0^{*}$
and the second by $a_1$ and adding cancels $h_{i-1}$, since $a_1a_0^{*} + a_0^{*}a_1 = 0$, and leaves $a_0^{*}c_{(0,i)} + a_1 c_{(1,i-1)} = \theta h_i$. This reads $h_i$ back from interface $i$ alone.
The next lemma turns this read-back into an $R_m$-linear projection onto $M_\ell$.

\begin{lemma}[Generators]
\label{lem:bcs-field}
Let $m$ be odd with $5 \nmid m$ and $\ell \ge 2$, and let $\iota_\ell^{+} \colon R_m^{2\ell} \to R_m^{\ell}$ be the map that reads coefficients back from a support $c = (c_{(\beta,i)})$,
with $(\iota_\ell^{+} c)_i := \theta^{+}\,(a_0^{*} c_{(0,i)} + a_1\, c_{(1,i-1)})$. Then:
\begin{itemize}
\item[(i)] $\iota_\ell^{+}\iota_\ell\, h = (1+\Sigma)h$, and $\iota_\ell\iota_\ell^{+}$ is an
$R_m$-linear projection of $R_m^{2\ell}$ onto $M_\ell$;
\item[(ii)] $\mathcal{C}_\ell = M_\ell \oplus \Sigma\,\mathbb{F}_2^{2\ell}$, stabilizers plus products of ring operators;
in particular the logical class of $c \in \mathcal{C}_\ell$ is $\pi(c)$, and $c \in M_\ell$ if and only if $c$ is even on every ring.
\end{itemize}
\end{lemma}

\begin{proof}
(i) Let $h \in R_m^{\ell}$ and $c = \iota_\ell h$. By the paragraph on coefficients,
$a_0^{*}c_{(0,i)} + a_1 c_{(1,i-1)} = \theta h_i$. Multiplying by $\theta^{+}$ and using \cref{eq:bcs-theta-inverse} gives
$(\iota_\ell^{+}\iota_\ell\, h)_i = \theta^{+}\theta h_i = (1+\Sigma)h_i$, the first identity.

For the second, the entries of $\gamma_i$ are even, so $\Sigma\gamma_i = 0$, and therefore
\begin{equation*}
\iota_\ell\iota_\ell^{+}c = \iota_\ell\bigl((1+\Sigma)h\bigr) = \iota_\ell h + \sum_i h_i\,\Sigma\gamma_i = c.
\end{equation*}
So $\iota_\ell\iota_\ell^{+}$ fixes every element of $M_\ell$, and its image lies in $M_\ell$, the image of $\iota_\ell$:
it is a projection onto $M_\ell$. It is $R_m$-linear because $\iota_\ell$ and $\iota_\ell^{+}$ act by multiplication
with elements of $R_m$.

(ii) The stabilizer group of $\mathrm{BC}(\ell,m)$ satisfies the
hypotheses of \cref{lem:window-center} (\cref{cor:nl-ring-parity,lem:rank}), whose part (i), with $\Pi = \Sigma\,\mathbb{F}_2^{2\ell}$, is
$\mathcal{C}_\ell = M_\ell \oplus \Sigma\,\mathbb{F}_2^{2\ell}$. Write $c \in \mathcal{C}_\ell$ as $c = c_0 + \Sigma v$ with
$c_0 \in M_\ell$. Since $\pi(c_0) = \mathbf{0}$ by \cref{eq:nl-even} and $\pi(\Sigma v) = v$ as $m$ is odd, $v = \pi(c)$:
the logical class of $c$ is $\pi(c)$, and $c \in M_\ell$ if and only if $c$ is even on every ring.
\end{proof}

\textbf{Example.} Take $\ell = 3$, with rows and columns ordered $(0,0), (1,0), (0,1), (1,1), (0,2), (1,2)$. Then
\begin{equation*}
\iota_\ell = \begin{pmatrix} \gamma_0 & \gamma_1 & \gamma_2 \end{pmatrix}
= \begin{pmatrix}
a_0 & 0 & a_1 \\
a_0^{*} & a_1^{*} & 0 \\
a_1 & a_0 & 0 \\
0 & a_0^{*} & a_1^{*} \\
0 & a_1 & a_0 \\
a_1^{*} & 0 & a_0^{*}
\end{pmatrix},
\end{equation*}
\begin{equation*}
\iota_\ell^{+} = \theta^{+}
{\setlength{\arraycolsep}{4pt}
\begin{pmatrix}
a_0^{*} & 0 & 0 & 0 & 0 & a_1 \\
0 & a_1 & a_0^{*} & 0 & 0 & 0 \\
0 & 0 & 0 & a_1 & a_0^{*} & 0
\end{pmatrix}}.
\end{equation*}
Now let $m = 7$ and $h = (1,1,0)$, so that $c = \gamma_0 + \gamma_1$. We read $h_1$ from the two
rings of interface $1$, using only their contents,
\begin{align*}
c_{(0,1)} &= a_1 + a_0 = 1 + y^{2} + y^{3} + y^{4},\\
c_{(1,0)} &= a_0^{*} + a_1^{*} = 1 + y^{3} + y^{4} + y^{5}.
\end{align*}
With $a_0^{*} = 1 + y^{4}$ and $a_1 = y^{2} + y^{4}$, the two products are
\begin{align*}
a_0^{*}c_{(0,1)} &= y + y^{2} + y^{3} + y^{6},\\
a_1 c_{(1,0)} &= y + y^{4} + y^{5} + y^{6},
\end{align*}
and their sum is $y^{2} + y^{3} + y^{4} + y^{5} = \theta = \theta h_1$, so the two rings of interface $1$ alone give back $h_1 = 1$ (or equally $h_1 + \Sigma$, which gives the same
support: the checks of a BC code are redundant, with $\Sigma\gamma_i = 0$, \cref{lem:rank}).

The lemma holds for the new code in its physical positions, as $\varphi$ is an automorphism of $R_m$ that fixes
$\Sigma$: with $\varphi$ applied to the matrix entries, $M_{\ell_2}'$ is the image of $\iota_2' := \varphi(\iota_{\ell_2})$,
$\iota_2'^{+} := \varphi(\iota_{\ell_2}^{+})$ satisfies $\iota_2'^{+}\iota_2' = 1+\Sigma$, and
$\mathcal{C}_{\ell_2}' = M_{\ell_2}' \oplus \Sigma\,\mathbb{F}_2^{2\ell_2}$. We write $\iota_1 := \iota_{\ell_1}$ and treat $\iota_1$,
$\iota_2'$, and their left inverses as matrices over $R_m$, acting on the columns of a support $E$ from the left
and on its rows from the right through the transpose.

The lower bounds are proofs by contradiction: they start from an error with $E \perp I$ and $\pi(E) \neq \mathbf{0}$ whose weight is assumed to be below the claimed distance, and the counting that follows shows that no such error exists. By \cref{eq:bcs-grid}, $E' := E + \Sigma\,\pi(E)$ lies in $W = \mathcal{S}_1 + \mathcal{S}_2$, and the projection of
\cref{lem:bcs-field}(i), applied to each column of $E'$, splits it into a part whose columns are old stabilizers and a part whose rows are new stabilizers. Shifting each row of $E$
according to a suitable logical support of the old code and adding the rows then cancels the old stabilizers and gives a support of
the new code that is no heavier and has a known logical class:

\begin{lemma}[Contraction]
\label{lem:bcs-contraction}
Let $m$ be odd with $5 \nmid m$, $\ell_1, \ell_2 \ge 2$, $\gcd(\sigma, m) = 1$, $d_1 := d(\ell_1, m)$, and
$d_2 := d(\ell_2, m)$. Let $E \perp I$ with $\pi(E) \neq \mathbf{0}$ and $\operatorname{wt} E < \min\{d_1, d_2\}$. Then:
\begin{itemize}
\item[(i)] $E + \Sigma\,\pi(E) = A + B$, where every column of $A$ lies in $M_{\ell_1}$, every row of $B$ lies in $M_{\ell_2}'$, $B$ is
not the zero matrix, and $B$ vanishes on every empty column of $E$, that is, a column with no qubit of $E$;
\item[(ii)] if some $u \in \mathcal{C}_{\ell_1}$ has exactly one qubit on each of its $2\ell_1$ rings $r_1 = (\beta,i)$, namely, every
$u_{r_1}$ is a monomial, then every column of $E$ holds an even number of qubits in total over its $2\ell_1$ rings.
\end{itemize}
\end{lemma}

\begin{proof}
(i) Let $Q := \iota_1\iota_1^{+}$, the $2\ell_1 \times 2\ell_1$ matrix over $R_m$ that projects onto $M_{\ell_1}$
(\cref{lem:bcs-field}(i)), act column by column on $E' := E + \Sigma\,\pi(E)$,
\begin{equation*}
(QE')_{r_1,r_2} = \sum_{r_1'} Q_{r_1,r_1'}\, E'_{r_1',r_2}.
\end{equation*}
Put $A := QE'$, whose columns lie in $M_{\ell_1}$, and $B := E' + A$.

We show that the rows of $B$ lie in $M_{\ell_2}'$. The map $F \mapsto F + QF$ sends $E'$ to $B$. It vanishes on
$\mathcal{S}_1$, as $Q$ fixes every column in $M_{\ell_1}$. It maps $\mathcal{S}_2$ into itself: row $r_1$ of $QF$ is
$\sum_{r_1'} Q_{r_1,r_1'} F_{r_1',\cdot}$, and each entry $Q_{r_1,r_1'}$ is a polynomial in $y$, so this is a sum of cyclic
shifts of rows of $F$, which stays in $M_{\ell_2}'$ as $M_{\ell_2}'$ is closed under cyclic shifts and sums. Since $E'$
lies in $W = \mathcal{S}_1 + \mathcal{S}_2$ by \cref{eq:bcs-grid}, $B$ lies in $\mathcal{S}_2$.

Finally, we show that $B$ vanishes on the empty columns of $E$ but is not zero. An empty column of $E$ has parity zero on all its
rings, so it is also empty in $E'$, hence in $A = QE'$ and in $B = E' + A$. If $B = 0$, then $E' = A$, so every column of
$E = E' + \Sigma\,\pi(E)$ lies in $\mathcal{C}_{\ell_1}$; its weight is below $d_1$, so it is an old stabilizer, even on every ring
(\cref{lem:bcs-field}(ii)), and $\pi(E) = \mathbf{0}$, a contradiction.

(ii) We fold the $2\ell_1$ rows of $E$, each a vector in $R_m^{2\ell_2}$ with one polynomial per ring of a new block, into a
single such vector. It is an auxiliary vector, not an error on the grid, and its logical class in the new code will turn out to be
the column parity of $E$. Let $u_{r_1}^{*}$ be the reciprocal of $u_{r_1}$, again a monomial, and put
\begin{equation*}
u^{*\mathsf{T}} E := \sum_{r_1} u_{r_1}^{*} E_{r_1,\cdot} \in R_m^{2\ell_2}.
\end{equation*}
Multiplying by $u_{r_1}^{*}$ shifts all rings of row $r_1$ cyclically by one amount, and adding the rows can only cancel
qubits, so $\operatorname{wt}(u^{*\mathsf{T}} E) \le \operatorname{wt} E < d_2$. By (i), $E = A + B + \Sigma\,\pi(E)$; we take the
three parts in turn.

The part from $A$ vanishes. With $[\cdot]_0$ the coefficient of $y^{0}$ (Notation), the coefficient of $y^s$ in its entry $r_2$ is
\begin{align*}
\Bigl[y^{-s}\sum_{r_1} u_{r_1}^{*} A_{r_1,r_2}\Bigr]_0
&= \sum_{r_1} \bigl[A_{r_1,r_2}\, (y^s u_{r_1})^{*}\bigr]_0\\
&= \bigl\langle A_{\cdot,r_2},\, y^s u \bigr\rangle = 0,
\end{align*}
as $A_{\cdot,r_2} \in M_{\ell_1}$ and $y^s u \in \mathcal{C}_{\ell_1} = M_{\ell_1}^{\perp}$.

The part from $B$, a sum of cyclic shifts of rows of $B$, lies in $M_{\ell_2}'$.

The part from $\Sigma\,\pi(E)$ collects ring operators. As $u_{r_1}^{*}$ is a monomial, $u_{r_1}^{*}\Sigma = \Sigma$, so its entry
$r_2$ is $\Sigma\, v_{r_2}$ with
\begin{equation*}
v_{r_2} := \sum_{r_1} \pi(E_{r_1,r_2}) \in \mathbb{F}_2,
\end{equation*}
the parity of the number of qubits in column $r_2$ of $E$.

Together, $u^{*\mathsf{T}} E = u^{*\mathsf{T}} B + \Sigma\,v$ lies in $\mathcal{C}_{\ell_2}' = M_{\ell_2}' \oplus \Sigma\,\mathbb{F}_2^{2\ell_2}$,
with logical class $v$ (\cref{lem:bcs-field}(ii) for the new code). Its weight is below $d_2$, so it is a new stabilizer and
$v = \mathbf{0}$: every column of $E$ holds an even number of qubits.
\end{proof}
\subsection{Existence}
\label[appendix]{app:bcs-existence}

{\renewcommand\therestatedthm{\ref{thm:bcs-existence}}\renewcommand\theHrestatedthm{r\ref{thm:bcs-existence}}%
\begin{restatedthm}[restated]
Let $m$ be odd with $5 \nmid m$, $\ell_1, \ell_2 \ge 2$, and $\gcd(\sigma, m) = 1$. Then:
\begin{itemize}
\item[(i)] the $4\ell_1\ell_2$ ring-operator pairs $(\bar X_{r_1,r_2}, \bar Z_{r_1,r_2}) = (X^{\otimes m}, Z^{\otimes m})$ on ring
$(r_1,r_2)$ form a symplectic basis of the logical operators of both the old and the new code;
\item[(ii)] measuring the new checks on a code state of the old code leaves every ring's logical qubit unchanged, with
the outcomes tracked as the Pauli frame; read block by block, logical qubit
$r_1$ of old block $r_2$ becomes logical qubit $r_2$ of new block $r_1$;
\item[(iii)] every product of new checks that commutes with the old stabilizers is itself an old stabilizer; hence, with the
old blocks in arbitrary logical states, the common stabilizer $I$ of
\cref{eq:switch-distance} is, on each Pauli type, the intersection of the stabilizer spaces of the two codes; it is
spanned over $R_m$ by the outer products of an old-block and a new-block check vector and has dimension
$(m-1)\ell_1\ell_2$, that is, $12\ell_1\ell_2$ for $m = 13$.
\end{itemize}
\end{restatedthm}}

\begin{proof}[Proof of \cref{thm:bcs-existence}]
(i) The checks of both codes have weight $0$ or $2$ on every ring, so \cref{lem:nl-ringops} applies: distinct rings
are disjoint, $\langle \Sigma, \Sigma \rangle = m \equiv 1$, and both codes encode
$2\ell_2 \cdot 2\ell_1 = 4\ell_1\ell_2$ logical qubits (\cref{lem:rank}), so the $4\ell_1\ell_2$ ring-operator pairs are a
symplectic basis of each.

(ii) By (i) and \cref{prop:nl-ringwise}, measuring the new checks acts as the identity on the logical qubit of
every ring and ends in the new code, with signs set by the outcomes and tracked as the Pauli frame
(\cref{app:switch-noiseless}). Ring $(r_1, r_2)$ is ring $r_1$ of old block $r_2$ and ring $r_2$ of new block $r_1$,
which gives the transposition.

(iii) By the proof of (i), the two codes satisfy the hypotheses of \cref{lem:window-center} on the $4\ell_1\ell_2$ rings
of the grid, whose part (i) gives $\mathcal{S}_1^{\perp} = \mathcal{S}_1 \oplus \Pi$, with $\Pi$ the span of the ring
operators. Let $E \in \mathcal{S}_2$ commute with the old stabilizers, $E \in \mathcal{S}_1^{\perp}$, and write
$E = E_1 + \rho$ with $E_1 \in \mathcal{S}_1$ and $\rho \in \Pi$. The checks of both codes are even on every ring, hence
so are $E$ and $E_1$, and so is $\rho$; a nonzero product of ring operators fills some ring, of odd size $m$, so
$\rho = 0$ and $E \in \mathcal{S}_1$.
With arbitrary logical states in the old blocks, a product of new checks has a determined outcome only if it commutes
with the old stabilizers, so the determined products are exactly those in $\mathcal{S}_1$, and the common stabilizer is
$\mathcal{S}_1 \cap \mathcal{S}_2 = I$ on each type.

By \cref{lem:bcs-field}(i), $\iota_1\iota_1^{+}$ fixes exactly $M_{\ell_1}$ and $\iota_2'\iota_2'^{+}$ exactly $M_{\ell_2}'$; the first
acts on columns and the second, transposed, on rows:
\begin{align*}
E \in \mathcal{S}_1 &\iff \iota_1\iota_1^{+}E = E,\\
E \in \mathcal{S}_2 &\iff E\,\iota_2'^{+\mathsf{T}}\iota_2'^{\mathsf{T}} = E.
\end{align*}
Applying both to $E \in I$ gives
\begin{equation*}
E = \iota_1\iota_1^{+}E\,\iota_2'^{+\mathsf{T}}\iota_2'^{\mathsf{T}} = \iota_1 L\, \iota_2'^{\mathsf{T}},
\qquad L := \iota_1^{+}E\,\iota_2'^{+\mathsf{T}};
\end{equation*}
conversely the columns of $\iota_1 L\, \iota_2'^{\mathsf{T}}$ lie in $M_{\ell_1}$
and its rows in $M_{\ell_2}'$. Thus $I = \{\iota_1 L\, \iota_2'^{\mathsf{T}} : L \in R_m^{\ell_1 \times \ell_2}\}$, the
$R_m$-span of the products $\gamma_i\,\varphi(\tilde\gamma_j)^{\mathsf{T}}$ of a generator $\gamma_i$ of $M_{\ell_1}$ and a
generator $\tilde\gamma_j$ of $M_{\ell_2}$.

The map $L \mapsto \iota_1 L\, \iota_2'^{\mathsf{T}}$ is $\mathbb{F}_2$-linear and onto $I$, and its domain
$R_m^{\ell_1 \times \ell_2}$ has dimension $m\ell_1\ell_2$ over $\mathbb{F}_2$, so by the rank--nullity theorem $\dim I$ is
$m\ell_1\ell_2$ minus the dimension of its kernel. To find the kernel, multiply by $\iota_1^{+}$ on the left and by
$\iota_2'^{+\mathsf{T}}$ on the right:
\begin{align*}
\iota_1^{+}\bigl(\iota_1 L\, \iota_2'^{\mathsf{T}}\bigr)\iota_2'^{+\mathsf{T}}
&= (\iota_1^{+}\iota_1)\, L\, (\iota_2'^{+}\iota_2')^{\mathsf{T}}\\
&= (1+\Sigma)^{2} L = (1+\Sigma)L,
\end{align*}
as $\Sigma^2 = \Sigma$. So every $L$ in the kernel has $(1+\Sigma)L = 0$, that is, entries in $\{0, \Sigma\}$; conversely, every
such $L$ is $\Sigma L_0$ with $L_0$ over $\mathbb{F}_2$, and $\iota_1 \Sigma L_0\, \iota_2'^{\mathsf{T}} = 0$, as
$\Sigma\iota_1 = 0$, the entries of $\iota_1$ being even.
The kernel is therefore $\Sigma\,\mathbb{F}_2^{\ell_1 \times \ell_2}$, of dimension $\ell_1\ell_2$, and $\dim I = m\ell_1\ell_2 - \ell_1\ell_2 = (m-1)\ell_1\ell_2$.
\end{proof}

\subsection{Switching distance for \texorpdfstring{$m = 13$}{m = 13}}
\label[appendix]{app:bcs-distance}

\textbf{Ring size thirteen.} In this subsection $m = 13$, and $R_{\mathrm{ev}} \subseteq R_{13}$ is the even part, the set of even
elements. Every $f \in R_{13}$ splits as $f = \pi(f)\Sigma + (1+\Sigma)f$ with $(1+\Sigma)f \in R_{\mathrm{ev}}$, as in the paragraph on parity in
\cref{app:bcs-setup}, so the content $f$ of a ring is fixed by its parity and its even part $(1+\Sigma)f$. The ring holds a single qubit,
$f = y^{j}$, if and only if $f$ is odd and $(1+\Sigma)f = y^{j} + \Sigma = y^{j}(1+\Sigma)$, a translate of $1+\Sigma$.

For $m = 13$, $\Sigma$ is irreducible over $\mathbb{F}_2$, and $R_{\mathrm{ev}}$ is a field with identity element
$1+\Sigma$. Indeed $1+\Sigma$ acts as the identity on $R_{\mathrm{ev}}$, and $R_{\mathrm{ev}}$ has no zero divisors: the even elements are the
multiples of $1+y$, which is coprime to $\Sigma$, so if $f = (1+y)f_1$ and $g = (1+y)g_1$ have $fg = 0$, then $\Sigma$
divides $f_1g_1$, hence $f_1$ or $g_1$, and $f$ or $g$ is a multiple of $(1+y)\Sigma = 1+y^{13}$, that is, $0$. So
multiplication by a nonzero $f \in R_{\mathrm{ev}}$ is injective on the finite set $R_{\mathrm{ev}}$, hence onto, and $f$ has an inverse $f^{-1} \in R_{\mathrm{ev}}$
with $ff^{-1} = 1+\Sigma$.

We now set up the linear algebra used below: division by nonzero even elements, and unique coefficients $h_i$.
The entries of every $\gamma_i$ are even, so $M_\ell \subseteq R_{\mathrm{ev}}^{2\ell}$ is a vector space over $R_{\mathrm{ev}}$. As $\Sigma\gamma_i = 0$,
$\iota_\ell h = \iota_\ell (1+\Sigma)h$, and by \cref{lem:bcs-field}(i) $\iota_\ell^{+}\iota_\ell$ is the identity on $R_{\mathrm{ev}}^{\ell}$; so
$h \mapsto \sum_i h_i\gamma_i$ is a bijection $R_{\mathrm{ev}}^{\ell} \to M_\ell$, and $\gamma_0, \ldots, \gamma_{\ell-1}$ is a basis of
$M_\ell$ over $R_{\mathrm{ev}}$. The realignment $\varphi$ is a ring automorphism of $R_{13}$ that preserves weight and parity, so
$M_{\ell_2}' = \varphi(M_{\ell_2})$ is a vector space over $R_{\mathrm{ev}}$ with basis $\varphi(\gamma_i)$; for $\sigma = 2$,
$\varphi(f) = f(y^{2}) = f^{2}$, as squaring is additive in characteristic $2$.

The \emph{gaps} of a nonzero $f \in R_{13}$ are the distances between its consecutive exponents around the cycle of length
$13$, a sequence defined up to rotation. Two nonzero $f, g \in R_{\mathrm{ev}}$ have the \emph{same gaps}, $f \sim g$, if these
sequences agree, that is, if $g = y^{s}f$ for some $s$: then $g$ is a \emph{translate} of $f$, a cyclic shift of all its
exponents by $s$. The relation is compatible with products, as $f \sim f'$ and $g \sim g'$ give $fg \sim f'g'$, and nonzero factors
cancel, as $fg \sim fg'$ gives $g \sim g'$ after multiplication by $f^{-1}$. The map $\varphi$ preserves $\sim$ in both directions, as
$\varphi(y^{s}f) = y^{\sigma s}\varphi(f)$ and $\sigma$ is invertible modulo $13$.

\begin{lemma}[Gaps]
\label{lem:bcs-classes}
\leavevmode
\begin{itemize}
\item[(i)] $a_i^{*} \sim a_i$: $a_0^{*} = y^{-3}a_0$ and $a_1^{*} = y^{-6}a_1$;
\item[(ii)] $a_0^{n} \not\sim a_1^{n}$ for $n = 1, 2, 3, 4$.
\end{itemize}
\end{lemma}

\begin{proof}
(i) This holds in $R_{13}$ by inspection.

(ii) Since $(1+f)^{3} = (1+f)(1+f^{2})$ for every $f$, and $a_1 = y^{2}(1+y^{2})$,
\begin{align*}
a_0^{3} &= (1+y^{3})(1+y^{6}) = 1 + y^{3} + y^{6} + y^{9},\\
a_1^{3} &= y^{6}(1+y^{2})(1+y^{4}) = y^{6} + y^{8} + y^{10} + y^{12}.
\end{align*}
The gaps of $a_0$ and $a_1$ are $(3, 10)$ and $(2, 11)$, those of $a_0^{3}$ and $a_1^{3}$ are $(3,3,3,4)$ and
$(2,2,2,7)$. So $a_0 \not\sim a_1$ and $a_0^{3} \not\sim a_1^{3}$. Squaring is $\varphi$ for $\sigma = 2$, which preserves
$\sim$ in both directions, so also $a_0^{2} \not\sim a_1^{2}$, and then $a_0^{4} \not\sim a_1^{4}$.
\end{proof}

\begin{lemma}[Four rings]
\label{lem:bcs-locality}
Let $\ell \ge 3$.
\begin{itemize}
\item[(i)] Every nonzero vector of $M_\ell$ is nonzero on at least four rings.
\item[(ii)] For a set $J$ of four rings, the vectors of $M_\ell$ that vanish outside $J$ are either only $0$, or exactly the
multiples $\lambda t_J$, $\lambda \in R_{\mathrm{ev}}$, of a single vector $t_J$, which is nonzero on all of $J$; on a footprint
$\mathcal{F}_i$ one can take $t_J = \gamma_i$, the generator of \cref{eq:bcs-generator}, whose four nonzero entries lie exactly
on $\mathcal{F}_i$.
\item[(iii)] For $\ell \ge 4$, only $0$ vanishes outside a four-set that is not a footprint.
\item[(iv)] For $\ell = 3$ and $J$ not a footprint, if $t_J$ exists, its four entries have at least three different gap sequences.
\end{itemize}
The same holds for $M_\ell' = \varphi(M_\ell)$.
\end{lemma}

\begin{proof}
Let $c \in M_\ell$ be nonzero, write $c = \sum_i h_i \gamma_i$ with $h \in R_{\mathrm{ev}}^{\ell}$ as in the paragraph on ring size
thirteen, and say that $c$ \emph{occupies} the rings where its entry is nonzero. We count these interface by interface.
By \cref{eq:bcs-interface}, the two rings of interface $i$ carry the image of $(h_{i-1}, h_i)$ under a $2 \times 2$
matrix whose four entries $a_1$, $a_0$, $a_0^{*}$, $a_1^{*}$ and determinant $\theta$ annihilate no nonzero even element,
as $R_{\mathrm{ev}}$ is a field. So if exactly one of $h_{i-1}, h_i$ is nonzero, both rings of interface $i$ are occupied;
if both are nonzero, at least one is, since multiplying the two ring entries by the adjugate matrix gives $\theta h_{i-1}$
and $\theta h_i$.

A maximal run of $n$ consecutive nonzero $h_i$, short of the whole cycle, meets $n+1$ interfaces: the two at its ends
have one nonzero coefficient, hence two occupied rings each, and the $n-1$ inside have at least one, so the run occupies
at least $n+3$ rings. Different runs, separated by a vanishing $h_i$, occupy disjoint rings. If all $h_i$ are nonzero,
every interface has an occupied ring, so at least $\ell$ rings are occupied.

If all $h_i$ are nonzero and $c$ occupies exactly $\ell$ rings, which matters only for $\ell \in \{3, 4\}$, then each
interface has exactly one vanishing ring. By \cref{eq:bcs-interface},
\begin{align*}
c_{(0,i)} = 0 &\iff h_i = \rho_0 h_{i-1}, & \rho_0 &:= a_1a_0^{-1},\\
c_{(1,i-1)} = 0 &\iff h_i = \rho_1 h_{i-1}, & \rho_1 &:= a_0^{*}(a_1^{*})^{-1},
\end{align*}
and $\rho_1 = y^{3}a_0a_1^{-1}$ by \cref{lem:bcs-classes}(i). Around the cycle these relations return to $h_0 \neq 0$, so a product of $\ell$ such factors is $1+\Sigma$. With $k$ factors
$\rho_0$ and $n := \ell - 2k$ this reads $y^{3(\ell-k)}a_0^{n} = a_1^{n}$ for $n \ge 0$ and $y^{3(\ell-k)}a_1^{-n} = a_0^{-n}$ for $n < 0$,
after multiplying out the inverses. For $\ell = 3$, $|n|$ is $1$ or $3$, and for $\ell = 4$ it is $2$, $4$
or $0$, so \cref{lem:bcs-classes}(ii) excludes every case but $\ell = 4$, $k = 2$, where
the product is $y^{6} + \Sigma \neq 1+\Sigma$. So for $\ell \ge 4$ a nonzero vector on at most four rings is a single run of length $1$, a multiple of $\gamma_i$
supported on all of $\mathcal{F}_i$: a longer run occupies at least five rings, two runs at least eight, and all $h_i$
nonzero at least five. For $\ell = 3$ a run short of the cycle has length $1$ or $2$ and occupies at least four rings, and with all $h_i$
nonzero exactly three rings is excluded above; so every nonzero vector occupies at least four rings.

For (ii), a nonzero vector on $J$ is nonzero on all of $J$ by (i), and two independent ones would have a nonzero
combination vanishing on a further ring of $J$, against (i); so all of them are multiples of one of them. As $\gamma_i$ vanishes outside $\mathcal{F}_i$, on
$\mathcal{F}_i$ that one can be $\gamma_i$.

For (iv), let $\ell = 3$ and $J$ not a footprint. A nonzero vector on $J$ occupies exactly four rings and is not a multiple of a
$\gamma_i$, so it has all $h_i \neq 0$, as two nonzero
$h_i$ form a run on at least five rings. Its four rings sit on three interfaces, at most two on each, so it has one vanishing ring
on two of the three interfaces and two occupied rings on the third. Up to rotation and scaling, the third is
interface $0$, with $h_1 = \psi_1 h_0$, $h_2 = \psi_2 h_1$ and $\psi_1, \psi_2 \in \{\rho_0, \rho_1\}$. Rotation leaves the ring contents unchanged and a
nonzero scalar factor cancels in $\sim$, so it suffices to check one vector for each $(\psi_1,\psi_2)$.

Scaling $h$ so that $h_0$ is $a_0^{2}$, $a_0$, $a_1$, or $a_1^{2}$, respectively, and using $\rho_0 a_0 = a_1$ and $\rho_1 a_1 = y^{3}a_0$, gives
four vectors with polynomial coefficients:
\begin{align*}
(\rho_0,\rho_0)&\colon h = (a_0^{2},a_0a_1,a_1^{2}),\\
(\rho_0,\rho_1)&\colon h = (a_0,a_1,y^{3}a_0),\\
(\rho_1,\rho_0)&\colon h = (a_1,y^{3}a_0,y^{3}a_1),\\
(\rho_1,\rho_1)&\colon h = (a_1^{2},y^{3}a_0a_1,y^{6}a_0^{2}).
\end{align*}
Their ring contents follow from \cref{eq:bcs-interface}. Listing for each occupied ring the gaps of its
content $f$ or of the complement $f + \Sigma$, whichever has weight at most $6$ (as $g = y^{s}f$ if and only if
$g + \Sigma = y^{s}(f + \Sigma)$, either decides $\sim$), gives
\begin{center}
\footnotesize
\begin{tabular}{@{}c@{\hspace{0.4em}}c@{\hspace{0.4em}}c@{}}
\toprule
$(\psi_1,\psi_2)$ & rings $(0,0)$, $(1,2)$ & the other two rings \\
\midrule
$(\rho_0,\rho_0)$ & $(1,1,2,1,3,5)$, $(1,2,3,1,3,3)$ & $(3,1,1,3,5)$, $(1,1,1,5,5)$ \\
$(\rho_0,\rho_1)$ & $(1,1,1,2,3,5)$, $(3,2,1,1,1,5)$ & $(1,4,1,7)$, $(1,4,1,7)$ \\
$(\rho_1,\rho_0)$ & $(4,2,1,6)$, $(1,2,4,6)$ & $(1,4,1,7)$, $(1,4,1,7)$ \\
$(\rho_1,\rho_1)$ & $(1,3,2,1,3,3)$, $(3,1,2,1,1,5)$ & $(1,1,1,5,5)$, $(3,1,1,3,5)$ \\
\bottomrule
\end{tabular}
\end{center}
which within each row are pairwise different as cyclic sequences, except that the last two entries of the second and third rows coincide. So the entries of every such vector
have at least three different gap sequences. For $M_\ell'$, apply $\varphi$, which permutes positions within each ring, so keeps the occupied rings, and preserves $\sim$ in both directions.
\end{proof}

The proof of \cref{thm:bcs-distance} uses the weight-$10$ logical operator $u$ below. The
lower bound has three steps: (i) the contraction with $u$ (\cref{lem:bcs-contraction}), with \cref{lem:bcs-locality},
leaves weight eight on four columns, two qubits on each; (ii) the even parts of these columns fix the shape of the error;
and (iii) a translate relation between products of the entries of $\gamma_i$ and of a new generator
(\cref{lem:bcs-classes}) excludes that shape.

\textbf{A weight-$10$ logical operator.} The vector $u \in R_{13}^{10}$ with
\begin{equation}
\begin{aligned}
(u_{(0,i)})_{i=0}^{4} &= (1, y, 1, y^{12}, y^{11}), \\
(u_{(1,i)})_{i=0}^{4} &= (y^{10}, y^{9}, y^{8}, y^{7}, y^{8})
\end{aligned}
\label{eq:bcs-u}
\end{equation}
has one qubit on each of the ten rings of $\mathrm{BC}(5,13)$ and lies in $\mathcal{C}_{\ell_1}$, as a direct check shows, so it
satisfies the hypothesis of \cref{lem:bcs-contraction}(ii).

{\renewcommand\therestatedthm{\ref{thm:bcs-distance}}\renewcommand\theHrestatedthm{r\ref{thm:bcs-distance}}%
\begin{restatedthm}[restated]
Let $m = 13$, $\ell_1 = 5$, $\ell_2 \ge 3$, and $\sigma = 2$, with the old blocks in arbitrary logical states.
For Pauli errors on the data qubits and ideal measurements in the switching round, the switching distance
\cref{eq:switch-distance} of the switch of \cref{thm:bcs-existence} is
\begin{equation}
d_{\mathrm{switch}} = \min\{d_1, d_2\}.
\tag{\ref{eq:bcs-distance}}
\end{equation}
\end{restatedthm}}

\begin{proof}[Proof of \cref{thm:bcs-distance}]
\emph{Upper bound.} A logical operator of $\mathrm{BC}(5,13)$ of weight $d_1$, placed in one column, commutes with
the old stabilizers, hence with $I$, and has nonzero ring parities; likewise a logical operator of
$\varphi(\mathrm{BC}(\ell_2,13))$ of weight $d_2$, placed in one row, commutes with the new stabilizers, hence with $I$, and has nonzero ring parities. Hence $d_{\mathrm{switch}} \le \min\{d_1, d_2\}$ by \cref{eq:bcs-dsw}.

\emph{Lower bound.} Let $E \perp I$ with $\pi(E) \neq \mathbf{0}$ and $\operatorname{wt} E < \min\{d_1, d_2\}$. As $u$ is a nontrivial
logical operator ($\pi(u) \neq \mathbf{0}$), $d_1 \le \operatorname{wt} u = 10$, so $\operatorname{wt} E < 10$.

(i) \emph{Four columns.} By \cref{lem:bcs-contraction}(ii) with this $u$, every column of $E$ holds an even number of
qubits, so a nonempty column holds at least two, $\operatorname{wt} E$, a sum of even numbers below $10$, is at most $8$,
and the set $J_2$ of nonempty columns has $|J_2| \le 4$. By part (i) of the lemma, $E' := E + \Sigma\,\pi(E) = A + B$,
with the columns of $A$ in $M_{\ell_1}$ and the rows of $B$ in $M_{\ell_2}'$, and $B$ is nonzero and vanishes outside the
columns $J_2$. Column $r_2$ of the grid is ring $r_2$ of every new block, so a nonzero row of $B$ is a nonzero vector of
$M_{\ell_2}'$ on the rings $J_2$, and $|J_2| \ge 4$ by \cref{lem:bcs-locality}(i). Hence $|J_2| = 4$,
$\operatorname{wt} E = 8$, and every column holds exactly two qubits.

(ii) \emph{Shapes of the columns.} All entries of $E'$, $A$, and $B$ are even, so these are matrices over $R_{\mathrm{ev}}$.
Every row of $B$ is a vector of $M_{\ell_2}'$ on the four rings $J_2$, so by \cref{lem:bcs-locality}(ii) for the new code there is a
single vector $t$, nonzero on all of $J_2$, of which every row of $B$ is a multiple: row $r_1$ is
$z_{r_1} t$ with $z_{r_1} \in R_{\mathrm{ev}}$, and $B = z\, t^{\mathsf{T}}$ with $z = (z_{r_1}) \in R_{\mathrm{ev}}^{10}$, one coefficient for each
of the ten rows. Thus $t$ runs along the four columns $J_2$ and $z$ along the ten rows: each row of $B$ is the whole vector $t$
times one coefficient, while each column $r_2$ of $B$ is $z$ times the single entry $t_{r_2}$.

We first compare the gaps of the entries of the generators. By \cref{eq:bcs-generator}
and \cref{lem:bcs-classes}, the four entries of $\gamma_i$ have exactly two gap sequences: $a_0$ on ring $(0,i)$ and
$a_0^{*}$ on ring $(1,i)$ share one, $a_1^{*}$ on ring $(1,i-1)$ and $a_1$ on ring $(0,i+1)$ the other. We call
$\{(0,i),(1,i)\}$ and $\{(1,i-1),(0,i+1)\}$ the two \emph{half-footprints} of $\mathcal{F}_i$, and likewise for the footprints
of the new code.
If $J_2$ is a footprint $\mathcal{F}_{i'}$ of the new code, we take $t = \varphi(\gamma_{i'})$, moving the scalar factor of
\cref{lem:bcs-locality}(ii) into $z$; its entries are squares, with the same gaps on each half-footprint and different gaps
across them, by \cref{lem:bcs-classes}(ii) for $n = 2$. Otherwise $\ell_2 = 3$, by \cref{lem:bcs-locality}(iii), and the entries of $t$ have at
least three different gap sequences (\cref{lem:bcs-locality}(iv)). In either case the entries of $t$ do not all have the same gaps.

To compare the columns, we divide each by its entry of $t$, which makes their parts from $B$ equal.
For $r_2 \in J_2$, let
\begin{equation*}
w_{r_2} := t_{r_2}^{-1}E'_{\cdot,r_2} = t_{r_2}^{-1}A_{\cdot,r_2} + z \in z + M_{\ell_1},
\end{equation*}
as $t_{r_2} \neq 0$ and $M_{\ell_1}$ is a vector space over $R_{\mathrm{ev}}$. Every $w_{r_2}$ thus has the same part $z$ from $B$, so
any two of them differ by a vector of $M_{\ell_1}$.
As $w_{r_2}$ is a nonzero multiple of column $r_2$ of $E'$, we read off where it is nonzero from the entries of $E'$:
$E'_{r_1,r_2}$ is the even part of the content of ring $(r_1,r_2)$.
Concretely, $E'$ adds $\Sigma$, all thirteen positions, to every ring holding an odd number of qubits and leaves the other
rings unchanged. An empty ring has entry $0$, and no other ring does, as the even part vanishes only on $0$ and $\Sigma$
(\cref{app:bcs-setup}) and $E$ has only eight qubits. A ring holding a single qubit, at position $j$, has content the monomial $y^{j}$
and entry $y^{j} + \Sigma = y^{j}(1+\Sigma)$, as $y^{j}\Sigma = \Sigma$: a translate of $1+\Sigma$, the identity of $R_{\mathrm{ev}}$. Conversely,
an entry $y^{j}(1+\Sigma)$ marks a ring holding a single qubit: the content is $y^{j}$ or $y^{j} + \Sigma$, and the latter has
twelve qubits, more than all of $E$ (paragraph on ring size thirteen); this is how single qubits are read off below.
So the set $P_{r_2}$ of rings on which $w_{r_2}$ is nonzero is the set of one or two rings occupied in column $r_2$.
No column holds both of its qubits on one ring: otherwise, for every other
column $r_2'$, $w_{r_2} + w_{r_2'} \in M_{\ell_1}$ lies on at most three rings and vanishes by \cref{lem:bcs-locality}(i), so every column holds its two
qubits on one ring of the same row, every occupied ring holds two qubits, and $\pi(E) = \mathbf{0}$, a contradiction. Hence each
$P_{r_2}$ is a pair of rings, each holding one qubit.
\begin{itemize}
\item[(a)] \emph{Two different vectors.} If $w_{r_2} \neq w_{r_2'}$, then $w_{r_2} + w_{r_2'} \in M_{\ell_1}$ lies on at most
four rings, hence by \cref{lem:bcs-locality}(i) on exactly four, and by parts (ii) and (iii) for $\ell_1 = 5$ it is $\lambda \gamma_i$ for a footprint $\mathcal{F}_i$ and some
nonzero $\lambda \in R_{\mathrm{ev}}$. As $\lambda \gamma_i$ occupies all four rings of $\mathcal{F}_i$,
the pairs $P_{r_2}$ and $P_{r_2'}$ are disjoint with union $\mathcal{F}_i$. As $w_{r_2'}$ vanishes on $P_{r_2}$,
$w_{r_2} = \lambda \gamma_i$ on $P_{r_2}$, and likewise $w_{r_2'} = \lambda \gamma_i$ on $P_{r_2'}$.
\item[(b)] \emph{Not all vectors are equal.} Otherwise all $w_{r_2}$ equal one vector $w$, nonzero on a pair $P$ of rings, so
$E'_{r_1,r_2} = (w)_{r_1} t_{r_2} \sim 1+\Sigma$ for $r_1 \in P$ and every $r_2$; fixing $r_1$, all entries of
$t$ are translates of $(w)_{r_1}^{-1}$ and have the same gaps, against the above.
\item[(c)] \emph{At most two vectors.} Three different vectors would by (a) have pairwise disjoint ring sets $P_1$,
$P_2$, $P_3$, and their pairwise sums, nonzero multiples of the generators of the three distinct footprints
$P_1 \cup P_2$, $P_2 \cup P_3$, $P_3 \cup P_1$, would add up to $0$; but $\gamma_0, \ldots, \gamma_4$ are linearly independent over
$R_{\mathrm{ev}}$ (paragraph on ring size thirteen).
\end{itemize}
Hence there are exactly two vectors, $w$ on a set $K$ of columns and $w'$ on $K' := J_2 \setminus K$, and by (a)
their ring sets $P$, $P'$ are pairs with union a footprint $\mathcal{F}_i$, with $w = \lambda \gamma_i$ on $P$ and $w' = \lambda \gamma_i$ on
$P'$, so
\begin{equation*}
E'_{r_1,r_2} = \lambda (\gamma_i)_{r_1} t_{r_2} \sim 1+\Sigma, \quad (r_1, r_2) \in P \times K \cup P' \times K'.
\end{equation*}
Fixing $r_2 \in K$, the entries of $\gamma_i$ on $P$ are translates of $(\lambda t_{r_2})^{-1}$ and have the same gaps, and
likewise on $P'$; fixing $r_1$, the same holds for the entries of $t$ on $K$ and on $K'$. The half-footprints are the only
splitting of a footprint into two parts with the same gaps within each part, and if $J_2$ is not a footprint, the entries of $t$ have at least three gap sequences, as above. So $\{P, P'\}$ are the half-footprints
of $\mathcal{F}_i$, $J_2$ is a footprint $\mathcal{F}_{i'}$ of the new code, and $\{K, K'\}$ are its half-footprints. Swapping $w$
and $w'$ if necessary, $P = \{(0,i),(1,i)\}$, and on the rows $\mathcal{F}_i$ and the columns $J_2$ the error has the shape below,
where rows and columns are labeled by their rings, $K = \{(0,i'),(1,i')\}$ is shown (otherwise the two halves of the columns
are swapped), and $\bullet$ marks a ring holding one qubit and every other ring of the grid is empty:
\begin{equation*}
\begin{array}{r|cc|cc}
 & (0,i') & (1,i') & (1,i'-1) & (0,i'+1) \\ \hline
(0,i) & \bullet & \bullet & \cdot & \cdot \\
(1,i) & \bullet & \bullet & \cdot & \cdot \\ \hline
(1,i-1) & \cdot & \cdot & \bullet & \bullet \\
(0,i+1) & \cdot & \cdot & \bullet & \bullet
\end{array}
\end{equation*}

(iii) \emph{Translate relation.} Take $r_1 \in P$, $r_1' \in P'$, $r_2 \in K$, and $r_2' \in K'$. By (ii),
$E'_{r_1,r_2} = \lambda (\gamma_i)_{r_1} t_{r_2}$ and $E'_{r_1',r_2'} = \lambda (\gamma_i)_{r_1'} t_{r_2'}$, and both are translates of $1+\Sigma$, so
$\lambda (\gamma_i)_{r_1} t_{r_2} = y^{k} \lambda (\gamma_i)_{r_1'} t_{r_2'}$ for some $k$. As $\lambda$ is a nonzero element of the field
$R_{\mathrm{ev}}$, it has an inverse $\lambda^{-1}$ there, with $\lambda^{-1}\lambda = 1+\Sigma$, the identity on the even elements; both sides
are even, so multiplying them by $\lambda^{-1}$ removes $\lambda$ and gives
\begin{equation*}
(\gamma_i)_{r_1}\, t_{r_2} \sim (\gamma_i)_{r_1'}\, t_{r_2'}.
\end{equation*}
We express the four factors through $a_0$ and $a_1$. For the rows, by \cref{eq:bcs-generator} the entries of $\gamma_i$ on
$P = \{(0,i),(1,i)\}$ are $a_0$ and $a_0^{*} = y^{-3}a_0$, and those on $P'$ are $a_1^{*} = y^{-6}a_1$ and $a_1$
(\cref{lem:bcs-classes}(i)), so
\begin{equation*}
(\gamma_i)_{r_1} \sim a_0, \qquad (\gamma_i)_{r_1'} \sim a_1.
\end{equation*}
For the columns, by (ii) $J_2$ is the footprint $\mathcal{F}_{i'}$ and $t = \varphi(\gamma_{i'})$. For $\sigma = 2$, $\varphi(f) = f(y^{2}) = f^{2}$ (paragraph on ring size thirteen), so
\cref{eq:bcs-generator}, taken at $i'$, gives entry by entry, on the rings $(1,i'-1)$, $(0,i')$, $(1,i')$, $(0,i'+1)$ in this order,
\begin{equation*}
t = \varphi(\gamma_{i'})
= \begin{pmatrix} (a_1^{*})^{2} \\ a_0^{2} \\ (a_0^{*})^{2} \\ a_1^{2} \end{pmatrix}
= \begin{pmatrix} y^{-12} a_1^{2} \\ a_0^{2} \\ y^{-6} a_0^{2} \\ a_1^{2} \end{pmatrix}.
\end{equation*}
Hence the entries of $t$ are translates of $a_0^{2}$ on the half-footprint $\{(0,i'),(1,i')\}$ and of $a_1^{2}$ on the
other one. As $K$ and $K'$ are these two half-footprints, in one order or the other,
\begin{equation*}
(t_{r_2},\, t_{r_2'}) \sim (a_0^{2},\, a_1^{2}) \quad \text{or} \quad (t_{r_2},\, t_{r_2'}) \sim (a_1^{2},\, a_0^{2}).
\end{equation*}
Substituting both displays into the relation above gives
\begin{equation*}
a_0 \cdot a_0^{2} \sim a_1 \cdot a_1^{2} \quad \text{or} \quad a_0 \cdot a_1^{2} \sim a_1 \cdot a_0^{2}.
\end{equation*}
The first is $a_0^{3} \sim a_1^{3}$. Multiplying the second by $(a_0a_1)^{-1}$, which exists in $R_{\mathrm{ev}}$ as $a_0$ and $a_1$ are
nonzero there, gives $a_1 \sim a_0$. Both contradict \cref{lem:bcs-classes}(ii), for $n = 3$ and $n = 1$.
Hence $d_{\mathrm{switch}} \ge \min\{d_1, d_2\}$.
\end{proof}

\textbf{Without realignment.} For $\sigma = 1$ the proof above runs unchanged up to step~(iii), with $n = 1$ in place
of $n = 2$ in step~(ii); in step~(iii) the squares are absent and the relation becomes $a_0a_0 \sim a_1a_1$ or $a_0a_1 \sim a_1a_0$. The second holds, so
step~(iii) no longer applies, and the argument excludes only the weights below $8$. We find that weight $8$ is attained,
by errors with one qubit on each of eight rings, so that $d_{\mathrm{switch}} = \min\{d_1, d_2, 8\}$ for $\sigma = 1$.

\subsection{The case \texorpdfstring{$m = 7$}{m = 7}}
\label[appendix]{app:bcs-m7}

As $7$ is odd and $5 \nmid 7$, \cref{thm:bcs-existence} applies with $\ell_1 = 3$: $2\ell_2$ blocks of
$\mathrm{BC}(3,7)$ and six blocks of $\mathrm{BC}(\ell_2,7)$ can be switched into each other on the same
$84\ell_2$ data qubits for every $\sigma$ coprime to $7$.

\begin{proposition}[Switching distance for $m = 7$]
\label{prop:bcs-m7}
Let $m = 7$, $\ell_1 = 3$, $\ell_2 \ge 3$, and $\gcd(\sigma, 7) = 1$, with the old blocks in arbitrary logical
states, and let $d_1 = d(3,7)$ and $d_2 = d(\ell_2,7)$. For Pauli errors on the data qubits and ideal measurements
in the switching round, the switching distance \cref{eq:switch-distance} of the switch of \cref{thm:bcs-existence}
is $d_{\mathrm{switch}} = \min\{d_1, d_2\}$.
\end{proposition}

With $d(\ell,7) = 6$ for $\ell = 3, \ldots, 7$ from \cref{tab:bc-instances}, $d_{\mathrm{switch}} = 6$ for these
$\ell_2$ and every $\sigma$, so for $m = 7$ the realignment is unnecessary: $\sigma = 1$ already gives $6$.

\begin{proof}
\emph{Upper bound.} As in the proof of \cref{thm:bcs-distance}, a logical operator of $\mathrm{BC}(3,7)$ of weight
$d_1$ placed in one column, or of $\mathrm{BC}(\ell_2,7)$ of weight $d_2$ placed in one row, commutes with $I$
and has nonzero ring parities, whatever $\sigma$.

\emph{Occupied rings.} The contradiction below needs that every nonzero vector of $M_{\ell_2}'$ occupies at least three
rings. For $m = 13$ this follows from \cref{lem:bcs-locality}(i), whose proof uses \cref{lem:bcs-classes} only for vectors on
exactly $\ell$ rings; its first two paragraphs (the count of occupied rings interface by interface, and then along runs of
nonzero coefficients) carry over to $m = 7$ once two facts are checked.

First, $a_0$, $a_0^{*}$, $a_1$, $a_1^{*}$ and $\theta$ annihilate no nonzero even $f \in R_7$. For $m = 13$ this holds as
$R_{\mathrm{ev}}$ is a field; for $m = 7$, $\Sigma = (1+y+y^{3})(1+y^{2}+y^{3})$ is reducible and the even part of $R_7$ is not a
field, so we check each factor. Let $f$ be nonzero and even, so $f \notin \{0, \Sigma\}$.
\begin{itemize}
\item[(i)] $a_0 = 1+y^{3}$: $fa_0 = 0$ would give $f = y^{3}f$, so $f$ is fixed by $y$ as $3 \nmid 7$, and $f \in \{0, \Sigma\}$.
\item[(ii)] $a_1 = y^{2}(1+y)^{2}$: $fa_1 = 0$ would give $(1+y) \cdot f(1+y) = 0$, so the even element $f(1+y)$ is fixed by $y$,
hence in $\{0, \Sigma\}$, and $0$ as $\Sigma$ is odd; then $f$ is fixed by $y$ and $f \in \{0, \Sigma\}$.
\item[(iii)] $a_0^{*}$, $a_1^{*}$: the same, by conjugation.
\item[(iv)] $\theta$: $\theta^{+}\theta f = (1+\Sigma)f = f \neq 0$ by \cref{eq:bcs-theta-inverse}.
\end{itemize}
Second, we may take the coefficients even, as the count requires (the first fact covers only even elements, and
$\theta^{+}\theta h_i = h_i$ needs $h_i$ even): replacing $h$ by $(1+\Sigma)h$ makes every $h_i$ even and does not change
$\iota_{\ell_2}h$, as $\Sigma\gamma_i = 0$.

With these two facts in place of the field property of $R_{\mathrm{ev}}$, the first two paragraphs of the proof of \cref{lem:bcs-locality} carry over to $m = 7$ unchanged: a
maximal run of $n$ nonzero $h_i$ short of the whole cycle occupies at least $n+3 \ge 4$ rings, and with all $h_i$ nonzero
at least $\ell_2$ rings are occupied. So every nonzero vector of $M_{\ell_2}$ occupies at least $\min\{4, \ell_2\} \ge 3$ rings. The same holds for
$M_{\ell_2}' = \varphi(M_{\ell_2})$, as the realignment permutes positions inside each ring and so does not change which rings are occupied.

\emph{Lower bound.} The vector $u \in R_7^{6}$ with $(u_{(0,i)})_{i=0}^{2} = (1, y, y^3)$ and
$(u_{(1,i)})_{i=0}^{2} = (y^4, y^5, y^2)$ has one qubit on each of the six rings of $\mathrm{BC}(3,7)$ and lies in
$\mathcal{C}_{\ell_1}$, as a direct check shows, so it satisfies the hypothesis of \cref{lem:bcs-contraction}(ii).

Suppose now $E \perp I$ with $\pi(E) \neq \mathbf{0}$ and $\operatorname{wt} E < \min\{d_1, d_2\}$. As $u$ is a nontrivial
logical operator ($\pi(u) \neq \mathbf{0}$), $d_1 \le \operatorname{wt} u = 6$, so $\operatorname{wt} E \le 5$. By
\cref{lem:bcs-contraction}(ii) with $u$, every nonempty column of $E$ holds at least two qubits, so at most two columns are
nonempty. By \cref{lem:bcs-contraction}(i), $E$ differs from its logical error $\Sigma\,\pi(E)$ by old
and new stabilizers, $E + \Sigma\,\pi(E) = A + B$ with the columns of $A$ in $M_{\ell_1}$ and the rows of $B$ in $M_{\ell_2}'$,
and the new-stabilizer part $B$ vanishes outside these columns and is nonzero, as $\pi(E) \neq \mathbf{0}$ and
$\operatorname{wt} E < d_1$.
Column $r_2$ of the grid is ring $r_2$ of every new block, so a nonzero row of $B$ is a nonzero
vector of $M_{\ell_2}'$ on at most two rings, whereas every such vector occupies at least three (occupied rings above).
Hence $d_{\mathrm{switch}} \ge \min\{d_1, d_2\}$, with
equality by the upper bound.
\end{proof}

\hbadness=4500
\clearpage
\bibliography{refs}

\end{document}